\documentclass[a4paper,fleqn]{cas-dc}
\usepackage[numbers, sort&compress]{natbib}
\usepackage{xcolor}

\def\tsc#1{\csdef{#1}{\textsc{\lowercase{#1}}\xspace}}
\tsc{WGM}
\tsc{QE}
\usepackage[normalem]{ulem}

\begin{document}
\let\WriteBookmarks\relax
\def\floatpagepagefraction{1}
\def\textpagefraction{.001}

\shorttitle{Testing the quasar distance scale}

\shortauthors{}  

\title [mode = title]{Testing the quasar distance scale: calibration, redshift evolution, and cosmological implications}



%

\author[a]{Arianna Favale}\ead{afavale@roma2.infn.it}
\cormark[1]
\cortext[1]{Corresponding author}

\author[c,d]{Maria Giovanna Dainotti}
\author[b]{Adrià G\'omez-Valent}
\author[a]{Marina Migliaccio}

\affiliation[a]{organization={Dipartimento di Fisica and INFN Sezione di Roma 2, Università di Roma Tor Vergata},
            addressline={via della Ricerca Scientifica 1}, 
            city={Roma},
            postcode={00133}, 
            country={Italy}}
            
\affiliation[c]{organization={Division of Science, National Astronomical Observatory of Japan}, addressline={2-21-1 Osawa, Mitaka}, city={Tokyo}, postcode={181-8588}, country={Japan}}

\affiliation[d]{organization={The Graduate University for Advanced Studies (SOKENDAI)}, addressline={Shonankokusaimura, Hayama, Miura District}, city={Kanagawa}, postcode={240-0115}, country={Japan}}

\affiliation[b]{organization={Departament de Física Quàntica i Astrofísica and Institut de Ciències del Cosmos, Universitat de Barcelona},
            addressline={Av. Diagonal 647}, 
            city={Barcelona},
            postcode={08028}, 
            country={Catalonia, Spain}}


\newcommand{\af}[1]{\textcolor{RoyalBlue}{#1}}
\newcommand{\AGV}[1]{\textcolor{blue}{#1}}
\newcommand{\kms}{\mathrm{km}\,\mathrm{s^{-1}}\mathrm{Mpc^{-1}}}
\newcommand{\ch}[1]{\multicolumn{1}{c}{#1}}

\begin{abstract}
Quasars (QSOs) can be standardized through the non-linear relation between their UV and X-ray luminosities, extending the Hubble diagram up to $z\sim7.5$. Previous analyses, largely relying on calibrations anchored to type Ia supernovae or cosmographic expansions, have reported significant departures from $\Lambda$CDM. We investigate the robustness of QSO standardization through a model-independent calibration based on luminosity distances reconstructed from cosmic chronometers (CCH) using Gaussian processes. We analyze a compilation of 2421 QSOs and a reduced-dispersion subsample of 1253 sources, examining redshift evolution and the propagation of calibration uncertainties.
The data favour ($6$--$7\sigma$) redshift evolution of the UV/X-ray luminosities, even after excluding sources at $z<0.7$, where host-galaxy contamination is strongest. No robust evidence for evolution in the slope or intrinsic dispersion persists after this cut.
We build the QSO Hubble diagram using a full covariance matrix accounting for correlations induced by calibration parameters, which reweight coherent residual patterns and shift the inferred cosmological parameters.
The standard relation yields only prior-bounded cosmological constraints in tension with the Planck $\Lambda$CDM best fit, whereas the evolution-corrected relation restores the agreement for both samples when fitting $\Lambda$CDM. This suggests that the apparent deviation from $\Lambda$CDM is mostly driven by the lack of redshift evolution analysis.
For the reduced-dispersion sample, we obtain $\Omega_m=0.307^{+0.041}_{-0.055}$ and $H_0=71.8\pm2.2\,\mathrm{km\,s^{-1}\,Mpc^{-1}}$, the latter partly inherited from the CCH calibration. Nevertheless, this sample retains deviations of up to $\sim4.7\sigma$ at $z\sim1.9$--$2.5$ and favours a phantom-like equation of state in a constant-$w$ extension, with a preference sensitive to the adopted $H_0$.
Our results highlight the importance of jointly accounting for redshift evolution and correlated calibration uncertainties when using QSOs as cosmological probes.
\end{abstract}



\maketitle

\section{Introduction}\label{sec:intro}
The $\Lambda$CDM model provides an excellent description of a wide range of cosmological observations, from the anisotropies of the cosmic microwave background (CMB) \citep{Aghanim:2018eyx,AtacamaCosmologyTelescope:2025blo, SPT-3G:2025bzu} to the large-scale distribution of galaxies \citep{eBOSS:2020yzd, DESI:2024uvr, DESI:2025zgx}. Nevertheless, its two main components, cold dark matter and the cosmological constant \citep{Peebles:2002gy}, still lack a fundamental explanation, and several tensions have emerged as data precision has improved (see \cite{DiValentino:2025sru} for a comprehensive review). The most prominent is the discrepancy between the value of $H_0$ inferred from the CMB within $\Lambda$CDM and that measured through the local distance ladder \citep{Riess:2021jrx, Riess:2024vfa}, while recent baryon acoustic oscillation (BAO) measurements, combined with CMB and Type Ia supernovae (SNIa) data, have provided indications of a dynamical dark energy component \citep{DESI:2024mwx,Jiang:2024xnu,DESI:2025zgx, DESI:2025fii,Berti:2025phi,Gonzalez-Fuentes:2025lei,Gonzalez-Fuentes:2026rgu}, although their significance depends on the adopted SNIa sample and calibration \citep{DES:2025sig,Camilleri:2026rer}. Whether these results point toward new physics or unaccounted-for systematics remains an open question, but they motivate independent tests of the expansion history, particularly beyond the redshift range densely sampled by established distance indicators. Much of the observational information on late-time expansion comes from SNIa and BAO, with measurements extending to $z\sim2$--$2.5$. High-redshift sources, such as HII galaxies \cite{Terlevich:2015toa,Chavez:2024twa,Chavez:2026xro}, gamma-ray bursts (GRBs) and quasars (QSOs), offer a complementary route: empirical correlations among their observables can be used to standardize their luminosities and extend the Hubble diagram to earlier cosmic epochs. 
For a recent review on the use of GRBs and QSOs as cosmological standard candles, see \cite{Bargiacchi2023}.
Quasars are particularly attractive because of their extreme luminosities \citep{1994ApJ...436..599S} and the availability of large multiwavelength samples reaching $z\simeq7.5$ \citep{banados2018,Lusso:2020pdb,Dainotti:2022rfz,Dainotti2023ApJ...950...45D}.
The use of QSOs as distance indicators relies on the nonlinear correlation between their UV and X-ray luminosities, of the form $L_{\rm X}\propto L_{\rm UV}^{\gamma}$, with $\gamma\sim0.6$. First observed several decades ago \citep{1982ApJ...262L..17A} (see also \cite{2006AJ....131.2826S, 2007ApJ...665.1004J, Lusso:2009nq}), this relation was subsequently proposed as a cosmological tool \citep{rl15, lusso2016}, and is commonly referred to as the Risaliti-Lusso (RL) relation \citep{Risaliti:2018reu,Lusso:2019akb, Lusso:2020pdb}. It connects two physically distinct components of quasar emission: the accretion disk around the central supermassive black hole, which produces the UV emission, and the hot corona of relativistic electrons, which Compton up-scatters the disk photons and produces X-rays \citep{1994ApJ...436..599S}.
Although the mechanism that couples the disk and the corona is still poorly understood, the relatively small dispersion supports a close physical connection. The observed scatter is approximately 0.20--0.25 dex with the largest updated sample \citep{Lusso:2020pdb}, and decreases substantially when only sources with the highest-quality X-ray data are considered, suggesting an intrinsic scatter below 0.1 dex and hence a universal physical process regulating the energy transfer between the disk and the corona \citep{Sacchi:2022ofz} (see also \cite{Signorini:2023nyd, Risaliti:2026uum}).
However, realizing this potential requires careful control of both observational and methodological uncertainties. Widely used QSO compilations combine surveys with different sensitivities, selection criteria, and measurement quality \citep{Lusso:2020pdb}. Dust reddening, X-ray absorption, host-galaxy contamination, variability, and flux-dependent selection can all affect the inferred relation \citep{Zajacek:2023qjm}. The calibration of the relation poses a further challenge since, unlike SNIa, QSOs lack a sufficiently populated, independently anchored local calibration sample. Assuming a fiducial cosmology to determine RL parameters can introduce circularity if the calibrated distances are subsequently used to test that same cosmology or induce biases in the inferred cosmological constraints when testing alternative models \citep{Petrosian:2022tlp}. Jointly fitting the relation and cosmological parameters avoids this sequential procedure \citep{Dainotti:2022rfz, Dainotti:2024aha, Dainotti:2024bth}, but leaves the standardization conditional on the adopted cosmological framework. Alternative approaches employ cosmographic expansions \citep{Lusso:2019akb, Bargiacchi:2021fow, Bargiacchi:2023rfd}, or calibration with external distances from low-redshift data, such as SNIa \citep{Li:2021onq, Wang:2024nsi, Zhang:2024ndc} or cosmic chronometers (CCH) \citep{Wei:2019uss, Li:2024hed, Wu:2025pmx, Montiel:2025ctm}, reconstructed in a model-independent way through, e.g., the Gaussian Processes (GPs) technique or deep learning methods \citep{Gao:2026txo}.
The dependence of the inferred RL parameters on cosmology and redshift remains central to the debate over quasar standardization \citep{Khadka:2021xcc,Li:2022inq,Dainotti:2022rfz, Khadka:2022aeg, Lusso:2025bhy}.

These issues are particularly relevant to the interpretation of the quasar Hubble diagram. While there is established agreement with SNIa over their common redshift range, deviations from flat $\Lambda$CDM are found at higher redshifts, typically $z\gtrsim1.5$--$2$, with significances reaching $\gtrsim4\sigma$ in several analyses \citep{Risaliti:2018reu,Lusso:2019akb,Lusso:2020pdb,Bargiacchi:2021fow, Sacchi:2022ofz, Bargiacchi:2023rfd}. Other investigations have questioned the robustness of these departures, pointing to the cosmographic extrapolation at high redshift \citep{Yang:2019vgk,Banerjee:2020bjq}, or subsamples whose standardization depends on the assumed cosmology \citep{Khadka:2021xcc}. QSO fits within flat $\Lambda$CDM have also yielded relatively high matter densities, often $\Omega_m\gtrsim0.4$ \citep{Yang:2019vgk,Wei:2019uss,Lenart:2022nip,Zhang:2024ndc}, and parameters that vary with the redshift range considered \citep{Colgain:2022nlb}. Assessing whether these results reflect cosmological information or limitations of the standardization is therefore essential.

Complementary strategies have been proposed to address these questions. Studies correcting for luminosity evolution and selection effects have recovered an intrinsic UV/X-ray correlation with a slope consistent with that of the original relation \citep{Dainotti:2022rfz,Lenart:2022nip,Singal:2022nto,Bargiacchi:2023jse}. Other proposed treatments include explicit redshift dependence of the relation parameters and statistical descriptions of the dependence among $L_{\rm X}$, $L_{\rm UV}$, and $z$ \citep{Wang:2022hko,Wang:2024nsi}.
Recent analyses of homogeneous samples emphasize that insufficient treatment of X-ray sensitivity limits can itself generate apparent redshift trends, illustrating the importance of testing evolutionary prescriptions alongside sample selection \citep{Risaliti:2026uum}. Another strategy consists of selecting the sources that best follow the RL relation: using a binning procedure based on the flux-flux relation, \cite{Dainotti:2024aha} identified a subsample extending to $z\simeq7.5$ with approximately half the dispersion of the parent compilation of \citep{Lusso:2020pdb}. Comparing the full and selected samples provides a useful way to investigate how reduced scatter and sample construction affect calibration and cosmological inference.

In this work, we extend the model-independent calibration framework we developed for GRBs in \cite{Favale:2024lgp} to the QSO compilation of \cite{Lusso:2020pdb} and the reduced-dispersion sample of \cite{Dainotti:2024aha}. We calibrate the RL relation on GP-reconstructed luminosity distances, using a data-driven approach based on state-of-the-art CCH data at $z\lesssim2$, and propagate this calibration to construct the extended quasar Hubble diagram.
The use of CCH over SNIa offers the advantage of providing absolute distances without relying on the local distance ladder, whereas SNIa-based calibrations only provide relative distances unless the SNIa absolute magnitude is externally calibrated, leaving the normalization of the RL relation degenerate with $H_0$. Moreover, the systematics of CCH, mainly related to stellar population modeling \citep{Moresco:2020fbm}, are independent of those affecting SNIa, such as photometric calibration and standardization, which have recently been shown to significantly impact cosmological inference (see, e.g., \cite{DES:2025sig}). Since neither SNIa nor cosmographic expansions enter the calibration, and the reconstructed distances are directly compared with the predictions of specific cosmological models, this approach provides an independent test of whether the reported deviations from $\Lambda$CDM persist.
Within this framework, we investigate redshift evolution by comparing the standard RL relation with several evolution-corrected forms. Particular attention is devoted to the likelihood assumptions and uncertainty propagation underlying this procedure. We distinguish measurement errors and intrinsic dispersion from the correlated uncertainty arising from calibration parameters, and assess their impact through covariance diagnostics, survey- and flux-dependent tests, and end-to-end simulations. Finally, we determine how these choices affect cosmological constraints within flat $\Lambda$CDM and its constant dark energy equation-of-state extension, XCDM. 
Our aim is to identify which conclusions remain robust across calibration and standardization choices, and which aspects of the analysis most strongly influence the inferred cosmology.

The paper is organized as follows. In Sec. \ref{sec:data}, we describe the QSO samples, the CCH calibration data, and the GRBs adopted as additional high-redshift probes for cosmological inference. In Sec. \ref{sec:method}, we outline our methodology: the GP reconstruction, the calibration of the RL relation and its evolution corrections, the likelihood assumptions, and the construction of the extended Hubble diagram with its covariance. Sec. \ref{sec:results} reports the calibration results, the reconstructed Hubble diagrams together with their diagnostics, and finally the cosmological constraints derived from the calibrated distances. Our main results are summarized in Sec. \ref{sec:discussion} and conclusions presented in Sec. \ref{sec:conclusions}.

\section{Data sets}\label{sec:data}

\textit{\textbf{QSOs.}}
In this work, we analyze two different samples of quasars. First, we consider the full sample compiled in \cite{Lusso:2020pdb}, hereafter L20, which comprises 2421 objects spanning the redshift range $0.009\leq z\leq7.5413$. The sample is assembled from 7 different sub-samples, including 14 sources from XMM-Newton at $z\simeq3$ ($3.028\leq z\leq 3.296$) \citep{nardini2019}, XMM-Newton at $z=4.109$, 35 objects from the High-$z$ sample ($4.01\leq z\leq 7.5413$) \citep{Salvestrini:2019thn, vito2019}, 106 from XXL ($0.2436\leq z\leq 1.9247$) \citep{Menzel2016}, 608 from SDSS-4XMM ($0.131\leq z\leq 3.412$) \citep{eBOSS:2017qtj, Webb:2020rgy}, 1644 from SDSS-Chandra ($0.489\leq z\leq 3.981$) \citep{evans2010chandra, Bisogni:2021hue} and 13 local AGN from the International Ultraviolet Explorer ($0.009\leq z\leq 0.0866$). For each quasar, the total sample provides the redshift $z$, the UV and X-ray fluxes, $\log F_{\rm UV}$ and $\log F_{\rm X}$, with their associated observational uncertainty, $\sigma_{\log F_{\rm UV}}$, and $\sigma_{\log F_{\rm X}}$, respectively\footnote{We denote $\log$ as the base-10 logarithm.}. In particular, these objects are expected to follow  a non-linear relation between the rest-frame UV luminosity at 2500\AA, $L_{\rm UV}$, and the X-ray luminosity at 2 keV, $L_{\rm X}$ (cf. the RL relation) \citep{lusso2016},
\begin{equation}\label{eq:RL_L}
    \log L_{\rm X}=\gamma \log L_{\rm UV} +  \beta\,,
\end{equation}
where $\gamma$ and $\beta$ denote the slope and normalization of the relation, respectively. The relation is subject to some intrinsic scatter, $\delta_{\rm int}$, which accounts for additional unknown dispersion not captured by the relation itself and characterizes its intrinsic tightness. Several factors have been shown to contribute to the observed scatter, including X-ray variability or accretion disk inclination \citep{Lusso:2020pdb, Signorini:2023nyd}. We duly account for this contribution in the total error budget (see Sec. \ref{sec:calib} for details). Using $L = 4\pi D_{L}^{2} F$, Eq.~\eqref{eq:RL_L} can be expressed in terms of the observed fluxes as
\begin{equation} \label{eq:RL}
    \log F_{\rm X}
    = \gamma \log F_{\rm UV}
    +
    \beta
    +
    \left(\gamma-1\right)\log(4\pi)
    +
    2\left(\gamma-1\right)\log D_{L}\,.
\end{equation}
To construct a sample suitable for cosmological analyses, a series of selection criteria were applied to mitigate observational biases \citep{lusso2016, Risaliti:2018reu, Lusso:2020pdb}. In particular, sources with $\mathrm{E(B-V)}>0.1$ were excluded to reduce the impact of UV reddening and host-galaxy contamination, while additional effects such as X-ray absorption and Malmquist bias were carefully assessed and controlled. Despite these selection procedures, the intrinsic scatter of the RL relation remains relatively large, $\approx$ 0.22\footnote{This is true considering the most extended and used QSO sample, L20 \citep{Lusso:2020pdb}. Very recent efforts to build a new, highly homogeneous sample of QSOs by cross-matching the SDSS-DR16 quasar catalog with 4XMM-DR14 have led to a reduced intrinsic scatter, $\delta_{\rm int} = 0.15$, for objects in $0.7<z<5$ \citep{Risaliti:2026uum}.}, limiting the constraining power of QSOs as standalone cosmological probes.
\begin{figure}
    \centering
    \includegraphics[width=0.9\linewidth]{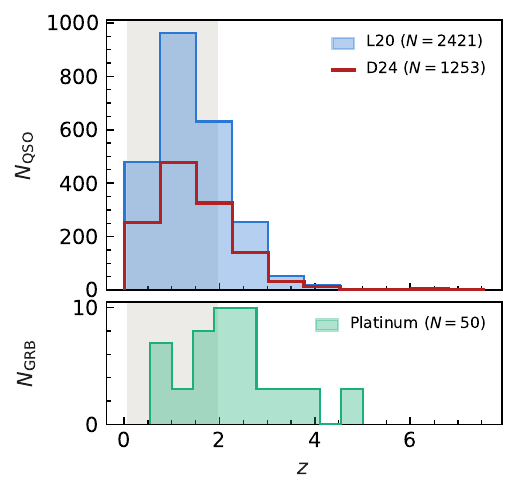}
    \caption{Histogram of the redshift distribution of both the QSO samples analyzed in this work: L20 and D24. In the bottom panel, we also show the distribution of GRBs from the Platinum sample \citep{Dainotti:2020azn}, whose calibrated luminosity distances \citep{Favale:2024lgp} will be used jointly with those of QSOs for cosmological fits in Sec. \ref{sec:results_cosmofits}. The shaded grey band represents the redshift coverage of the CCH external calibrators.}
    \label{fig:z_hist}
\end{figure}

A further step towards the identification of a population that more tightly follows the RL relation, and is therefore better suited for cosmological applications, was taken in \cite{Dainotti:2024aha}.
Starting from L20, the authors used a dedicated binning and $\sigma$-clipping procedure to construct a sub-sample, hereafter D24, of 1253 QSOs over the same redshift range (see Fig. \ref{fig:z_hist}). This sample exhibits substantially reduced intrinsic scatter, by approximately 56\%, together with an improved control of selection effects. In particular, D24 removes roughly 48\% of the original L20 sources as statistical outliers through a model-agnostic technique. This technique is based on the division of the data into sufficiently narrow redshift bins such that variations in luminosity distance within each bin are negligible compared to the intrinsic scatter of the relation, which is then fitted using a robust regression estimator (the Theil-Sen method \citep{Theil1950, Sen1968}) to identify and reject outliers. 
Specifically, bins are constructed from high to low redshift, starting with 15 sources and expanding subject to
\begin{equation}\label{eq:D24_bin_criterion}
    \Delta\log D_{L,b}
    \equiv (\log D_{L,\rm max})_{b}-(\log D_{L,\rm min})_{b}
    \leq \delta_{{\rm int},b}\,,
\end{equation}
with $b$ denoting the bin. At least 3 inliers are required per accepted bin (D24 smallest retained bin contains 7). Centered fluxes are fitted 100 times to assess random-seed sensitivity. The clipping uses
\begin{equation}\label{eq:D24_clipping}
    r_i=
    \frac{\log F_{{\rm X},i}-\gamma_b\log F_{{\rm UV},i}-\beta_{b}}
    {\sqrt{\sigma_{\log F_{{\rm X},i}}^2
    +\gamma_b^2\sigma_{\log F_{{\rm UV},i}}^2
    +\delta_{{\rm int},b}^2}}\,,
\end{equation}
with $|r_i|<0.6$ defining inliers. Sources unsuitable for binning are retained without clipping. With this method, \citep{Dainotti:2024aha} obtain $\delta_{\rm int}=0.096\pm0.003$ dex for the configuration with 19 bins and $\sigma_{\rm clipping}=0.6$.

The adopted $\sigma$-clipping threshold (see Sec. \ref{sec:cosmo} for further details) was chosen to optimize the trade-off between minimizing the intrinsic scatter and retaining a sufficiently large number of sources to preserve the statistical constraining power of the sample. Despite the reduction in sample size, Anderson--Darling tests showed that this \textit{gold} sample preserves the main statistical properties of the parent population, remaining consistent with L20 in terms of its redshift and UV/X-ray luminosity distributions. We refer to \cite{Dainotti:2024aha} for further details on the construction of D24, and to \cite{Lusso:2020pdb} for a comprehensive explanation of how the full sample is built.

In this work, we analyze the \textit{gold} and the \textit{full} samples in parallel to assess the consistency of the calibrated RL relation parameters and to investigate whether signatures of redshift evolution, as well as possible deviations from the standard cosmological model, are inherent to some objects or instead represent robust features of the quasar population as a whole.

\textit{\textbf{CCH.}}
A low-redshift anchor is required to calibrate the RL relation in a model-independent way. This can be obtained from direct measurements of the expansion rate of the Universe,
\begin{equation}\label{eq:hz_cch}
    H(z)= -\frac{1}{1+z}\frac{dz}{dt}\,,
\end{equation}
derived from the differential ageing of massive, passively evolving galaxies observed up to $z\lesssim 2$ \citep{Jimenez:2001gg}. Since this approach does not rely on the specification of a background cosmological model, CCH provide a particularly valuable probe for model-independent analyses, although their inference still depends on assumptions entering the modeling of stellar populations, as well as on the validity of General Relativity in the relevant astrophysical environment. In this work, we use a state-of-the-art compilation of 33 measurements spanning the redshift range $0.07 \leq z \leq 1.965$ \citep{Jimenez:2003iv, Simon:2004tf, Stern:2009ep, moresco2012improved, Zhang:2012mp, Moresco:2015cya, Moresco:2016mzx, Ratsimbazafy:2017vga, Borghi:2021rft, Tomasetti:2023kek}. Both statistical and systematic uncertainties are consistently incorporated through the corresponding covariance matrix, built according to \cite{Moresco:2018xdr, Moresco:2020fbm}\footnote{{\url{https://gitlab.com/mmoresco/CCcovariance}}}. We refer to \cite{Favale:2025mgk} for additional details on the adopted data points and error contributions, and to \cite{Moresco:2022phi, Moresco:2024wmr} for a comprehensive review of the CCH method.

\textit{\textbf{GRBs.}}
GRBs provide another class of high-redshift sources that can be standardized and used to extend the Hubble diagram well beyond the redshift range covered by SNIa. In this work, we will use GRBs in combination with QSOs only for cosmological inference, as described in Sec. \ref{sec:cosmo}. In particular, we consider GRBs following the fundamental plane relation between the peak prompt luminosity, the rest-frame end time of the plateau phase, and its corresponding luminosity, also known as the \textit{3D Dainotti correlation} \citep{Dainotti_2016,Dainotti_2017,Dainotti:2020azn,Dainotti2021ApJS..255...13D,Dainotti:2022rfz}.
However, as we have already demonstrated in \citep{Favale:2024lgp}, the correlation between the peak prompt luminosity and the luminosity at the end of the plateau emission becomes compatible with zero under the CCH calibration, leading us to adopt the \textit{2D Dainotti relation} \citep{Dainotti2008,Dainotti2010,Dainotti2011a,Dainotti2013ApJ...774..157D,Dainotti2015a,DelVecchio2016,dainotti2017study2}, which has already been used as cosmological standard candle in multiple works in the past two decades, see \citep{cardone2009updated, cardone2010constraining,Dainotti:2013cta,Postnikov2014ApJ...783..126P}. 
We employ the 50 GRBs of the Platinum sample \citep{Dainotti:2020azn} spanning $0.553\leq z\leq 5$ (see Fig. \ref{fig:z_hist}), for which we calibrated this relation with CCH in \cite{Favale:2024lgp}, finding an intrinsic scatter of $\sigma_{\rm int}=0.20$, slightly decreasing to $0.18$ when redshift evolution is considered to correct the relation.


\section{Methodology}\label{sec:method}

In this work, we aim to obtain luminosity distances inferred from QSOs with robustly propagated uncertainties and a detailed treatment of possible unaccounted-for effects, including redshift evolution. To do so, we start from the model-independent calibration of the RL relation using CCH and the GP technique. This approach has already been presented and applied in our previous work, \cite{Favale:2024lgp}, to calibrate a specific sample of GRBs and, supported by the robustness of the results obtained there, is adopted here as the basis for our analysis.
The different nature of the QSO probe and of the underlying empirical relation, however, motivate a more extensive validation of the methodology. In particular, we conduct an improved analysis that includes the investigation of: (i) the statistical distribution followed by the data employed (Sec. \ref{sec:like_test}); (ii) different parametrizations of redshift evolution and how they are incorporated into the standard RL relation (Sec. \ref{sec:evo_treat}); (iii) the total error budget, including the impact of correlations and intrinsic scatter (Sec. \ref{sec:errors}); (iv) different statistical methods for assessing the consistency of the reconstructed distances with the predictions of $\Lambda$CDM (Sec. \ref{sec:cosmo}). Furthermore, unlike in our previous GRBs analysis, here we also use our calibrated $\log D_L(z)$ to derive cosmological constraints, thereby testing the constraining power of these high-redshift probes and investigating their potential role in testing cosmological models beyond the redshift range probed by more conventional distance tracers. In particular, we consider QSOs both as a standalone probe and in combination with GRBs, in order to fully exploit their extended high-redshift coverage.

\subsection{Calibration of the quasars UV/X-ray relation}\label{sec:calib}
The calibration is performed using the subset of quasars lying within the redshift range covered by the external distance calibrator, the CCH data, $z\leq z_{\rm cal}$, with $z_{\rm cal}=1.965$. For L20, this means retaining 1891 sources, while for the subsample D24 we end up with 963 objects. We therefore reconstruct the luminosity distances at the QSOs' redshifts with GP and CCH. From the GP, we obtain $N_{\rm real}$ realizations of $H(z)$ at each $z_{\rm cal}$ and the same number of luminosity distances, by solving the integral
\begin{equation}\label{eq:DL}
    D_L(z)= c(1+z) \int^z_0 \frac{dz'}{H(z')}\,,
\end{equation}%
where the theoretical formulation of $H(z)$ is given in Eq. \eqref{eq:hz_cch} and we have assumed a spatially flat Universe.
After ensuring that the distribution of the logarithm of this observed $D_L$, $\log D_L^{\rm obs}$, is Gaussian in very good approximation for each redshift, we can build the corresponding covariance matrix as follows,
\begin{equation}\label{eq:C_obs}
C_{\rm obs, ij}=\frac{1}{N_{\rm real}}\sum_{\mu=1}^{N_{\rm real}}(x^{(\mu)}_{i}-\bar{x}_i)(x^{(\mu)}_{j}-\bar{x}_j)\,,   
\end{equation}%
where $x^{(\mu)}_{i}$ is the value of $\log D_{L}^{\rm obs}$ at the $i$-th redshift for each realization $\mu=1,...,N_{\rm real}$.
A detailed explanation of how the GP reconstruction is performed is given in \cite{Favale:2024lgp} based on the application and robustness tests performed in \citep{Favale:2023lnp, Favale:2025mgk} (see also \citep{2006gpml.book.....R, Seikel:2012uu} for further details about the GP method). Here, we want to highlight only the key steps that lead to the calibrated luminosity distances, and give more space to the novel details of the methodology, which are specific to the probe employed here.
Once obtained in a model-independent way the set of distances required to compute Eq. \eqref{eq:RL}, one can perform a Markov Chain Monte Carlo (MCMC) analysis to constrain the RL relation. For a given set of parameters $\boldsymbol{\theta} =\left\{\gamma,\beta,\delta_{\rm int}\right\}$, the model prediction for the X-ray flux of the $i$-th quasar in the sample is 
\begin{equation}
\begin{split}
        \log F_{{\rm X},i}^{\rm th}
    &=
    \gamma \log F_{{\rm UV},i}
    +
    \beta
    +
    \left(\gamma-1\right)\log(4\pi)
    \\&+
    2\left(\gamma-1\right)\log D_{L,i}^{\rm obs}\,.
    \end{split}
    \label{eq:fx_theory}
\end{equation}
Assuming uncorrelated Gaussian observational uncertainties, the variance associated with the $i$-th quasar is
\begin{equation}\label{eq:calibration_variance}
    s_i^2
    =
    \sigma_{\log F_{{\rm X},i}}^2
    +
    \gamma^2
    \sigma_{\log F_{{\rm UV},i}}^2
    +  [2(\gamma-1)]^{2}\sigma^{2}_{\log D_{L,i}^{\rm obs}} +
    \delta_{\rm int}^2\,.
\end{equation}
Analogously to what is done in the GRBs fundamental plane fitting analysis, the D'Agostini likelihood \citep{dagostini2005} can be used to sample the RL relation while accounting for errors in both $x$ and $y$ directions. Restricting the definition to our case, for uncorrelated errors, the calibration log-likelihood is then
\begin{equation}
    \ln \mathcal{L}_{\rm cal}
    =
    -\frac{1}{2}
    \sum_{i=1}^{N}
    \left[
        \frac{
            \left(
                \log F_{{\rm X},i}^{\rm obs}
                -
                \log F_{{\rm X},i}^{\rm th}
            \right)^2
        }{
            s_i^2
        }
        +
        \ln\left(2\pi s_i^2\right)
    \right]\,,
    \label{eq:calibration_likelihood}
\end{equation}
where $N$ is the number of QSOs in the considered subsample.
However, correlations among the GP-reconstructed luminosity distances could have a non-negligible impact on the results, an effect we aim to investigate. Therefore, we also account for these correlations, as given in Eq. \eqref{eq:C_obs}. In that case, the elements of the total covariance matrix, $C_{\rm T}$, are
\begin{equation}\label{eq:C_tot}
    C_{\rm T,ij} = [2(\gamma-1)]^{2}C_{\rm obs,ij} + \delta_{ij}\left[\sigma^{2}_{\log F_{\rm X,i}} + \gamma^{2}\sigma^{2}_{\log F_{\rm UV,i}}\right] + \delta_{ij}\delta_{\rm int}^2\,,
\end{equation}
which generalizes Eq. \eqref{eq:calibration_variance}. Rewriting Eq. \eqref{eq:calibration_likelihood} for correlated errors, we also evaluate the following log-likelihood
\begin{equation}\label{eq:like_multi}
\ln{\mathcal{L}_{\rm cal}} = -\frac{N}{2}\ln(2\pi) - \frac{1}{2} \ln\det(C_{\rm T}) - \frac{1}{2}\sum^{N}_{i,j=1} \Delta^{T}_i (C^{-1}_{\rm T})_{ij}\Delta_j\,,    
\end{equation}%
with $\Delta_{i} \equiv \log{F}^{\rm obs}_{\rm X}(z_i) - \log{F}^{\rm{th}}_{\rm X}(z_i)$.
Sampling Eq. \eqref{eq:calibration_likelihood} or Eq. \eqref{eq:like_multi} provides the joint posterior
\begin{equation}\label{eq:joint_post}
    p
    \left(
        \gamma,
        \beta,
        \delta_{\rm int}
        \mid
        \mathcal{D}_{z\leq z_{\rm cal}}
    \right)\,,
\end{equation}
which includes all posterior correlations among the calibration parameters. In our previous analysis \citep{Favale:2024lgp}, we showed that adopting Gaussian priors centered on calibration parameter values previously inferred under an assumed cosmological model can significantly influence the resulting parameter estimates. This occurs because such priors favor regions of parameter space already selected by the model-dependent calibration, potentially shifting the inferred parameter values and restricting the range of solutions supported by the data. We therefore adopt an agnostic calibration of the RL relation by imposing flat priors on the $\boldsymbol{\theta}$ parameters, thereby allowing a broader exploration of parameter space without introducing prior information inherited from an assumed cosmological model. In particular, we set $\gamma\sim\mathcal{U}(0,1)$, $\beta\sim\mathcal{U}(0,20)$ and $\delta_{\rm int}\sim\mathcal{U}(0,1)$.
To perform the MCMC analysis, we make use of the \texttt{Python} public package \texttt{emcee}\footnote{\url{https://emcee.readthedocs.io/en/stable/}} \citep{Foreman_Mackey_2013}, an implementation of the affine-invariant MCMC ensemble sampler by \cite{Goodman2010}.

\subsection{Likelihood-assumption test}\label{sec:like_test}
A Gaussian likelihood is the standard choice in cosmological analyses involving a wide range of probes, including SNIa, BAO, GRBs, and QSOs. However, this implicitly assumes that, once the observational uncertainties and correlations have been properly accounted for, the residuals are consistent with a Gaussian distribution. The validity of this assumption has been explicitly investigated for several cosmological probes, and also considering alternative cosmologies  \citep{Dainotti:2023bwq}. 
Starting from the analyses of the Pantheon and Pantheon+ SNIa samples, \cite{Dainotti:2024gca, Dainotti:2023bwq} found a preference for logistic and Student's $t$ residual distributions, respectively. Ref. \cite{Lovick:2023tnv} revisited Pantheon+ while explicitly accounting for the full covariance matrix. Using Bayesian model comparison, they found that a multivariate Student's $t$ likelihood provides a better fit to the data than the fiducial Gaussian likelihood. The same conclusions were found by the authors of  \cite{Dainotti:2024gca}, who reported significantly tighter cosmological constraints under the Student's $t$, with a reduction in the $H_0$ uncertainty of $\sim$40\%.
In particular, for the standard $\Lambda$CDM model, \cite{Bargiacchi:2023jse} found GRB residuals to be compatible with Gaussianity, whereas QSO and BAO residuals were better described by a logistic and a Student's $t$ distribution, respectively. 

The method is essentially based on the analysis of the normalized residuals $\tilde{r}$ of the Gaussian likelihood,
\begin{equation}\label{eq:norm_res}
    \tilde{r} = \textbf{C}^{-1/2}\Delta\,,
\end{equation}
where $C$ is the covariance matrix entering the calibration likelihood. Equivalently, if $C=LL^{T}$ is its Cholesky decomposition, the normalized residuals can be obtained as $\tilde{r}=L^{-1}\Delta$. Under the assumptions of the Gaussian likelihood, these quantities are expected to be approximately independent realizations of a standard normal distribution with zero mean and unit standard deviation.

In this work, we study the distribution of $\tilde{r}$ as a robustness check of our $\ln\mathcal{L}_{cal}$ (cf. Eqs. \eqref{eq:calibration_likelihood} and \eqref{eq:like_multi}). In our case, $\Delta = \log{F}^{\rm obs}_{\rm X} - \log{F}^{\rm{th}}_{\rm X}$ and $C$ is given in Eq. \eqref{eq:C_tot}.

As for $\log{F}^{\rm{th}}_{\rm X}$, we use the best-fit parameters of $\boldsymbol{\theta}$ obtained in the fitting analysis with the Gaussian likelihood and, in contrast to previous works, we use the GP-reconstructed mean of $\log D_L$ instead of specifying a cosmological model. Indeed, we stress that the residual test performed within the calibration range directly assesses the likelihood adopted in our GP+CCH calibration procedure.

Following \cite{Dainotti:2024gca}, we apply several methods to test whether $\tilde{r}$ is normally distributed. We first characterize the normalized residual distributions through their skewness and excess kurtosis. The former corresponds to the third standardized moment and quantifies asymmetry between the two tails of the distribution, whereas the latter measures deviations in tail weight and the peakedness relative to a Gaussian distribution. Both quantities vanish for an ideal Gaussian distribution when the excess-kurtosis convention is adopted.

When the residuals show significant departures from Gaussianity, we identify the distribution that provides the best description of the normalized residuals by fitting a set of candidate probability distributions. Their relative performance is assessed using the maximum log-likelihood ($\ln\mathcal{L}_{max}$), the Akaike Information Criterion (AIC) given by
\begin{equation}\label{eq:aic}
\mathrm{AIC} = 2k - 2 \ln{\mathcal{L}_{max}}\,,
\end{equation}
with $k$ the number of fitting parameters, and the Bayesian Information Criterion (BIC), 
\begin{equation}\label{eq:bic}
\mathrm{BIC} = k \ln n - 2 \ln{\mathcal{L}_{max}}\,,
\end{equation}
with $n$ the number of data points. We also compute goodness-of-fit statistics based on the Pearson $\chi^2$ and Cramér--von Mises tests. Larger $\ln\mathcal{L}_{max}$ values and smaller AIC and BIC values favour a given model, while the goodness-of-fit tests quantify whether the observed residuals are statistically compatible with the corresponding distribution.
We perform this analysis for both the standard and the evolution-corrected RL relation introduced in Sec. \ref{sec:evo_treat}.
As we will show in Sec. \ref{sec:calib_results}, for the L20 sample we recover a preference for a logistic distribution, consistently with \cite{Bargiacchi:2023jse}, whereas the D24 subsample is better described by a Student's $t$ distribution.
In our calibration up to $z_{\rm cal}$, we therefore also consider these alternative likelihood functions and assess whether they yield results consistent with those obtained using the fiducial $\ln\mathcal{L}_{\rm cal}$.
Specifically, we consider the following expressions. The PDF of the logistic distribution is
\begin{equation}\label{eq:logistic}
    f(x;\hat{x},s) = \frac{\exp\!\left(-(x-\hat{x})/s\right)}
{s\left[1+\exp\!\left(-(x-\hat{x})/s\right)\right]^{2}}\,,
\end{equation}
where $\hat{x}$ and $s$ are the location and scale parameters, respectively. The latter is related to the variance through $\sigma^2 = s^2\pi^2/3$. This relation allows us to incorporate the contribution of the full covariance matrix. Indeed, following the effective prescription adopted in \cite{Dainotti:2024gca}, we rescale $C$ by a factor $3\sigma^2/\pi^2$. Accordingly, the quadratic form entering the Gaussian likelihood (see Eq. \eqref{eq:like_multi}) is replaced by $\chi^2_{log} = \Delta^T(3\sigma^2 C / \pi^2)^{-1} \Delta$.
As for the Student's $t$ distribution, the PDF reads
\begin{equation}\label{eq:studentst}
   f(x;\hat{x},s, \nu) = \frac{\Gamma\left(\frac{\nu+1}{2}\right)}{\Gamma\left(\frac{\nu}{2}\right)\sqrt{\nu\pi}\,s}\left[1 + \frac{((x-\hat{x})/s)^2}{\nu}\right]^{-\frac{\nu+1}{2}}\,,
\end{equation}
where $\Gamma$ denotes the gamma function, $\nu$ is the number of degrees of freedom, and the scale parameter $s$ is related to the variance by $\sigma^2 = s^2\nu/(\nu-2)$, with $\nu > 2$. Thus, when the full covariance matrix is included, the quadratic form becomes $\chi^2_{t} = \Delta^T[(\nu-2)\sigma^2 C/ \nu]^{-1} \Delta$ (see also \cite{Lovick:2023tnv}).
The parameters $\hat{x}$, $s$ and $\nu$ are obtained from the fitting analysis of the normalized residuals in Eq. \eqref{eq:norm_res}.

\subsection{Redshift evolution treatment}\label{sec:evo_treat}
High-redshift observations are prone to selection biases that can distort correlations between physical parameters, potentially leading to incorrect cosmological results, see e.g. \citep{Dainotti:2013cta, Dainotti:2022rfz, Singal:2022nto}. As was performed in the case of GRBs, we therefore investigate the possible presence of redshift evolution effects that could affect the reliability of the QSO relation and, consequently, its standardization. As we will see throughout this Section, this possibility has been explored in the literature by introducing redshift-dependent corrections to different components of the standard UV/X-ray relation. Although the relevance of some of these prescriptions has been questioned in recent studies (see, e.g. \citep{Lusso:2025bhy}), we consider it worthwhile to reassess them within our framework and across different QSO samples. In the following, we briefly review both the main functional forms proposed in the literature and additional extensions investigated in this work, all of which will be tested in Secs. \ref{sec:results_evo} and \ref{sec:results_evo_other}.

\subsubsection{Deconvolved luminosities}\label{sec:EP}
First, we consider a possible redshift evolution of the QSO luminosities, which is commonly modelled by defining, for a given observed luminosity $L_{\rm obs}$, the de-evolved quantity
\begin{equation}\label{eq:Lprime}
L^{\prime} = \frac{L_{\rm obs}}{g(z)}\,,
\end{equation}
which represents the luminosity obtained after removing the assumed redshift-evolution contribution, encoded in $g(z)$ \citep{Dainotti:2023bwq}. A commonly adopted parametrization for this function is a power law of the form
\begin{equation}\label{eq:gz0}
g(z)=(1+z)^{k}\,,
\end{equation}
where the coefficient $k$ quantifies the strength of the evolution.
In addition to this simple form, one can also consider a parameterization with a critical redshift $z_{\rm cr}$ \citep{singal2011radio},
\begin{equation}\label{eq:gz0_turnover}
g(z) = \frac{(1+z)^k}{1+\left[(1+z)/z_{\rm cr}\right]^k}\,.
\end{equation}
This parametrization reproduces approximately the power-law evolution of Eq. \eqref{eq:gz0} below $z_{\rm cr}$, while progressively approaching a constant at higher redshift. For QSOs, previous applications have commonly adopted $z_{\rm cr}=3.7$, motivated by the high-redshift distribution of the analyzed population, and found results compatible with those obtained using the simpler power-law parametrization \citep{Singal:2022nto, Dainotti:2022rfz}.
Our model-independent calibration is restricted to $z\lesssim2$, and therefore does not extend to the critical redshift $z_{\rm cr}=3.7$. Fixing this value would consequently introduce a characteristic scale that cannot be independently tested by the calibration data. At the same time, allowing $z_{\rm cr}$ to vary would leave it essentially unconstrained: for $z_{\rm cr}$ well above the maximum calibration redshift ($z\sim2$), different values of $z_{\rm cr}$ produce nearly indistinguishable evolution over the available range, leading to a strong degeneracy with the remaining evolution parameters. We therefore do not adopt the $z_{\rm cr}$ parametrization as an evolution correction for the main calibration analysis.

Considering then Eq. \eqref{eq:gz0}, one can associate separate evolution coefficients, $k_{\rm X}$ and $k_{\rm UV}$, with the X-ray and UV luminosities, respectively. Converting luminosities into fluxes, the corresponding evolution-corrected RL relation reads
\begin{equation}\label{eq:RL_kL}
\begin{split}
\log F_{\rm X} - k_{\rm X}\log(1+z) = & \gamma\left[\log F_{\rm UV} - k_{\rm UV}\log(1+z)\right] + \\& + (\gamma-1)\log (4\pi) + \beta + \\ &+2(\gamma - 1)\log D_L\,.
\end{split}
\end{equation}
In previous QSO analyses \citep{Dainotti:2022rfz, Lenart:2022nip, Singal:2022nto, Bargiacchi:2023jse, Dainotti:2024aha, Wu:2025pmx}, the coefficients $k_{\rm X}$ and $k_{\rm UV}$ have been determined through the Efron--Petrosian (EP) method \citep{efron1992simple}, a non-parametric technique that disentangles intrinsic luminosity correlations from those induced by redshift evolution and observational selection effects.
For a specified form of $g(z)$, $k$ is obtained from the Kendall $\tau$ statistic, which accounts for data truncation by assigning to each source an associated set containing only the objects that could have been observed given the relevant detection threshold \citep{Dainotti:2022rfz, Lenart:2022nip}. We apply the EP method to the L20 and D24 samples to obtain reference values of $k_{\rm X}$ and $k_{\rm UV}$, which are reported in Appendix \ref{app:EP}. However, we do not fix these coefficients in the baseline calibration, for the following reasons.
First, the luminosities entering the EP analysis depend on $D_L$ and therefore, in general, on the cosmological model assumed to convert fluxes into luminosities (see Eq. \eqref{eq:RL_kL}). Consequently, the inferred $k_{\rm X}$ and $k_{\rm UV}$ may themselves depend on the cosmological parameters, as well as on the adopted truncation or detection thresholds \citep{Bryant:2020sls}. The cosmological dependency was investigated in detail in \cite{Lenart:2022nip}, where the evolutionary coefficients were found to be comparatively stable within very large regions of parameter space, $\Omega_m\in (0.15,0.55)$, which of course include those preferred in standard cosmologies.  
Fixing $k_{\rm X}$ and $k_{\rm UV}$ to values inferred under a particular fiducial cosmology can, therefore, reintroduce a degree of circularity into the subsequent cosmological analysis.
In addition, $k_{\rm X}$ and $k_{\rm UV}$ are fully degenerate (see Appendix \ref{app:EP}), so they can be individually constrained when Gaussian priors from the EP method are considered. On the other hand, one can avoid using informative priors by noting that the two evolution coefficients enter the RL relation only through the combination
\begin{equation}\label{eq:alpha}
    \alpha \equiv k_{\rm X} - \gamma k_{\rm UV}\,.
\end{equation}
We therefore treat $\alpha$ directly as an effective evolution parameter (see also \cite{Zhang:2024ndc}). This parametrization captures the full degeneracy between the individual evolution coefficients and avoids the need to fix $k_{\rm X}$ and $k_{\rm UV}$ separately from an EP analysis performed under a specific fiducial cosmology. We leave $\alpha$ as a free parameter with $\alpha\sim\mathcal{U}(0,1)$ and now identify the evolution function with 
\begin{equation}\label{eq:g_alpha}
    g_{\alpha}(z) = \alpha\log(1+z)\,.
\end{equation}
Eq. \eqref{eq:RL_kL} can be rewritten in the compact form
\begin{equation}\label{eq:RL_alpha}
\begin{split}
        \log F_{\rm X} 
    =&  \gamma \log F_{\rm UV} + (\gamma-1)\log (4\pi) + \beta + \\ &+2(\gamma - 1)\log D_L  +
    \alpha \log(1+z)\,,
    \end{split}
\end{equation}
which represents our \textit{baseline} evolution correction.
An analogous logarithmic dependence on redshift arises in the Gaussian-copula approach studied in \citep{Wang:2022hko,Wang:2024nsi,Wu:2025pmx}, where a term proportional to $\alpha\ln (\bar{a} + z)$ is introduced to model the statistical interdependence among $L_{\rm X}$, $L_{\rm UV}$ and $z$, as encoded in their joint probability distribution.

\subsubsection{$\gamma$ and $\beta$ evolution}\label{sec:gb_evo}
Alternative formulations model the redshift evolution directly through the parameters of the RL relation, introducing the following linear relations
\begin{equation}\label{eq:gb_evo}
\gamma(z)=\gamma_0+\gamma_1 f(z)\,,
\qquad
\beta(z)=\beta_0+\beta_1 f(z)\,,
\end{equation}
with $f(z)=(1+z)$ in \citep{Li:2024hed}. This parametrization can be related to the luminosity-evolution model introduced in Sec. \ref{sec:EP}: by comparing Eqs. \eqref{eq:RL_alpha} and \eqref{eq:gb_evo}, one finds that the luminosity-evolution correction corresponds to the restricted case $f(z)=\log(1+z)$, $\gamma_0=\gamma$,
$\gamma_1=0$, $\beta_0=\beta$ and $\beta_1=\alpha$, i.e.
\begin{equation}\label{eq:gb_evo2}
\gamma(z)=\gamma\,,
\qquad
\beta(z)=\beta+\alpha\log(1+z)\,.
\end{equation}
The $\alpha$-correction therefore acts exclusively on the effective normalization of the RL relation, while leaving its slope unchanged.

The relations in Eq. \eqref{eq:gb_evo} are, of course, in contrast with the standard RL relation, in which both the slope $\gamma$ and the intercept $\beta$ are constant over cosmic time. The validity of this assumption has been investigated extensively in recent works, with somewhat different conclusions. The parameterization in Eq. \eqref{eq:gb_evo} has been proposed in \citep{Li:2024hed}, while a closely related parametrization has been considered in \citep{Wu:2025pmx}. In these studies, evidence for evolution is assessed by comparing the calibration parameters inferred from low- and high-redshift subsets of the L20 sample. In particular, \cite{Li:2024hed} report an approximately $4\sigma$ discrepancy in the values of $\gamma$ and $\beta$ obtained from the two redshift regimes when the standard RL relation is assumed, reduced below $2\sigma$ after introducing an explicit redshift dependence in both parameters. In this case, they find $\gamma_1$ and $\beta_1$ to differ from zero at about the $3\sigma$ level.
More recently, \cite{Wu:2025pmx} also found that the coefficients of the standard $L_X-L_{\rm UV}$ relation display an approximately linear dependence on redshift at more than 2$\sigma$ that cannot be fully explained by the selection effects considered in their analysis. After introducing a redshift-dependent relation and calibrating it against measurements of the expansion history, they obtained cosmological constraints consistent with those inferred from CMB observations.

Ref. \cite{Lusso:2025bhy} showed that an apparent redshift dependence of $\gamma$ can arise from low-redshift sources affected by host-galaxy contamination. At $z\lesssim0.7$, the stellar contribution from the host can artificially enhance the inferred UV luminosity, shifting objects towards larger $L_{\rm UV}$ and producing an apparent steepening of the $L_X-L_{\rm UV}$ relation. Once these low-redshift sources are excluded, the slope is found to be consistent with a constant value over the remaining redshift range (see also \cite{Risaliti:2026uum} for a very recent analysis that yields the same conclusions using a new QSO sample). This interpretation is also supported by the general spectral homogeneity of suitably selected QSO populations and by the stability of the UV/X-ray relation found in narrow redshift intervals in previous analyses.
However, \cite{Li:2024hed} showed that, while the low- and high-redshift estimates of $\gamma$ and $\beta$ are consistent when excluding these objects, the QSO sample still prefers a redshift evolution in the quasar calibration parameters regardless of any $z<0.7$ contamination. 

The correspondence in Eqs. \eqref{eq:gb_evo}-\eqref{eq:gb_evo2} is particularly useful when interpreting these consistency tests based on low- and high-$z$ subsamples. Indeed, if the data favour a change in slope between the two redshift regimes, a model with constant $\gamma$ and a purely additive $\alpha\log(1+z)$ correction is, by construction, unable to reproduce such behaviour and therefore cannot remove a discrepancy driven by an evolution of the slope. Allowing $\gamma$ to evolve introduces an additional degree of freedom that tilts the relation in the $\log F_{\rm UV}$--$\log F_{\rm X}$ plane, whereas an evolving $\beta$ shifts it vertically.
Conversely, simultaneously introducing an $\alpha\log(1+z)$ luminosity-evolution term and an independent redshift evolution of $\beta$ with the same functional form would lead to an exact degeneracy, since both modify the normalization of the relation in the same way. Hence, if the low/high-$z$ discrepancy reported by \cite{Li:2024hed} is driven by $\gamma$, the luminosity-evolution correction alone cannot remove it.

The apparently different conclusions reported in the studies discussed above motivate an independent reassessment within our framework. A particularly useful diagnostic concerns the evolution of $\gamma$, since this parameter can be constrained in sufficiently narrow redshift bins without specifying a background cosmology. Indeed, if the difference of $\log D_L$ between the edges of the bins is negligible compared to $\delta_{\rm int}$, the slope can be inferred directly from the observed fluxes, providing a largely cosmology-independent test of its stability.

The situation is different for $\beta$. From the flux-space form of the RL relation (Eq. \eqref{eq:RL}), it is evident that the intercept and the luminosity-distance term are intrinsically coupled. A bin-by-bin analysis of the fluxes alone therefore cannot distinguish evolution of $\beta$ from changes in the distance--redshift relation. However, since in our case $D_L$ is known in each bin from the GP+CCH reconstruction, the intercept in luminosity space can be recovered bin by bin in a fairly cosmology-independent way. Within each bin, where $D_L$ is effectively constant, Eq. \eqref{eq:RL} reduces to $\log F_{\rm X}=\gamma\log F_{\rm UV}+\beta_F$ where $\beta_F=\beta+(\gamma-1)\left[\log(4\pi)+2\log D_L\right]$ is the flux-space intercept, from which $\beta$ follows once $\gamma$ and the reconstructed distance are specified.

On the same line of \cite{Lusso:2025bhy}, we adopt a narrow-redshift-bin analysis to investigate a possible evolution of $\gamma$, whose results are reported in Sec. \ref{sec:results_evo_other}. In particular, we follow the methodology used in \cite{Dainotti:2024bth}, by dividing the QSO calibration sample into sufficiently narrow redshift intervals such that $\Delta\log D_L < \delta_{\rm int}$. As our fiducial choice, we adopt a binning prescription based on intervals of $\log[1/(1+\Delta z)]$, with $\Delta z=0.042$, and require at least 10 sources in each bin as a minimum statistics criterion. Within each bin, we fit the RL relation and obtain the corresponding value of $\gamma$. To assess the sensitivity of the inferred slope to outliers, we consider two $\sigma$-clipping thresholds, $\sigma_{\rm clip}=1.5$ and $\sigma_{\rm clip}=3$.
The latter retains a larger fraction of the original sample and therefore offers a useful test of the robustness of the results to the aggressiveness of the outlier rejection.
Similarly to the methodology adopted in \citep{Dainotti:2024aha}, we have checked that the subsample we obtain is consistent with the initial parent population sample with the Anderson--Darling test \citep{ADtest}.
For a full description of the methodology, we refer the reader to \cite{Dainotti:2024bth} and also to \cite{Dainotti:2024aha} for the $\sigma$-clipping technique.

\subsubsection{Non-constant intrinsic scatter}\label{sec:delta_evo}
Another possible extension of the standard RL relation is to relax the assumption of a constant intrinsic scatter. Indeed, a potential concern of current QSO analyses is that $\delta_{\rm int}$ is mainly calibrated at low redshift, where the observed QSO population is broader and more heterogeneous, and then extrapolated to substantially higher redshift. If the high-$z$ population differs statistically from the low-$z$ one, a single constant value of $\delta_{\rm int}$ may not provide an adequate description over the full redshift range. Several previous studies pointed out this possibility \citep{Li:2021esk, Li:2022inq, Rankine:2023yhf, Li:2024hed, Chira:2025jeu, Gao:2026txo, Risaliti:2026uum}.

A first source of such a variation can be observational selection. Since QSO samples are flux-limited, the limiting flux corresponds to increasingly high luminosities at higher redshift, so that only the brightest sources can be detected. As a consequence, the observed population becomes progressively more restricted and potentially more homogeneous with increasing redshift: low-$z$ samples span a broader range of source properties, whereas the highest-$z$ samples are dominated by the most luminous and massive quasars. Even if the underlying QSO physics were unchanged, this selection effect could reduce the observed dispersion of the $L_{\rm X}-L_{\rm UV}$ relation at high $z$, since only a limited portion of the parent luminosity distribution is sampled. 

At the same time, a physical contribution to the evolution of the scatter cannot be excluded. The intrinsic dispersion of the $L_{\rm X}-L_{\rm UV}$ relation is expected to reflect, at least in part, differences in the physical state of the accretion flow and corona, together with effects associated to variability, geometry, and orientation \citep{Signorini:2023nyd}. If the distribution of these properties evolves with cosmic time, the dispersion may change even at fixed luminosity.

A redshift dependence of $\delta_{\rm int}$ may therefore arise from an effective evolution of the QSO population, from redshift-dependent selection effects, or from a combination of the two.
This motivates us to explicitly test the assumption of a constant intrinsic scatter.

We first parametrize it as a function of the redshift alone, $\delta_{\rm int}(z)$ (see also \cite{Gao:2026byz} for a recent work), considering a logarithmic evolutionary form,
\begin{equation}\label{eq:delta_z}
    \log\delta_{\rm int}(z) = \delta_0 + a_z\log(1+z)\,.
\end{equation}
For the reasons explained above, it may also be useful to allow for an additional dependence on the flux, since fainter objects may be affected by Eddington bias near the detection limit, residual absorption and contamination or underestimated faint X-ray errors.
We therefore consider a more flexible parametrization in which the intrinsic scatter depends jointly on redshift and flux, $\delta_{\rm int}(z,F_{\rm UV})$. Letting the scatter depend on $F_{\rm UV}$ rather than $F_{\rm X}$ is the right choice when calibrating in X-ray flux space (as it is the case here, see Sec. \ref{sec:calib}) because conditioning the scatter on the dependent variable would bias the fit. We thus model the logarithm of the intrinsic scatter as
\begin{equation}\label{eq:delta_zF}
\begin{split}
\log \delta_{\rm int}(z,F_{\rm UV}) = & \delta_0+a_z\log(1+z) + \\ & + a_F \left[
\log F_{\rm UV} -\left\langle\log F_{\rm UV}\right\rangle
\right]\,,
\end{split}
\end{equation}
or, equivalently,
\begin{equation}\label{eq:delta_zFexp}
\delta_{\rm int}(z,F_{\rm UV}) =
10^{\left[\delta_0+a_z Z+a_F U_F\right]}\,,
\end{equation}
with $Z=\log (1+z)$ and $U_F = \log F_{\rm UV} - \left\langle\log F_{\rm UV}\right\rangle$.
With this convention, $a_z<0$ corresponds to a decreasing scatter with increasing redshift, while the sign of $a_F$ determines the flux dependence: $a_F>0$ implies a larger scatter for brighter UV sources, whereas $a_F<0$ implies a larger scatter for fainter ones. Centering the flux variable around its mean helps reduce correlations between the normalization and flux-dependent terms. 
Finally, modelling $\log\delta_{\rm int}$ rather than $\delta_{\rm int}$ itself guarantees a positive intrinsic scatter and prevents the fit from exploring unphysical values, without requiring restrictive priors to enforce positivity. In this notation, $a_z$ and $a_F$ act as power-law indices describing the scatter evolution, while $\delta_0$ sets the intrinsic scatter for $z=0$ and $U_F=0$ (see Eq. \eqref{eq:delta_zFexp}), which is expected to be negative, since the intrinsic scatter is sub-dex ($\delta_{\rm int} \approx 0.20-0.25$, i.e. $\delta_0\approx -0.6$). We use sufficiently large flat priors on all these parameters: $\delta_0\sim\mathcal{U}(-2,0)$, $a_z\sim\mathcal{U}(-1,1)$ and $a_F\sim\mathcal{U}(-1,1)$.
We will test both the $\delta_{\rm int}$ evolutions, Eqs. \eqref{eq:delta_z} and \eqref{eq:delta_zF}, in Sec. \ref{sec:results_evo_other}.

\subsection{Distance ladder extension}\label{sec:ext}
Once the standard or evolution-corrected UV/X-ray relation has been calibrated at $z\leq z_{\rm cal}$, the posterior in Eq. \eqref{eq:joint_post} can be propagated to the full quasar samples, extending up to $z\simeq7.5$ to construct our Hubble diagram.
The extension to high redshifts relies on the assumption that the calibrated relation, $p\big(\gamma,\beta,\delta_{\rm int},\alpha\mid\mathcal{D}_{z\leq z_{\rm cal}}\big)$, remains valid over the full redshift range. In particular, it assumes that any residual redshift evolution is adequately described by the single parameter $\alpha$ and that the intrinsic dispersion calibrated at low redshift can be extrapolated beyond $z_{\rm cal}$.

Taking the most general case including the evolution correction, if one inverts Eq. \eqref{eq:RL_alpha}, the luminosity distance of the $i$-th quasar can be obtained as follows
\begin{equation}\label{eq:logdl}
\begin{split}
\log D_{L,i} = &
 [\log F_{{\rm X},i} - \gamma \log F_{{\rm UV},i} -
\beta - \left(\gamma-1\right)\log(4\pi) - \\ & - \alpha\log(1+z_i)] / (2(\gamma-1))\,,
\end{split}
\end{equation}
recalling that the standard case is recovered simply by setting $\alpha=0$. For every posterior sample $\mu =1,...,N_{\rm samp}$,
\begin{equation}\label{eq:theta}
    \boldsymbol{\theta}^{(\mu)}
    =
    \left\{
        \gamma^{(\mu)},
        \beta^{(\mu)},
        \delta_{\rm int}^{(\mu)},
                \alpha^{(\mu)}
    \right\}\,,
\end{equation}
we compute the conditional mean distance vector
\begin{equation}
    m_i^{(\mu)}
    =
    \log D_{L,i}
    \left(
        \gamma^{(\mu)},
        \beta^{(\mu)},
        \alpha^{(\mu)}
    \right)\,
    \label{eq:logdl_chain}
\end{equation}
using measured central values of $\log F_{{\rm X},i}$ and $\log F_{{\rm UV},i}$. The reconstructed Hubble diagram is defined as the posterior mean
\begin{equation}\label{eq:mean_logdl}
    \overline{\log D_{L,i}}
    =
    \frac{1}{N_{\rm samp}}
    \sum_{\mu=1}^{N_{\rm samp}}
    m_i^{(\mu)}\,.
\end{equation}
The posterior median may alternatively be adopted when the distribution of $\log D_{L,i}$ is significantly non-Gaussian. However, we explicitly checked that the normalized mean-median shift is below $0.04$ for all objects, while the absolute skewness and excess kurtosis remain below $\approx$ $0.19$ and $0.08$, respectively. Moreover, the empirical $1\sigma$ and $2\sigma$ coverage fractions are consistent with the Gaussian expectations of $68.27\%$ and $95.45\%$. These results support the use of a Gaussian compression of the reconstructed Hubble diagram in terms of its posterior mean and covariance matrix, which will be detailed in the following Section.

\subsection{Error budget and covariance treatment}\label{sec:errors}
The covariance matrix of the reconstructed luminosity distances can be decomposed as
\begin{equation}\label{eq:C_comp}
{C}_{\log D_L} = {C}_{\rm cal} + {C}_{\rm meas} + {C}_{\rm int}\,,
\end{equation}
which follows directly from the conditional covariance formula,
\begin{equation}\label{eq:C_law}
    \mathrm{Cov}(\mathbf{d})
    =
    \mathbb{E}_{\boldsymbol{\theta}}
    \left[
        \mathrm{Cov}
        \left(
            \mathbf{d}
            \mid
            \boldsymbol{\theta}
        \right)
    \right]
    +
    \mathrm{Cov}_{\boldsymbol{\theta}}
    \left[
        \mathbb{E}
        \left(
            \mathbf{d}
            \mid
            \boldsymbol{\theta}
        \right)
    \right]\,,
\end{equation}
where $d_i \equiv \log D_{L,i}$ and $\boldsymbol{\theta}$ denotes the set of calibration parameters in Eq. \eqref{eq:theta}.
The first term in Eq. \eqref{eq:C_law} contains the conditional observational and intrinsic uncertainties, $C_{\rm meas}$ and $C_{\rm int}$.
At fixed calibration parameters, the conditional variance of the $i$-th luminosity distance is obtained by propagating the observational errors and intrinsic dispersion. From Eq. \eqref{eq:logdl}, since
\begin{equation}
    \frac{\partial \log D_{L,i}}
    {\partial \log F_{{\rm X},i}}
    =
    \frac{1}{
        2(\gamma-1)
    }\,, \qquad 
    \frac{\partial \log D_{L,i}}
    {\partial \log F_{{\rm UV},i}}
    =
    -\frac{\gamma}{
        2(\gamma-1)
    }\,,
\end{equation}
the conditional variance for the posterior sample $\mu$ is
\begin{equation}\label{eq:C_V}
    V_i^{(\mu)}
    =
    \frac{\sigma_{\log F_{{\rm X},i}}^2
        +
        \left(\gamma^{(\mu)}\right)^2
        \sigma_{\log F_{{\rm UV},i}}^2}{4\left(\gamma^{(\mu)}-1\right)^2} + \left(\delta_{\rm int}^{(\mu)}\right)^2\,,
\end{equation}
where the first term gives $C_{\rm meas}$ and the second $C_{\rm int}$. The mean conditional covariance is therefore
\begin{equation}\label{eq:C_cond}
    C_{{\rm cond},ij}
    =
    \delta_{ij}
    \frac{1}{N_{\rm samp}}
    \sum_{\mu=1}^{N_{\rm samp}}
    V_i^{(\mu)} = C_{{\rm meas},ij} + C_{{\rm int},ij}\,.
\end{equation}
The second term in Eq. \eqref{eq:C_law} accounts for the covariance induced by the calibration parameters and is estimated directly from the MCMC samples as (see also Eq. \eqref{eq:C_obs})
\begin{equation}\label{eq:C_calib}
    C_{{\rm cal},ij}
    =
    \frac{1}{N_{\rm samp}-1}
    \sum_{\mu=1}^{N_{\rm samp}}
    \left(
        m_i^{(\mu)}
        -
        \bar{d_i}
    \right)
    \left(
        m_j^{(\mu)}
        -
        \bar{d_j}
    \right)\,,
\end{equation}
where $m_i^{(\mu)}$ is defined in Eq. \eqref{eq:logdl_chain} and $\bar{d_i}$ is the quantity in Eq. \eqref{eq:mean_logdl}.
This contribution is generally non-diagonal, since all QSOs depend on the same calibration parameters. In particular, the normalization $\beta$ induces an approximately coherent distance shift, whereas, for the evolution-corrected relation, the uncertainty on $\alpha$ generates redshift-dependent correlations whose amplitude increases with $\log(1+z)$.

The total covariance matrix of the reconstructed QSO Hubble diagram in Eq. \eqref{eq:C_comp} can thus be rewritten, component by component, as
\begin{equation}\label{eq:C_calib_ext_comp}
    C_{\log D_L,ij}
    =
    C_{{\rm cal},ij}
    +
    \delta_{ij}
    \left\langle
        V_i
    \right\rangle\,.    
\end{equation}
Previous analyses of the QSO Hubble diagram have generally focused on the diagonal error budget, neglecting the correlations induced by the common calibration parameters. This can represent an inaccurate approximation, since all reconstructed distances inherit uncertainties from the same posterior distribution of $\gamma$, $\beta$, and, when included, the evolution parameter adopted.

As a cross-check of our posterior-based covariance estimate, we therefore also propagate the uncertainties analytically, including correlation among the calibration parameters (see \cite{Wang:2022hko} for a similar approach) with
\begin{equation}\label{eq:errprop}
    \sigma^{2}_f = \sum_{i} \Big(\frac{\partial f}{\partial x_i}\Big)^{2} \sigma^{2}_{x_i} + 2 \sum_{i<j} \frac{\partial f}{\partial x_i}\frac{\partial f}{\partial x_j}\mathrm{Cov}(x_i, x_j)\,.
\end{equation}
We explicitly verified that the resulting total variance, including the intrinsic dispersion, agrees with the diagonal of the full covariance matrix derived from the posterior samples (see Sec. \ref{sec:results_cosmo}). This confirms that the analytic propagation reproduces the posterior-based estimate once correlations among the calibration parameters are consistently included.
We anticipate here that the dominant cross-covariance contribution arises from the strong anti-correlation between $\gamma$ and $\beta$ (see Sec. \ref{sec:calib_results})\footnote{The cross-covariance terms involving $\delta_{\rm int}$ were explicitly verified to be negligible, consistently with the corresponding two-dimensional posterior contours.}. The corresponding covariance term therefore partially cancels the individual variance contributions, reducing the total propagated uncertainty. Neglecting this correlation would therefore lead to an appreciable overestimation of the diagonal error budget.
A detailed analysis of the covariance matrix components and their impact on the goodness of fit (see Sec. \ref{sec:cosmo}) is presented in Sec. \ref{sec:cov_tests}.

\subsection{Cosmological application}\label{sec:cosmo}

The methodology described in the previous sections provides a set of calibrated QSO luminosity distances extending up to $z\simeq7.5$, obtained under different assumptions concerning the adopted data sample, redshift-evolution model and covariance treatment. The natural next step is therefore to assess the cosmological information encoded in these reconstructed distances.

It is well known that QSO Hubble diagrams based on the standard UV/X-ray relation have been reported to exhibit departures from the predictions of a flat $\Lambda$CDM model, particularly at $z\gtrsim1.5$ (see, e.g., \citep{Risaliti:2018reu,Lusso:2020pdb, Bargiacchi:2021fow, Sacchi:2022ofz, Bargiacchi:2023rfd}). A similar trend has also been observed in an independent analysis of a sample of $\sim$7000 AGN \citep{Dutra:2025tqo}. However, several studies have shown that the statistical significance of these deviations can be substantially reduced, and in some cases removed, once redshift evolution or sample-dependent systematics are taken into account (see, e.g., \citep{Khadka:2021xcc, Khadka:2022aeg, Li:2022inq, Wang:2022hko, Li:2024hed, Wu:2025pmx}). This motivates us to assess how the calibrated luminosity distances derived in this work compare with the flat $\Lambda$CDM prediction and, in particular, whether the inferred level of consistency depends on the adopted treatment of QSO evolution and errors. To this end, we use the following statistical methods:

\textbf{\textit{$\chi^2$ statistics.}} As a first global diagnostic, we compute the reduced chi-square with respect to a reference flat $\Lambda$CDM model with $\Omega_m=0.3$ and $H_0=70\,\kms$,
\begin{equation}\label{eq:red_chi2}
\chi^2_{\rm red} = \frac{\chi^2}{N_{\rm dof}}\,,
\end{equation}
where, at this stage, no cosmological parameter is fitted to the QSO data. We therefore take $N_{\rm dof}=N_{\rm data}$. The corresponding chi-square is
\begin{equation}
\chi^2 = r^{T}C^{-1}r\,,
\end{equation}
where $r$ is the residual vector between the reconstructed QSO luminosity distances in Eq. \eqref{eq:mean_logdl} and the reference cosmological model, and $C$ is given in Eq. \eqref{eq:C_comp}.

\textbf{\textit{Binned residuals.}} Since $\chi^2$ is a global statistic, it does not identify the redshift ranges that contribute most strongly to any possible discrepancy. We therefore complement it with a binned analysis of the residuals as a function of redshift. To reduce arbitrariness in the bin definition, we adopt a binning scheme analogous to that presented in Sec. \ref{sec:gb_evo}, with intervals of $\log[1/(1+\Delta z)]$. This binning technique was previously adopted in \citep{Dainotti:2024aha}.
At high redshift, where the source density is low, adjacent bins are merged so that each bin contains at least 10 objects.
Within each bin, we compute the covariance-weighted mean residual: for a residual vector $r_b$ and covariance sub-matrix $C_b$ corresponding to the objects in the bin, the weighted mean and its uncertainty are calculated as
\begin{equation}\label{eq:res_lcdm}
\bar r_b = \frac{\mathbf{1}^{T}C_b^{-1}r_b}{\mathbf{1}^{T}C_b^{-1}\mathbf{1}}\,, \qquad
\sigma_{\bar r_b} = \left(\mathbf{1}^{T}C_b^{-1}\mathbf{1}\right)^{-1/2}\,,
\end{equation}
where $\mathbf{1}$ is the $N_b$-dimensional vector of ones.
We assign to each bin the mean redshift of its objects, $\bar z_b$.
We then inspect the quantity $\tilde{\Delta}_b (\bar z_b) = \bar r_b/\sigma_{\bar r_b}$ in order to identify the redshift ranges that provide the largest contribution to any deviation from $\Lambda$CDM. The absolute significance of individual bins necessarily depends to some extent on the adopted binning, but the use of the $\log[1/(1+\Delta z)]$ construction provides a uniform prescription that reduces the arbitrariness associated with ad-hoc fixed-width or equipopulated schemes.

Furthermore, we also analyze the whitened residuals, defined as
\begin{equation}\label{eq:white_res}
w = L^{-1}r, \qquad C=LL^T\,.
\end{equation}
Analogously to the discussion made for the likelihood assumption test in Sec. \ref{sec:like_test}, if both the reference cosmological model and the adopted covariance matrix provide an adequate description of the data, the components of $w$ are expected to behave approximately as independent draws from a standard normal distribution, $\mathcal N(0,1)$. Since $\sum_i w_i^2=\chi^2$, the whitened residuals therefore provide a complementary diagnostic of whether the full residual vector is statistically consistent with the assumed covariance structure.

\textbf{\textit{Cosmological fits.}} Finally, we use the sets of reconstructed $\log D_L(z)$ obtained from both the standard and the $\alpha$-corrected RL relation to investigate their impact on cosmological parameter constraints. We fit the flat $\Lambda$CDM model and a simple extension of it, the flat XCDM model with a constant dark energy equation of state parameter $w_X$ \citep{Turner:1997npq}, which is allowed to differ from the cosmological constant value $w_\Lambda=-1$. In the former case, we assess how these high-$z$ probes constrain $\{\Omega_m,H_0\}$, by evaluating Eq. \eqref{eq:DL} with
\begin{equation}
H(z) = H_0 \left[\Omega_m(1+z)^3 + 1-\Omega_m\right]^{1/2}\,.
\end{equation}
In the latter case, we constrain $\{\Omega_m, w_X\}$ using
\begin{equation}
H(z) = H_0 \left[\Omega_m(1+z)^3 + (1-\Omega_m)(1+z)^{3(1+w_X)}\right]^{1/2}\,,
\end{equation}
with fixed $H_0$. We first consider $H_0=70\,\kms$, and then evaluate how a CMB-based determination or a distance ladder estimate of the Hubble parameter can affect our results. In particular, we choose $H_0=67.2\,\kms$ \citep{SPT-3G:2025bzu} and $H_0=73.5\,\kms$ \citep{H0DN:2025lyy}, respectively.
We use a Gaussian likelihood of the form in Eq.
\eqref{eq:like_multi} adopting either the diagonal (uncorrelated) or the full (correlated) covariance matrix of the reconstructed $\log D_L$, and impose flat priors for all the fitted parameters: $\Omega_m\sim\mathcal{U}(0,1),  H_0\sim\mathcal{U}(30,100), w_X\sim\mathcal{U}(-4,0)$.

To fully exploit the constraining power provided by current high-$z$ probes, we repeat this analysis by combining QSOs with the GRB luminosity distances obtained in \cite{Favale:2024lgp}. In this case, it is worth noticing that since GRBs and QSOs are calibrated on the same CCH data set, their calibrated distances are expected to be correlated to some degree through the common calibration. For simplicity, we neglect these cross-correlations and treat the two probes as independent, i.e., we build the joint likelihood as the product of the individual ones.

\section{Results and Discussion}\label{sec:results}
In this Section, we present and discuss the results obtained from the methodology described in Sec. \ref{sec:method}. We begin by calibrating the QSO relation, then we assess the impact of different likelihood assumptions and redshift-evolution functions, and finally examine the cosmological implications of the resulting extended distance ladder.

\subsection{Low-$z$ calibration results}\label{sec:calib_results}
We use the GP-reconstructed shapes of $\log D_L(z)$ to calibrate the UV/X-ray relation for both L20 and D24 QSO samples (see Sec. \ref{sec:calib}). We start by adopting the Gaussian likelihood in Eq. \eqref{eq:like_multi} and subsequently test the validity of this assumption by studying the distribution of the normalized residuals defined in Eq. \eqref{eq:norm_res}. For completeness, we also repeat the analysis in the uncorrelated case using Eq. \eqref{eq:calibration_likelihood}. The full procedure is described in Sec. \ref{sec:like_test}.

\subsubsection{Standard relation}\label{sec:results_standard}
First, in Table \ref{tab:calib_1}, we present the calibration results of the standard RL relation using the fiducial Gaussian likelihood, $\ln \mathcal{L}_{\rm cal}$, which can be directly compared with previous literature. For instance, using the L20 sample, \cite{Li:2021onq} obtained $\gamma=0.648\pm0.007$, $\beta=7.735\pm0.244$, and $\delta_{\rm int}=0.235^{+0.003}_{-0.004}$, while \cite{Lenart:2022nip} found $\gamma=0.648\pm0.009$, $\beta=6.817\pm0.265$, and $\delta_{\rm int}=0.231\pm0.004$. Similar values have also been obtained from GP-based calibrations using SNIa, such as those reported in \cite{Wang:2024nsi}, which read $\gamma=0.650\pm0.010$, $\beta=7.16\pm0.32$, and $\delta_{\rm int}=0.236\pm0.004$. Overall, these results consistently favour $\gamma\simeq0.6$ and an intrinsic dispersion of $\delta_{\rm int}\simeq0.23$ for L20, in agreement with \cite{Lusso:2020pdb}.

D24 sample reports a much smaller dispersion, $\delta_{\rm int}=0.096\pm0.003$ \cite{Dainotti:2024aha}, consistent within 2$\sigma$ with our estimate, $\delta_{\rm int}=0.090\pm0.002$. Since the two results are obtained from the same data, their errors are not independent, and we quote the difference in units of the larger uncertainty. This smaller scatter is expected from the construction of the sample.

For L20, the constraints obtained with correlated and uncorrelated errors remain mutually consistent within $\sim$1$\sigma$.
D24 shows slightly larger shifts in $\gamma$ and $\beta$, but they are at the 1.5 and 1.6$\sigma$, respectively, reflecting the greater sensitivity of a lower-scatter relation to the details of the covariance treatment. A similar robustness is found with respect to the CCH input entering the GP reconstruction: using the full CCH covariance matrix instead of its diagonal approximation produces no significant change in the reconstructed $\log D_L(z)$ and, consequently, in the calibrated RL parameters. We also verified that the reconstruction remains essentially unchanged when the CCH measurements are replaced by the corresponding mean $H(z)$ trend predicted by a fiducial $\Lambda$CDM model. This indicates that, while the low-redshift calibration remains fully model independent when based on the CCH measurements, its outcome is only weakly sensitive to the detailed covariance structure and mean trend of the CCH anchor at the current level of precision. 

\begin{figure*}
    \centering
    \includegraphics[width=\columnwidth]{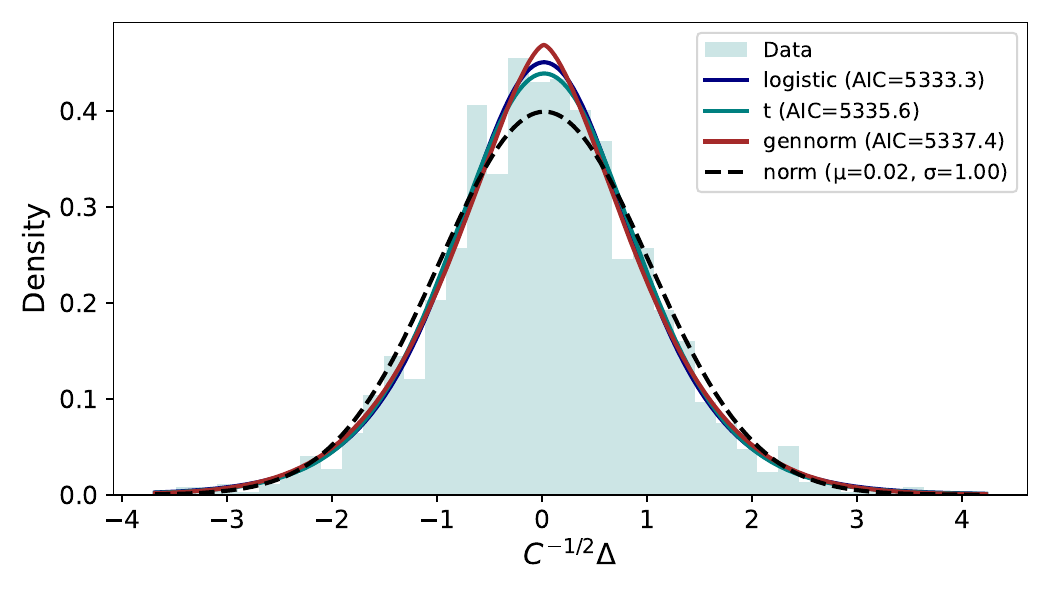}\includegraphics[width=\columnwidth]{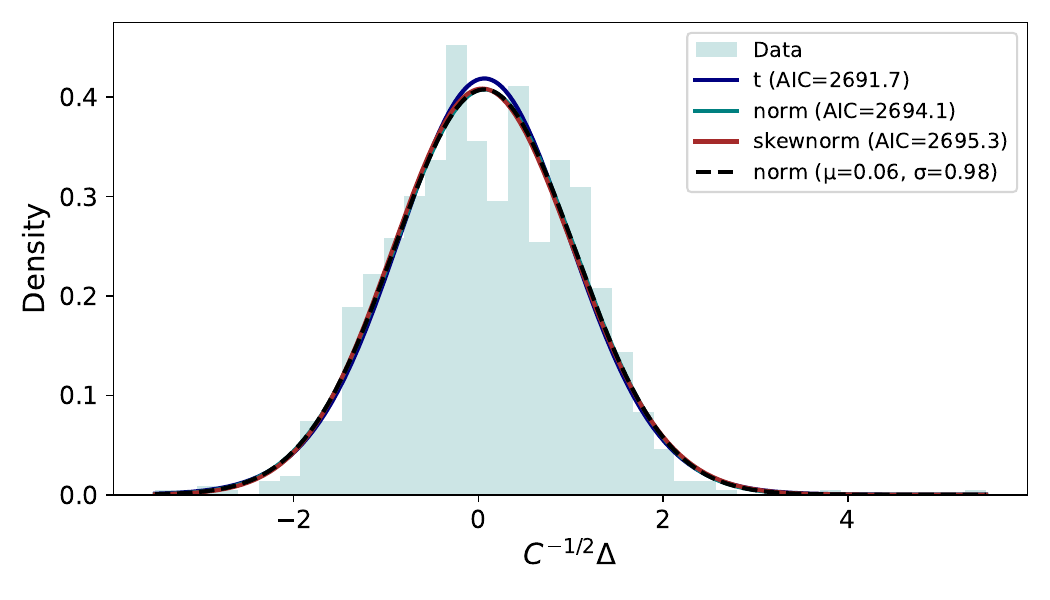}
    \caption{Histograms of the normalized residuals $\tilde{r}$ defined in Eq. \eqref{eq:norm_res} for L20 (left) and D24 (right) samples from the standard RL relation. The three highest-ranked best-fitting distributions are overplotted. The black dashed line represents the best-fit Gaussian distribution.}
    \label{fig:like_test}
\end{figure*}

\begin{table}[h]
\caption{Constraints at 68\% C.L. on the parameters of the standard RL relation obtained from the calibration method with GP+CCH at $z\leq z_{\rm cal}$. For each sample, we show uncorrelated (first row) and correlated (second row) case, assuming a Gaussian distribution of the normalized residuals, cf. Eqs. \eqref{eq:calibration_likelihood} and \eqref{eq:like_multi}.}\label{tab:calib_1}
\centering
\begin{tabular}{lccc}
\toprule
Errors & $\gamma$ & $\beta$ & $\delta_{\rm int}$ \\ \hline
\midrule
\multicolumn{4}{c}{L20} \\ \hline
Uncorr. & $0.647\pm0.010$ & $6.83\pm0.30$ & $0.235\pm0.004$   \\
 Corr. & $0.637\pm0.011$ & $7.15\pm0.33$ & $0.235\pm0.004$\\ \hline
 \multicolumn{4}{c}{D24} \\ \hline
 Uncorr. & $0.640\pm0.006$ & $7.04\pm0.17$ & $0.090\pm0.002$  \\
 Corr. & $0.626\pm0.007$ & $7.48\pm0.21$ & $0.090\pm0.002$  \\
\bottomrule
\end{tabular}
\end{table}
We next use the best-fitting calibration parameters to test the Gaussianity assumption of the likelihood. As described in Sec. \ref{sec:like_test} and following the approach adopted in \citep{Dainotti:2024gca,Dainotti:2023bwq,Bargiacchi:2023jse}, we first examine the skewness and excess kurtosis of the normalized residuals in Eq. \eqref{eq:norm_res}, finding that none of the cases under study is able to recover null values for both quantities. We therefore proceed by searching for the probability distribution that best describes the residuals. The results, reported for the three highest-ranked candidate distributions, are summarized in Table \ref{tab:like_test_standard} and shown in Figure \ref{fig:like_test}.
\begin{table}[h]
\caption{Top 3 best-fit distributions, $f(p)$, as results of the normalized residuals test for L20 and D24. We report only the correlated case for the sake of brevity, although the conclusions remain unchanged considering diagonal errors. For the best-fitting distribution, we show the corresponding parameters $p$ ($\hat{x}$ and $s$ for the logistic, $\nu$ and $s$ for the Student's $t$). gennorm and skewnorm refer to the generalised and skewed normal distribution, respectively.}\label{tab:like_test_standard}
\begin{tabular}{lcccc}
\toprule
 $f(p)$ & $\ln\mathcal{L}_{max}$ & AIC & BIC & $\{p\}$ \\ \hline
\midrule 
\multicolumn{5}{c}{L20} \\ \hline
 logistic & $-$2664.6 & 5333.3  & 5344.4 & (0.02, 0.55) \\ 
  t & $-$2664.8 &	5335.6 & 5352.2 &  \\
  gennorm & $-$2665.7 &	5337.4 &5354.1 & 	 \\ \hline
 \multicolumn{5}{c}{D24} \\ \hline
 t & $-$1342.8 & 2691.7 & 2706.3 & (31.14, 0.94) \\
  norm & $-$1345.1 & 2694.1 & 2703.8 &  \\
  skewnorm & $-$1344.7 & 2695.3 & 2709.9 &  \\ 
\bottomrule
\end{tabular}
\end{table}

Based on the maximum likelihood and information criteria, with smaller AIC and BIC values indicating a preferred model, we find that L20 and D24 residuals are best described by a logistic and a Student's $t$ distribution, respectively. The same conclusion is obtained when only diagonal errors are considered. These results agree with previous works \citep{Bargiacchi:2023jse, Dainotti:2024gca}. In particular, by computing $\Delta \rm{BIC} = \mathrm{BIC_{norm}} - \mathrm{BIC_{bf}}$, we obtain $\Delta \rm{BIC} = 36.4$ for L20 and $\Delta \rm{BIC} = 2.4$ for D24. According to the Jeffreys' scale \citep{Jeffreys:1939xee}, these values correspond to \textit{very strong} and \textit{positive evidence}, respectively, in favour of the best-fitting distribution over the normal one.
We therefore recalibrate the standard RL relation using these alternative likelihoods (based on Eqs. \eqref{eq:logistic} and \eqref{eq:studentst}), and compare the resulting constraints with the fiducial Gaussian case. From Table \ref{tab:calib_1_like}, we can see that the inferred calibration parameters remain overall consistent with those reported in Table \ref{tab:calib_1}. In particular, for L20 the shifts are all below 0.2$\sigma$, while for D24 they remain below 0.5$\sigma$ except for the scatter in the correlated case, $\delta_{\rm int} = 0.114_{-0.012}^{+0.010}$, which shows a discrepancy of 2$\sigma$ with respect to the Gaussian result and a $\sim$10\% increase of its uncertainty. This difference reflects the heavier tails of the Student's $t$ distribution, which assign greater probability to extreme residuals, modifying their influence on the inferred intrinsic dispersion. As explained in Sec. \ref{sec:like_test}, for finite degrees of freedom $\nu$, its variance is related to the scale parameter $s$ through $\sigma^2=s^2\nu/(\nu-2)$, which exceeds $s^2$ for $\nu>2$. The resulting change in the effective treatment of large residuals can therefore shift the inferred value of $\delta_{\rm int}$ relative to the Gaussian case.
Nonetheless, none of the calibration parameters exhibits a significant statistical deviation once the likelihood form is varied. We therefore conclude that, despite the presence of mild departures from Gaussianity in the residuals, the calibration is sufficiently robust to the likelihood choice that the Gaussian likelihood can be retained as our fiducial treatment.

\begin{table}
\caption{Same as in Table \ref{tab:calib_1}, but using alternative likelihoods for the calibration fitting analyses (logistic distribution for L20 and Student's $t$ for D24). See Sec. \ref{sec:calib_results} for more details.}\label{tab:calib_1_like}
\begin{tabular}{lccc}
\toprule
  Errors & $\gamma$ & $\beta$ & $\delta_{\rm int}$ \\ \hline
\midrule
\multicolumn{4}{c}{L20} \\ \hline
 Uncorr.& $0.646\pm0.009$ & $6.87\pm0.28$ & $0.233\pm0.005$  \\
  Corr.& $0.633\pm0.011$& $7.26\pm0.32$& $0.232\pm0.005$  \\ \hline
  \multicolumn{4}{c}{D24} \\ \hline

Uncorr. & $0.641\pm0.006$ & $7.01\pm0.17$ & $0.090\pm0.003$ \\
Corr. & $0.629\pm0.007$ & $7.38\pm0.20$ & $0.114_{-0.012}^{+0.010}$  \\
\bottomrule
\end{tabular}
\end{table}

\subsubsection{Baseline evolution-corrected relation}\label{sec:results_evo}
\begin{figure*}
    \centering
    \includegraphics[width=0.5\linewidth]{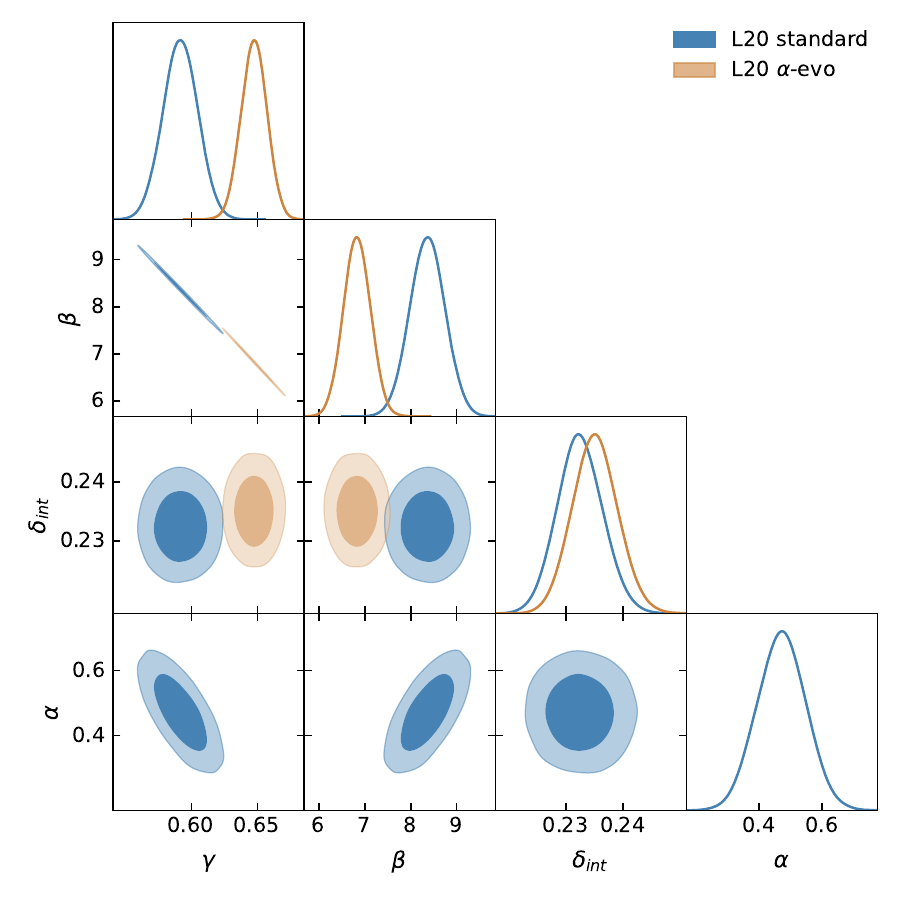}\includegraphics[width=0.5\linewidth]{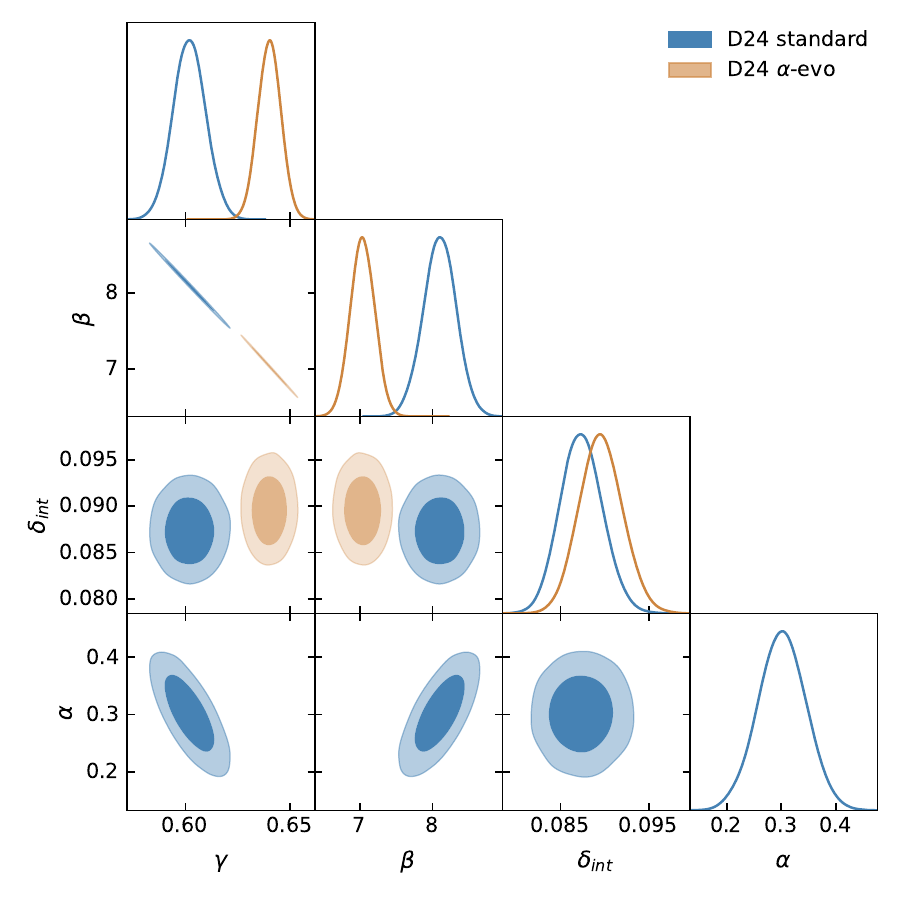}
    \caption{One-dimensional and two-dimensional posterior distributions at 68\% and 95\% C.L. obtained from the calibration of the UV/X-ray relation for L20 (left panel) and D24 (right panel) samples at $z\lesssim2$ using the Gaussian likelihood. We show both the standard and the redshift-evolution corrected case with the $\alpha$ parametrization. These results correspond to our baseline calibration fitting parameters. See the main text in Secs. \ref{sec:results_standard} -- \ref{sec:results_evo} for more details.}
    \label{fig:mcmc}
\end{figure*}

Following the discussion in Sec. \ref{sec:EP}, we adopt Eq. \eqref{eq:RL_alpha} as our baseline parametrization for redshift evolution and test it against the standard UV/X-ray relation. We therefore repeat the calibration procedure including $\alpha$ as an additional free parameter. The resulting best-fit constraints are reported in Table \ref{tab:calib_2}, while the corresponding one-dimensional and two-dimensional posterior distributions are shown in Figure \ref{fig:mcmc}, together with the standard relation results presented Sec. \ref{sec:results_standard}. For both QSO samples, the CCH calibration favours a non-zero evolution parameter, with $\alpha$ differing from zero at a significance of $\sim$6--7$\sigma$. In particular, we obtain $\alpha = 0.443\pm0.075$ and $\alpha=0.329\pm0.045$ for L20 and D24, respectively, in the correlated case. This preference is further supported by the model-comparison statistics: relative to the standard RL relation, the evolution-corrected model yields $\Delta$BIC = 30.5 for L20 (consistent with findings in \cite{Wang:2022hko}) and $\Delta$BIC = 38.9 for D24. These values provide very strong evidence in favour of the $\alpha$-corrected parametrization defined in Eq. \eqref{eq:g_alpha}.
We recall here that this parametrization is adopted to absorb the full degeneracy between the individual evolutionary coefficients $k_{\rm X}$ and $k_{\rm UV}$ entering the EP method (cf. Eq \eqref{eq:alpha}), thereby avoiding the need to impose informative Gaussian priors on them during the calibration. As a complementary cross-check, before fitting the $\alpha$ model, we also applied the EP method to the L20 and D24 samples, inferred the corresponding $k_{\rm X}$ and $k_{\rm UV}$ coefficients, and recalibrated the RL relation after correcting the luminosities for their inferred evolution. Since this procedure provides an alternative implementation of the same underlying evolutionary correction rather than our fiducial parametrization, we report the corresponding constraints and results in Appendix \ref{app:EP}.
\begin{table}[h]
\caption{Constraints at 68\% C.L. on the parameters of the redshift-evolving RL relation adopting the $\alpha$ parametrization and a Gaussian likelihood. For each sample, we report the results obtained considering uncorrelated (first row) and correlated (second row) errors. See Sec. \ref{sec:results_evo} for more details.}\label{tab:calib_2}
\resizebox{\columnwidth}{!}{%
\begin{tabular}{lcccc}
\toprule
Errors & $\gamma$ & $\beta$ & $\delta_{\rm int}$ & $\alpha$\\ \hline
\midrule
\multicolumn{5}{c}{L20} \\ \hline
Uncorr. & $0.592\pm0.013$ & $8.36\pm0.38$ & $0.233\pm0.004$ & $0.472\pm0.077$   \\
Corr. & $0.585\pm0.014$ & $7.98\pm0.40$ & $0.232\pm0.005$ & $0.443\pm0.075$\\ \hline
 \multicolumn{5}{c}{D24} \\ \hline
Uncorr. & $0.602\pm0.008$ & $8.10\pm0.23$ & $0.087\pm0.002$ & $0.301\pm0.045$  \\
Corr. & $0.600\pm0.009$ & $8.16\pm0.26$ & $0.088\pm0.003$ & $0.329\pm0.045$  \\
\bottomrule
\end{tabular}}
\end{table}

We can now compare our results with previous calibrations of redshift-evolving QSO relations. In general, introducing redshift evolution tends to shift the normalization $\beta$ toward larger values and, consequently, the slope $\gamma$ toward smaller values relative to the standard RL relation.
For instance, adopting a logarithmic redshift correction closely related to ours, \cite{Zhang:2024ndc} obtained $\gamma=0.607\pm0.014$ and $\delta_{\rm int}=0.2341\pm0.0042$\footnote{We do not report their constraint on $\beta$ since they derived the parameter $\beta^{\prime}=8.39\pm0.42$ as a combination of terms which includes $\beta$ as well as the SNIa absolute magnitude. This is because they make use of uncalibrated SNIa and cannot constrain the RL normalization parameter alone \citep{Zhang:2024ndc}.} with a GP-based calibration of the L20 sample with SNIa at $z\leq1.8$, while \cite{Wang:2022hko} obtained $\gamma=0.579\pm0.011$, $\beta= 7.825\pm0.316$ and $\delta_{\rm int}=0.225\pm0.004$ using a simultaneous fitting analysis with $\Lambda$CDM. These constraints are fully consistent with our results (see Table \ref{tab:calib_2}). 
Using instead the EP method, with the luminosity-evolution coefficients fixed according to the prescription introduced in Sec. \ref{sec:evo_treat}, \cite{Lenart:2022nip} found $\gamma=0.591\pm0.013$, $\beta=8.278\pm0.362$, and $\delta_{\rm int}=0.231\pm0.004$ for L20, in 1$\sigma$ agreement with our calibration. For the D24 sample, \cite{Dainotti:2024aha} reported $\gamma=0.603\pm0.008$, $\beta=7.93\pm0.23$, and $\delta_{\rm int}=0.095\pm0.002$. Their slope and normalization are fully consistent with our results at 1$\sigma$, while the intrinsic scatter shows a mild dependence on the adopted covariance treatment, remaining within $\sim2.3\sigma$ for our correlated calibration, $\delta_{\rm int} = 0.088\pm0.003$.

Independent evidence for a non-zero redshift-dependent correction has also been reported in previous analyses. In particular, \cite{Wang:2022hko} found a preference for an evolutionary term at more than 3$\sigma$. Similarly, by calibrating L20 with GP and SNIa up to $z\sim1.4$, \cite{Zhang:2024ndc} found $\alpha=0.165\pm0.046$, showing a 3.6$\sigma$ preference for evolution. More recently, an evolving relation incorporating both redshift and X-ray photon index-dependency, calibrated using DESI DR2 BAO and CMB information, yielded $\alpha=0.58\pm0.06$ \cite{Li2026}, corresponding to a $>5\sigma$ detection of a non-zero redshift-dependent contribution. Although the adopted parametrization, calibration methodology and data sets differ from those considered here, these results provide further independent evidence that the QSO relation may require a redshift-dependent correction.
\begin{table}[h]
\caption{Same as in Table \ref{tab:like_test_standard} but for the redshift-evolving RL relation adopting the $\alpha$ parametrization.}\label{tab:like_test_evo}
\begin{tabular}{lcccc}
\toprule
 $f(p)$ & $\ln\mathcal{L}_{max}$ & AIC & BIC & $\{p\}$ \\ \hline
\midrule 
\multicolumn{5}{c}{L20} \\ \hline
 logistic & $-$2665.9 & 5335.8  & 5347.5 & (0.02, 0.56) \\ 
  t & $-$2665.5 &	5337.0 & 5353.6 &  \\
  gennorm & $-$2667.0 &	5339.9 &5356.5 & 	 \\ \hline
 \multicolumn{5}{c}{D24} \\ \hline
 t & $-$1341.6 & 2689.2 & 2703.8 & (26.02, 0.95) \\
  skewnorm & $-$1341.9 & 2689.8 & 2704.5 &  \\
  norm & $-$1345.8 & 2695.7 & 2705.4 &  \\ 
\bottomrule
\end{tabular}
\end{table}
To assess the robustness of our results, we then repeat the likelihood-distribution test for this evolution model. The results, listed in Table \ref{tab:like_test_evo}, closely mirror those obtained for the standard relation: L20 normalized residuals are found to be better described by a logistic distribution, whereas those of D24 favour a Student's $t$ distribution, with very strong evidence in both cases ($\Delta$BIC = 32.8 and $\Delta$BIC = 10.4, respectively). However, the corresponding fitted relation parameters are compatible within 1$\sigma$ with those obtained under the Gaussian likelihood (see Table \ref{tab:calib_2_like}), showing robustness to the assumed likelihood form. We therefore reach the same conclusion as for the standard relation studied in Sec. \ref{sec:results_standard}, which allows us to proceed by adopting the Gaussian likelihood calibration results as our fiducial.
\begin{table}[h]
\caption{Same as in Table \ref{tab:calib_2}, but using alternative likelihoods for the calibration fitting analyses (logistic distribution for L20 and Student's $t$ for D24). See Sec. \ref{sec:results_evo} for more details.}\label{tab:calib_2_like}
\resizebox{\columnwidth}{!}{%
\begin{tabular}{lcccc}
\toprule
Errors & $\gamma$ & $\beta$ & $\delta_{\rm int}$ & $\alpha$\\ \hline
\midrule
\multicolumn{5}{c}{L20} \\ \hline
Uncorr. &  $0.593\pm0.013$ & $8.34\pm0.37$ & $0.233\pm0.004$ & $0.443\pm0.075$   \\
Corr. &  $0.593\pm0.013$ & $8.33\pm0.37$ & $0.231\pm0.005$ & $0.478\pm0.083$\\ \hline
 \multicolumn{5}{c}{D24} \\ \hline
 Uncorr. & $0.602\pm0.008$ & $8.12\pm0.22$ & $0.089\pm0.003$ & $0.329\pm0.045$  \\
Corr. &  $0.600\pm0.008$ & $8.17\pm0.22$ & $0.120\pm0.012$ & $0.354\pm0.054$  \\
\bottomrule
\end{tabular}}
\end{table}

As an additional robustness test, we repeat the calibration after excluding all QSOs at $z<0.7$ (398 objects for L20 and 212 for D24), where, as discussed in Sec. \ref{sec:gb_evo}, the rest-frame UV emission may be more significantly affected by host-galaxy contamination, potentially introducing an apparent redshift dependence in the RL relation \citep{Lusso:2020pdb, Lusso:2025bhy}.
We obtain $\alpha = 0.620\pm0.110$ for L20 and $\alpha = 0.466\pm0.060$ for D24, corresponding in both cases to a preference for $\alpha\neq0$ at more than 5$\sigma$. The persistence of a significant evolution term after removing the low-redshift quasars indicates that the preference for redshift evolution is not driven solely by this potentially contaminated regime. This conclusion is consistent with \cite{Li:2024hed}, who similarly investigated the impact of excluding the low-$z$ region and still found evidence for redshift evolution.

\subsubsection{Other evolution parameterizations}\label{sec:results_evo_other}

\textit{\textbf{Evolving slope. }}
We now investigate the alternative evolution model in which both $\gamma$ and $\beta$ are allowed to vary with redshift, as in Eq. \eqref{eq:gb_evo}. As discussed in Sec. \ref{sec:gb_evo}, different conclusions have been reported in the literature regarding the presence of such an evolution with the L20 sample, motivating us to reassess it within our framework. In particular, we test for a possible redshift evolution of $\gamma$ by fitting the RL relation in narrow redshift bins, following the approach adopted in \cite{Lusso:2025bhy, Dainotti:2024bth}. We refer the reader to Sec. \ref{sec:gb_evo} for details of the methodology.
\begin{table*}[h]
    \centering
    \caption{Assessment of the redshift evolution of $\gamma$ in narrow redshift bins, with fiducial binning described in Sec. \ref{sec:gb_evo}. Results are shown for the full L20 calibration sample and after excluding objects at $z<0.7$, and for two different values of the clipping threshold, $\sigma_{\rm clip}=1.5$ and 3. The second and third columns report the number of redshift bins and retained QSOs, respectively. The quantity $<\gamma>$ denotes the weighted mean of the slope across the bins, while $m$ and $q$ are the slope and intercept of the linear fit $\gamma(z)=mz+q$. In the last two columns, we report the corresponding weighted mean of $\beta$ and that of the intrinsic scatter across the bins, respectively.}
    \label{tab:evo_gamma}
    \begin{tabular}{lccccccc}
    \toprule
    \multicolumn{8}{c}{$\sigma_{\rm clip} = 1.5 $}\\ \hline
         Range & $N_{bins}$ & $N_{ret}$ & $<\gamma>$ & $m$ & $q$ &  $<\beta>$ & $<\delta_{\rm int}>$ \\ 
         \midrule
         $0<z<2$ & 22 & 1532 & $0.623\pm 0.102$ & $-0.059\pm0.046$  & $0.673\pm0.044$ & $7.48\pm3.05$  &$0.227\pm0.030$ \\
         $0.7<z<2$ & 14 & 1221 & $0.599\pm 0.077$ & $-0.084\pm0.052$  & $0.702\pm0.066$ & $8.27\pm2.35$  & $0.231\pm0.033$ \\  \midrule
         \multicolumn{8}{c}{$\sigma_{\rm clip} = 3 $}\\ \hline
         $0<z<2$ & 22 & 1861 & $0.634\pm 0.085$ & $-0.106\pm0.033$  & $0.729\pm0.034$ & $7.18\pm2.60$  & $0.244\pm0.020$ \\
         $0.7<z<2$ & 14 & 1489 & $0.588\pm 0.064$ & $-0.057\pm0.046$  & $0.661\pm0.061$ & $8.64\pm1.96$  & $0.246\pm0.021$ \\
         \bottomrule
    \end{tabular}
\end{table*}
Table \ref{tab:evo_gamma} summarizes the results obtained considering both the full calibration range and the restricted sample obtained after removing QSOs at $z<0.7$. 
In all cases, the weighted mean of the slope measurements across the redshift bins, $<\gamma>$, is consistent within 1$\sigma$ with the corresponding value of $\gamma$ inferred from the baseline calibration (cf. Table \ref{tab:calib_1}), indicating that the average slope remains stable under both the redshift selection and the clipping procedure, being insensitive to the adopted outlier rejection. The same applies to the corresponding values of $\beta$, which, as discussed in Sec. \ref{sec:gb_evo}, can be obtained in each bin using the binned values of $\gamma$ and the GP+CCH reconstructed distances, although with large uncertainties inherited from those on $\gamma$ (see Table \ref{tab:evo_gamma}).

We then fit the binned $\gamma$ results with a linear relation, $\gamma(z)=mz+q$. For $\sigma_{\rm clip}=1.5$, the fitted slope $m$ deviates from zero by less than 2$\sigma$ both over the full calibration range and after imposing $z>0.7$.
When considering the full calibration range with $\sigma_{\rm clip}=3$ (which retains more objects), the fitted trend reaches a significance of $\sim$3.2$\sigma$, with $m =-0.106\pm0.033$. This result is consistent with the behaviour reported in \cite{Lusso:2025bhy}, where a significance of $\sim$3$\sigma$ is found from a closely related test performed over the SNIa-matching redshift range, $z\lesssim1.6$.
\begin{figure*}
    \centering
    \includegraphics[width=0.85\linewidth]{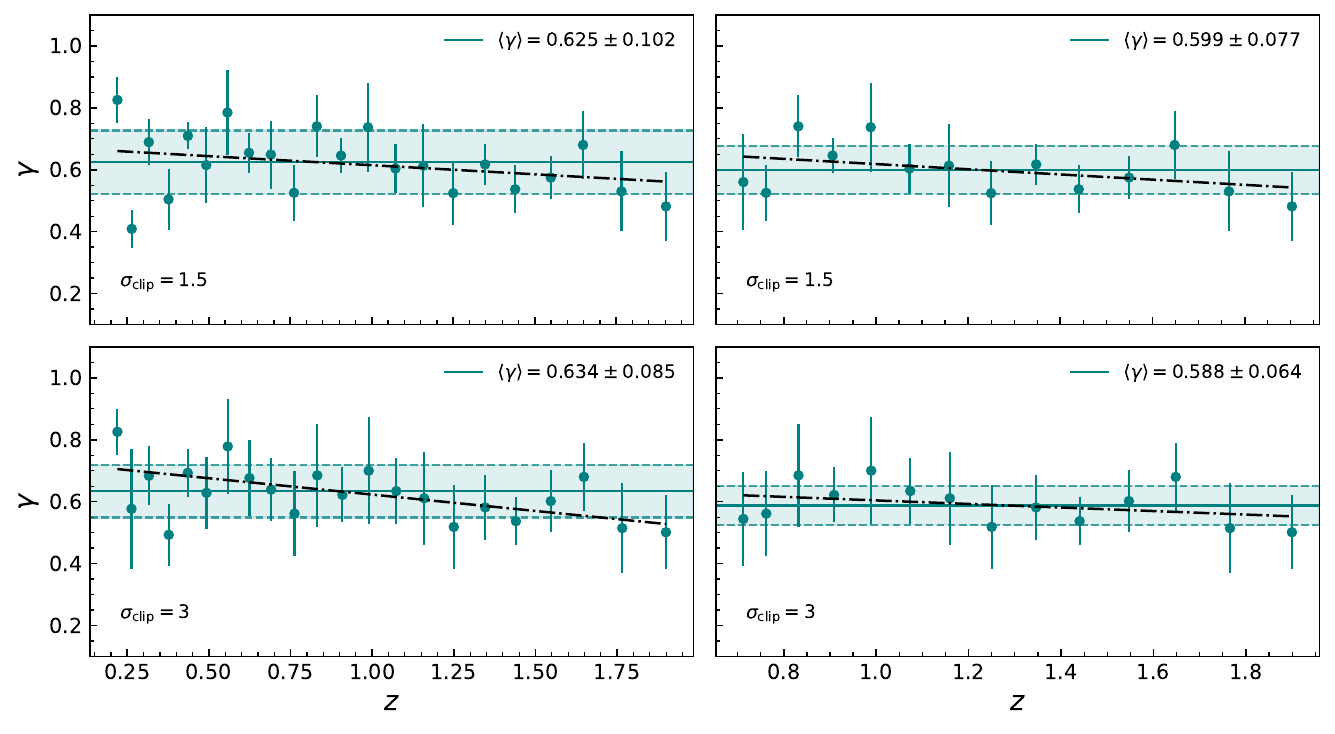}
    \caption{Results on the slope $\gamma$ obtained from fitting the RL relation in narrow redshift bins, as described in Sec. \ref{sec:gb_evo}. For each $\sigma_{\rm clip}$ value, left panels show the analysis performed in $0<z<2$, while right panels show the restricted analysis at $z>0.7$. The green region defines the 1$\sigma$ uncertainty of $<\gamma>$, while the dot-dashed black line identifies the corresponding linear fit (see Table \ref{tab:evo_gamma}).}
    \label{fig:evo_gamma}
\end{figure*}
However, similarly to what is found in that work, the significance is substantially reduced once the low-redshift objects are excluded, reaching only 1.3$\sigma$ in our case. 
Since the trend does not persist in this configuration or when a stricter clipping is applied, we regard the $3.2\sigma$ deviation as a hint of a redshift dependence of the slope rather than robust evidence.
The binned measurements and linear fits are shown in Fig. \ref{fig:evo_gamma}. 
Finally, we have also verified that our results are unchanged when we adopt a larger threshold, $\sigma_{\rm clip}=5$, which retains 98.8\% of the original calibration sample. The conclusions are therefore not an artefact of the population selected by the $\sigma$-clipping, but hold for essentially the full population in the calibrated range.

\textit{\textbf{Evolving intrinsic scatter. }}
As shown in Sec. \ref{sec:delta_evo}, extending the ladder to higher redshift means probing a more homogeneous sample, because of the flux limit of the parent surveys, which makes only the most luminous sources to be retained at such distances. This brighter selection makes these objects appear less dispersed around the RL relation than the low-redshift one. We therefore test for a possible evolution of the intrinsic scatter by fitting the RL relation with the parametrizations $\delta_{\rm int}(z)$ and $\delta_{\rm int}(z,F_{\rm UV})$ of Eqs. \eqref{eq:delta_z} and \eqref{eq:delta_zF}, respectively. The results are reported in Table \ref{tab:evo_delta}, where $\Delta$BIC is computed with respect to the same sample and redshift range fitted with a constant $\delta_{\rm int}$, so that positive values favour the evolving model.

For the L20 sample, the evolution parameters are consistent with zero in both redshift ranges and for both parametrizations: $a_z$ is consistent with zero within 1$\sigma$ in all cases, and the flux term is likewise negligible ($a_F=0.016\pm0.017$ and $0.016\pm0.020$). The negative values of $\Delta$BIC indicate that the penalty associated with the inclusion of additional parameters outweighs the improvement in the fit resulting from the decrease in $\chi^2$. Therefore, a constant intrinsic scatter is preferred. Consistently, setting $a_z=a_F=0$ and computing $\delta_{\rm int}=10^{\delta_0}$, with uncertainty $\sigma_{\delta_{\rm int}}=10^{\delta_0}\ln(10)\sigma_{\delta_0}$, we recover values compatible with those obtained in Sec. \ref{sec:calib_results} assuming a constant scatter.

Interestingly, the D24 sample behaves differently over the full calibration range. We find $a_z=-0.60\pm0.11$ for $\delta_{\rm int}(z)$, a $\sim5\sigma$ deviation from zero, and $a_z=-0.44\pm0.13$ when the flux dependence is included, with $a_F=0.059\pm0.027$. The corresponding $\Delta\mathrm{BIC}\simeq25-27$ indicates very strong evidence in favour of an evolving scatter. A negative $a_z$ implies a scatter decreasing with redshift, $\delta_{\rm int}\propto(1+z)^{-0.6}$, i.e. a reduction by roughly a factor of two between $z\sim0$ and $z\sim2$, in line with the selection argument above. The positive $a_F$, significant at $\sim2\sigma$, would instead indicate a mildly larger scatter for brighter UV sources at fixed redshift. In this case, the value $10^{\delta_0}$ deviates by $4\sigma$ from the constant-scatter result. However, one can see that, once sources at $z<0.7$ are removed, both $a_z$ and $a_F$ become consistent with zero, being $a_z=0.26\pm0.22$ and $a_F=-0.005\pm0.040$, and $\Delta$BIC turns negative, again favouring a constant scatter. The low-$z$ regime is where the flux limit is least restrictive, so that a more heterogeneous population, spanning a wider range of luminosities (and possibly affected by host-galaxy contamination in the UV), enters the sample. A larger dispersion at low-$z$ is therefore plausible, and the apparent redshift evolution of $\delta_{\rm int}$ can be more naturally interpreted as a behaviour of this subsample than as a true hint for evolution of the RL relation.

Finally, we verify that the calibration of the RL relation is robust against the assumed form of the intrinsic scatter: the best-fit values of $\gamma$ and $\beta$ obtained in all the cases listed in Table \ref{tab:evo_delta} agree within $0.3\sigma$ with those obtained assuming a constant $\delta_{\rm int}$, as also found in the recent analysis of \cite{Gao:2026txo}. Using a linear parametrization of $\delta_{\rm int}(z)$, they find the scatter of the L20 sample to be consistent with a constant at $0.7<z<1.6$, in agreement with our L20 results at $0.7<z<2$, while a decreasing trend is preferred at $1.6<z<2.6$. Since our analysis does not extend beyond $z=2$, it only partially probes the interval where they detect the strongest evolution, and the two results are therefore compatible.

\begin{table*}[h]
    \centering
    \caption{Constraints at 68\% C.L. on the parameters entering the evolution of the intrinsic scatter, for both $\delta_{\rm int}(z)$ and $\delta_{\rm int}(z,F_{\rm UV})$. $\Delta$BIC = BIC$_{\rm const}-$BIC$_{\rm evo}$, so that positive values denotes a preference for the evolving $\delta_{\rm int}$. We observe a strong preference only for D24, which however seems to be driven by low-$z$ objects: once these are removed, $a_z$ and $a_F$ become compatible with zero within 1$\sigma$. See main text in Sec. \ref{sec:results_evo_other} for more details.}\label{tab:evo_delta}   
    \begin{tabular}{lrrrrrrrr}
    \toprule
     & \multicolumn{4}{c}{$\delta_{\rm int}(z)$} & \multicolumn{4}{c}{$\delta_{\rm int}(z,F_{\rm UV})$} \\
    \cmidrule(lr){2-5}\cmidrule(lr){6-9}
   Range & \ch{$\delta_0$} & \ch{$a_z$} & \ch{$a_F$} & \ch{$\Delta$BIC} & \ch{$\delta_0$} & \ch{$a_z$} & \ch{$a_F$} & \ch{$\Delta$BIC} \\
    \midrule
      \multicolumn{9}{c}{  \qquad L20} \\
    \midrule
       $0<z<2$  & $-0.625\pm0.025$ & $-0.012\pm0.077$ & $-$ & $-7.5$  & $-0.634\pm0.027$ & $0.016\pm0.084$ & $0.016\pm0.017$ &  $-14.3$ \\ 
        $0.7<z<2$ & $-0.635\pm0.044$ & $0.020\pm0.120$ & $-$ & $-7.4$  & $-0.585\pm0.044$  & $-0.130\pm0.130$ & $0.016\pm0.020$ & $-12.3$ \\ \midrule
      \multicolumn{9}{c}{  \qquad D24} \\
    \midrule
       $0<z<2$ & $-0.885\pm0.032$ & $-0.60\pm0.11$ & $-$ & 27.1  & $-0.938\pm0.041$ & $-0.44\pm0.13$ & $0.059\pm0.027$ & 25.1\\
   $0.7<z<2$ & $-1.192\pm0.077$ & $0.26\pm0.22$ & $-$ & $-5.2$  & $-1.190\pm0.077$ & $0.25\pm0.22$ & $-0.005\pm0.040$ & $-11.8$\\
         \bottomrule
    \end{tabular}
\end{table*}

\subsection{Cosmological implications of the extended QSO distance ladder}\label{sec:results_cosmo}
Following the prescriptions introduced in Secs. \ref{sec:ext} and \ref{sec:errors}, we extend the QSO distance ladder up to the highest redshift reached by the two samples, $z=7.54$. For each QSO, we reconstruct the luminosity distance according to Eq. \eqref{eq:logdl}, together with its associated full covariance matrix as defined in Eq. \eqref{eq:C_comp}. This allows us to include all error contributions, from the calibration correlations to the intrinsic dispersion. We perform this reconstruction both for the standard RL relation and the $\alpha$-corrected relation, which, based on both the discussion made in Sec. \ref{sec:evo_treat} and the results of Secs. \ref{sec:results_evo} -- \ref{sec:results_evo_other}, is adopted as our baseline parametrization for the evolution. For both relations, we use the calibration results obtained using the Gaussian likelihood.
We can then assess the cosmological implications of the resulting high-redshift distance estimates, as described in Sec. \ref{sec:cosmo}.

\subsubsection{Comparison with the reference $\Lambda$CDM cosmology}\label{sec:HD_comp}
\begin{figure*}[h]
    \centering
    \includegraphics[scale=0.5]{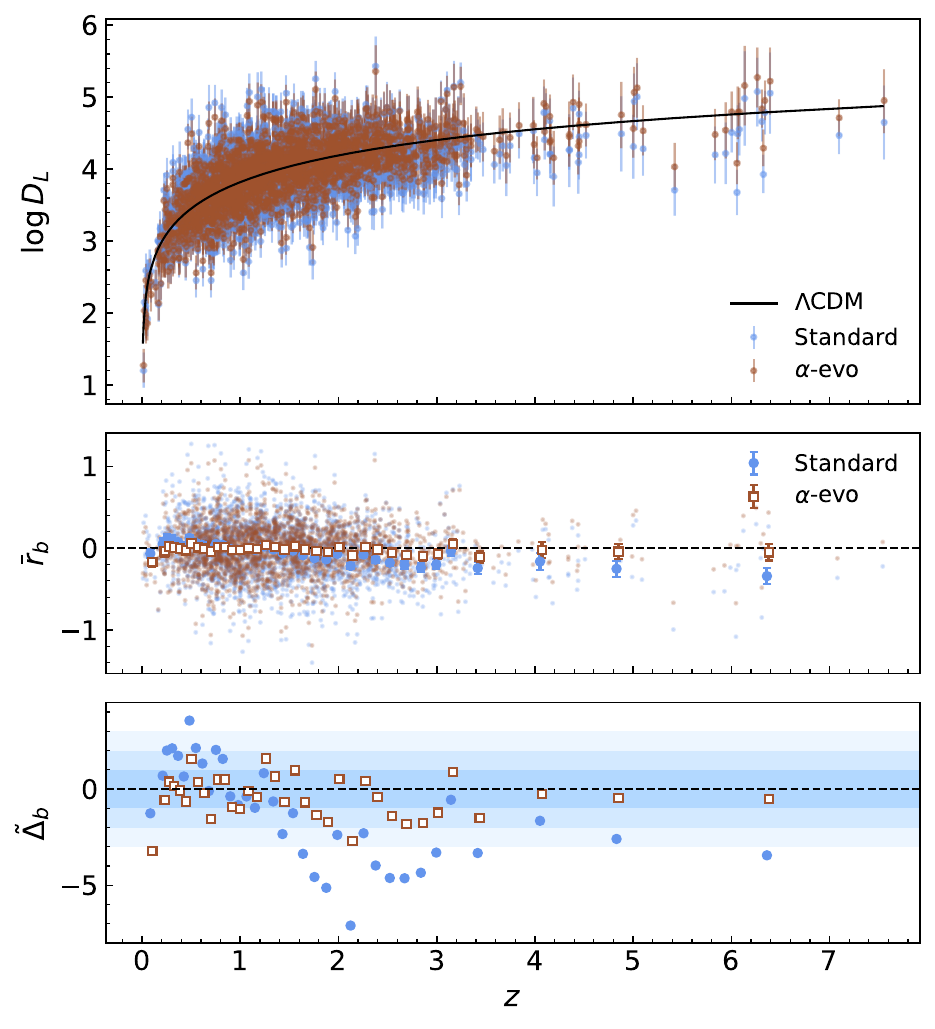}\includegraphics[scale=0.5]{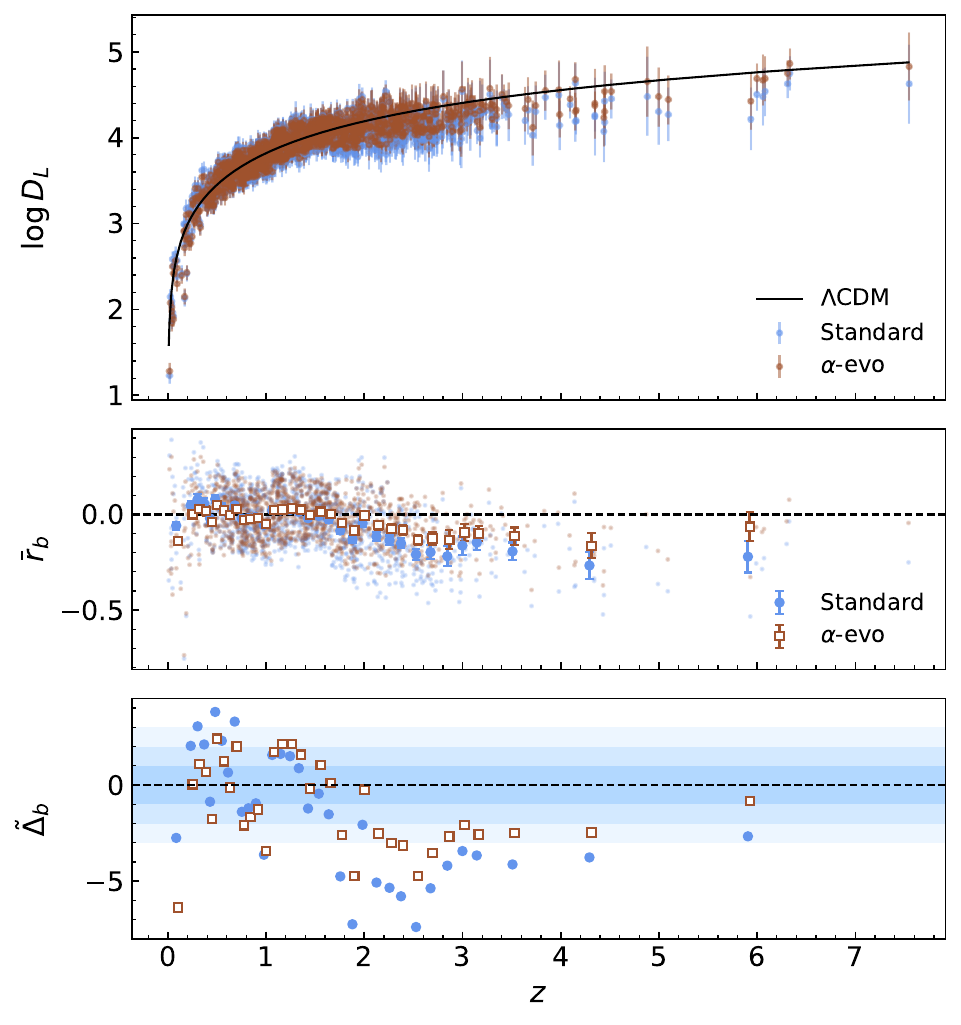}
    \caption{Calibrated QSOs luminosity distances obtained with the L20 (left panels) and D24 (right panels) samples in the full redshift range. Error bars are quoted at 68\% C.L. The $\Lambda$CDM best-fit curve is shown with the solid black line. Middle plots of both panels show the scattered individual residuals together with their binned counterpart $\bar{r}_b$, while the bottom plots show the significance of any deviation from zero, $\tilde{\Delta}_b (\bar z_b) = \bar r_b/\sigma_{\bar r_b}$.}
    \label{fig:HD}
\end{figure*}

As a first step, in Fig. \ref{fig:HD} we show the reconstructed $\log D_L(z)$ Hubble diagram and compare it with the prediction of a reference flat $\Lambda$CDM cosmology. To quantify possible departures from this prediction, the same Figure also shows the individual residuals $r$ together with their binned counterparts, $\bar{r}_b$, defined in Eq. \eqref{eq:res_lcdm} and the corresponding significance $\tilde\Delta_b$ (see Sec. \ref{sec:cosmo}).
As one can see, the evolution correction acts as a tilt of the residuals: since it scales as $\log(1+z)$ and $\alpha$ is positive, it lowers the luminosity distances at $z\lesssim1$ and raises them at higher redshift, with an upward shift that grows with $z$ and reaches $\sim0.3$ dex in the highest-redshift L20 bin. A similar behaviour was found for GRB luminosity distances \citep{Favale:2024lgp}. As a consequence, the agreement with $\Lambda$CDM generally improves at intermediate and high redshift, with some exceptions discussed below\footnote{Since the binned residuals are only weakly correlated (the median of the inter-bin correlation is $\lesssim0.06$), the deviations of individual bins can be regarded as nearly independent.}.

For L20, in the standard case, around $\sim$30\% of the bins deviate from $\Lambda$CDM by more than $3\sigma$, the majority of which lie in the range $1.6\lesssim z\lesssim3$, where the data systematically fall below the reference curve. The largest deviation, $\sim7\sigma$, occurs at $\bar z_b\simeq2.1$. Similar results have been found using a cosmographic approach in \cite{Bargiacchi:2021fow}.
Including the $\alpha$-correction removes almost all of these deviations: in $1.6\lesssim z\lesssim3$ all bins lie within $2\sigma$, except the one at $\bar z_b\simeq2.1$, which remains the most discrepant but is reduced to $2.7\sigma$. This reduction in the level of tension is consistent with previous analyses accounting for redshift evolution and selection effects (see, e.g., \cite{Lenart:2022nip, Li:2024hed}). However, the correction introduces a $3.2\sigma$ deviation in the lowest-redshift bin ($\bar z_b\simeq0.1$), where the downward shift of the luminosity distances is largest.

For D24, the standard case shows a similar but more pronounced pattern: half of the bins deviate by more than $3\sigma$, with the largest discrepancies ($\sim7.3\sigma$) at $\bar z_b\simeq1.9$ and $2.5$, and significant deviations persisting up to $z\sim4$. This is expected, since the intrinsic scatter of D24 is less than half that of L20 (see Table \ref{tab:calib_1} and \ref{tab:calib_2}): despite the smaller number of objects, its binned residuals are $\sim$40\% more precise, making the sample more sensitive to departures from the reference model. 
The $\alpha$-correction reduces the number of bins with a significant $\tilde{\Delta}_b$, but does not remove the tension: the deviations at $\bar z_b\simeq1.9$ and $2.5$ remain at $\sim4.7\sigma$, and further bins between $\bar z_b\simeq1.0$ and $2.7$ lie at $3-3.5\sigma$.
As seen for L20, the correction produces a large deviation in the lowest-redshift bin. However, since this bin contains only 22 objects at $z\lesssim0.2$, where the sample may be affected by residual contamination (see Sec. \ref{sec:gb_evo}), this deviation should not be regarded as robust evidence against the $\Lambda$CDM model.
On the other hand, the tendency of the QSO Hubble diagram to fall below the flat $\Lambda$CDM prediction at $z\gtrsim1.5$, which we find in both samples for the standard relation, is qualitatively consistent with several analyses based on the L20 sample or previous compilations \citep{Risaliti:2018reu, Lusso:2019akb, Lusso:2020pdb, Bargiacchi:2021fow, Sacchi:2022ofz, Bargiacchi:2023rfd}.

As a complementary diagnostic, we then compute the reduced $\chi^2$ defined in Eq. \eqref{eq:red_chi2} to probe the global consistency of the reconstructed distance ladder with the reference cosmology. We perform this computation both with and without the off-diagonal covariance terms, allowing us to quantify the impact of correlated uncertainties on the inferred level of agreement. To the best of our knowledge, this represents the first explicit assessment of the impact of the full covariance structure on such consistency tests for QSO distance samples.
In Table \ref{tab:chi2red}, we report the $\chi^2_{\rm red}$ values obtained for the cases under study, from which several considerations follow.
\begin{table}
\centering
\caption{Reduced $\chi^{2}$ of the L20 and D24 Hubble diagrams relative to the best-fit $\Lambda$CDM model, computed using the full covariance matrix of $\log D_L$, its diagonal part only, and the variance $\sigma^2_{\rm prop}$ obtained from standard error propagation in Eq. \eqref{eq:errprop}, included as a cross-check. In parentheses, we report the corresponding \textit{pte} values.}
\label{tab:chi2red}
\begin{tabular}{lrrr}
\toprule
Sample & $C_{\log D_L}$ & ${\rm diag}(C_{\log D_L})$ & $\sigma^2_{\rm prop}$ \\
\midrule
 & \multicolumn{3}{c}{Standard} \\
\cmidrule(lr){2-4}
L20 & 1.02 (0.24)& 1.75 ($<10^{-15}$) & 1.74 \\
D24 & 1.50 ($<10^{-15}$) & 1.58 ($<10^{-15}$) & 1.59   \\
\midrule
 & \multicolumn{3}{c}{$\alpha$-evo} \\
\cmidrule(lr){2-4}
L20 & 0.62 (1) & 1.35 ($<10^{-15}$) & 1.35 \\
D24 & 1.01 (0.4)& 1.34 ($<10^{-15}$) & 1.33   \\
\bottomrule
\end{tabular}
\end{table}
\begin{itemize}
    \item The error propagation from $\sigma^2_{\rm prop}$ (cf. Eq. \eqref{eq:errprop}) is fully consistent with the diagonal statistical error structure inferred from the MCMC calibration. We indeed obtain nearly identical values of the reduced $\chi^2$ when using either diag($C_{\log D_L}$) or $\sigma^2_{\rm prop}$, provided that the relevant cross-covariance terms among the calibration parameters are properly included in the propagation (see Sec. \ref{sec:errors} for a more detailed discussion on this consistency check).
    \item In all cases considered here, accounting for correlations in $C_{\log D_L}$ lowers the reduced $\chi^{2}$ relative to the diagonal approximation, which yields systematically large values ($\approx1.4-1.8$) indicative of a poor fit, demonstrating that neglecting the covariance structure can lead to a different assessment of the consistency with the reference cosmology.
    \item We have explicitly checked that, independently of the adopted error treatments, $\chi^{2}_{\rm red} \gg 1$ if $\delta_{int}$ is neglected. This is a direct demonstration that the intrinsic scatter is required by the data and should be added to the total error budget of the QSO distances.
    \item The $\chi^2_{\rm red}$ associated with the evolution-corrected relation and the L20 sample is relatively low, $\sim0.6$. The associated probability of exceeding (\textit{pte}) is numerically close to unity, compared with a \textit{pte} of 0.24 for the standard relation.
    We checked that removing objects below $z=0.7$ does not alter these conclusions, as we find $\chi^2_{\rm red} = 0.58$ and $\chi^2_{\rm red} = 0.89$ for the $\alpha$-evo and standard case, respectively.
    Since the reduced $\chi^2$ quantifies the size of the residuals compared to the quoted covariance, values significantly below unity indicate that the residuals are smaller than expected under the assumed error model. In the presence of a non-diagonal covariance, this behaviour depends not only on the individual uncertainties but also on the projection of the residual vector onto the correlated modes encoded in $C_{\log D_L}$. Alternatively, it may indicate that the overall uncertainty budget is somewhat inflated.\footnote{This could happen, e.g., when a covariance matrix is estimated from a finite number of realizations not sufficiently large to get an unbiased estimate of its inverse. The Hartlap correction \citep{Hartlap:2006kj} provides an analytical correction for a pure sample covariance matrix with a Wishart sampling distribution. In our case, however, the calibration covariance $C_{\rm cal}$ in Eq. \eqref{eq:C_calib} enters the total covariance together with the additional diagonal contribution of the intrinsic scatter, $C_{\rm int}$, so that the resulting matrix is not a pure Wishart-distributed sample covariance and is effectively regularized. We therefore do not apply the Hartlap factor, whose direct use would not strictly follow its underlying assumptions and could lead to an over-correction of the inverse covariance.}.
\end{itemize}
Since we use the $\chi^2$ statistics to assess the compatibility of the reconstructed QSO distances with the fiducial $\Lambda$CDM cosmology, such a low value complicates a straightforward interpretation of the resulting level of agreement. Before drawing conclusions on cosmology from the calibrated QSO relations, we therefore investigate more in detail the possible origin of this behaviour. In Secs. \ref{sec:cov_tests} -- \ref{sec:add_tests}, we present a dedicated analysis of the effects that may contribute to the low $\chi^2_{\rm red}$, which, more broadly, also complements the assessment of the standardization procedure.

\begin{figure}
    \centering
\includegraphics[width=0.9\columnwidth]{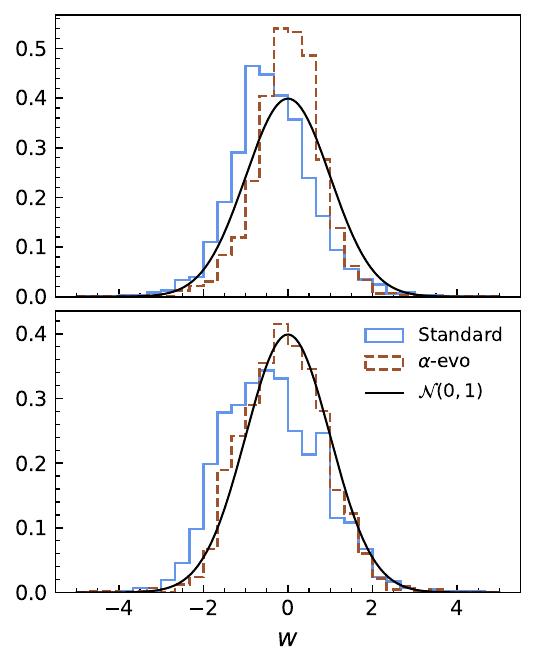}
    \caption{Distribution of the whitened residuals $w$ defined in Eq. \eqref{eq:white_res}, for L20 (top panel) and D24 (bottom panel). The black solid curve represents the standard normal distribution $\mathcal{N}(0,1)$, whose expectation is most closely matched by the D24 residuals in the $\alpha$-evo case. The narrower distribution obtained for L20 in the same case instead reflects the correspondingly low value of the reduced $\chi^2$ (see main text for further details).}
    \label{fig:whiteres}
\end{figure}

Finally, to assess whether the residuals are statistically consistent with the assumed covariance beyond the single scalar $\chi^2$ diagnostic, we compute the whitened residuals defined in Eq. \eqref{eq:white_res} and show the corresponding results in Fig. \ref{fig:whiteres}.
For a correctly specified model and covariance, we expect $w\sim\mathcal{N}(0,1)$. For D24, we obtain $w = -0.379\pm1.174$ and $w = -0.094\pm1.011$ for the standard and evolution-corrected relation, respectively. The inclusion of redshift evolution therefore brings both the mean and the width of the whitened residuals remarkably close to the Gaussian expectation. For L20, the standard relation gives $w = -0.354\pm0.963$, whereas the $\alpha$-correction yields $w = +0.005\pm0.783$. While we find a mean fully consistent with zero in the latter case, the noticeably narrower distribution indicates that the residuals fluctuate less than expected from the adopted covariance. Indeed, the dispersion of the whitened residuals, $\sigma_w\simeq0.78$, is fully consistent with the low value $\chi^2_{\rm red}\simeq0.6$ found for the evolution-corrected relation calibrated using the L20 sample. Since $\chi^2=\sum_i w_i^2$ and the mean of the whitened residuals is negligible, we have $\chi^2\simeq N\sigma_w^2$, so that $\chi^2_{\rm red}\simeq\sigma_w^2\simeq0.78^2\simeq0.6$ for $N_{\rm dof}\simeq N$.
This result further motivates a detailed investigation of the adopted covariance structure, which will be the subject of Sec. \ref{sec:cov_tests}.

As a final remark, we note here that the observed low value of $\chi^2_{\rm red}$ is not intrinsic to the adopted parametrization for the evolution correction, in this case $\alpha$. Indeed, we have explicitly checked that the luminosity distances obtained under evolutionary functions studied in Sec. \ref{sec:results_evo_other} consistently yield $\chi^2_{\rm red}\approx0.6$.

\subsubsection{Covariance diagnostics}\label{sec:cov_tests}
The following analysis is intended as a diagnostic and robustness test aimed at understanding the origin of the low reduced chi-square, $\chi^2_{\rm red}=0.62$, found in Sec. \ref{sec:HD_comp} for the Hubble diagram reconstructed from the $\alpha$-evo relation calibrated on L20. In particular, we test whether it originates from an overestimated uncertainty budget, numerical properties of the covariance estimate, or specific coherent modes induced by the calibration procedure.

\textit{Numerical stability. }
We first verify that this result is not due to numerical instability in the covariance matrix. The calibration contribution $C_{\rm cal}$ defined in Eq. \eqref{eq:C_calib} is intrinsically low rank, since it is generated by the posterior variation of only a few shared calibration parameters, and therefore cannot be meaningfully inverted in isolation. The total covariance $C_{\log D_L}$, however, also includes the positive diagonal contributions from measurement uncertainties and intrinsic scatter (cf. Eq. \eqref{eq:C_cond}) and is well conditioned, with a condition number of $\approx10$.\footnote{We also performed a convergence test by iteratively recomputing $\chi^2_{\rm red}$ with increasing subsets of the MCMC samples used to estimate $C_{\rm cal}$. We find that the reduced $\chi^2$ varies by less than 1\% over the final part of the chain, remaining close to 0.61--0.62. The low $\chi^2_{\rm red}$ is therefore attributable neither to an insufficient number of posterior samples nor to an unstable inversion of $C_{\log D_L}$.}

\textit{Contributions to the covariance. }
To understand which uncertainty component is responsible for the behaviour of the statistic, we then compare their characteristic amplitudes. The median diagonal uncertainties are $\sigma_{\rm cal} = 0.014$, $\sigma_{\rm meas}= 0.052$ and $\delta_{\rm int} = 0.232$, with a typical calibration-to-intrinsic variance ratio of order $10^{-3}$. As also commented in Sec. \ref{sec:HD_comp}, the diagonal uncertainty of individual QSOs, especially for L20, is dominated by $\delta_{\rm int}$. Nevertheless, the calibration covariance can affect global tests because it introduces coherent correlations among all reconstructed distances through their common dependence on the calibration parameters: the median absolute off-diagonal correlation of $C_{\rm cal}$ is $|\rho_{ij}^{\rm cal}|\simeq0.505$, decreasing to $\simeq0.002$ in the total covariance. Pairwise correlations in $C_{\log D_L}$ are thus individually negligible, but they originate from a coherent low-dimensional component that can still have a sizeable impact on a global quadratic statistic.
This becomes apparent when $\chi^2_{\rm red}$ is recomputed using different combinations of the covariance contributions, as summarized in Table \ref{tab:covariance_chi2}.
\begin{table}
\centering
\caption{Reduced chi-square of the L20 $\alpha$-evolution Hubble diagram with respect to $\Lambda$CDM, for different combinations of the covariance components (upper part) and after suppressing the posterior variation of individual calibration parameters in $C_{\rm cal}$ (lower part). $C_{\rm cal}$ alone is not reported, since it is low rank and not invertible. We recall here that $C_{\log D_L}$ is the total covariance matrix (cf. Eq. \eqref{eq:C_comp}).}
\label{tab:covariance_chi2}
\begin{tabular}{lr}
\toprule
Covariance & $\chi^2_{\rm red}$ \\
\midrule
${C}_{\rm meas}$ & $104.1$ \\
${C}_{\rm int}$ & $1.51$ \\
${C}_{\rm cal}+{C}_{\rm meas}$ & $35.3$ \\
${C}_{\rm cal}+{C}_{\rm int}$ & $0.67$ \\
${\rm diag}({C}_{\rm cal}+{C}_{\rm int})$ & $1.50$ \\
${C}_{\rm meas}+{C}_{\rm int}$ & $1.36$ \\
${\rm diag}(C_{\log D_L})$              & $1.35$ \\
$C_{\log D_L}$                          & $0.62$ \\
\midrule
$C_{\log D_L}$, $\gamma$ fixed          & $1.35$ \\
$C_{\log D_L}$, $\beta$ fixed           & $1.34$ \\
$C_{\log D_L}$, $\alpha$ fixed          & $0.89$ \\
\bottomrule
\end{tabular}
\end{table}
Measurement uncertainties alone are far too small to account for the object-to-object dispersion ($\chi^2_{\rm red}=104.1$), confirming that the intrinsic scatter is required by the data (a conclusion already reached in Table \ref{tab:chi2red}). Combining measurement uncertainties and intrinsic scatter, $C_{\rm cond}=C_{\rm meas}+C_{\rm int}$, gives $\chi^2_{\rm red}=1.36$; this corresponds to a conditional test in which the calibration parameters are held fixed (see Sec. \ref{sec:errors}). Adding the full calibration covariance lowers the statistic to $0.62$, while adding only its diagonal leaves it essentially unchanged ($1.35$). The same holds without $C_{\rm meas}$ ($0.67$ against the diagonal $1.50$). The reduction is therefore entirely due to the correlated structure of $C_{\rm cal}$: since this term is small on the diagonal but coherent across the sample, it down-weights residual patterns aligned with the directions along which the calibration parameters can shift the whole Hubble diagram.

To identify these directions, we recompute $C_{\rm cal}$ after suppressing the posterior variation of one calibration parameter at a time (lower part of Table \ref{tab:covariance_chi2}).
Fixing either $\gamma$ or $\beta$ restores $\chi^2_{\rm red}\simeq1.35$ close to the conditional value, consistent with their almost perfect anti-correlation, $\rho(\gamma,\beta)\simeq-0.99$ (see also Fig. \ref{fig:mcmc})\footnote{$\delta_{\rm int}$ is nearly uncorrelated with the remaining calibration parameters, with $|\rho(\delta_{\rm int},\theta)|\lesssim0.02$.}: the reduction is driven by the single degenerate $\gamma$--$\beta$ direction. Fixing $\alpha$, which is correlated with both parameters ($\rho(\gamma,\alpha)\simeq-0.69$, $\rho(\beta,\alpha)\simeq0.65$), produces a smaller increase, to $0.89$. We stress that these tests are intended to identify the dominant calibration directions and should not be interpreted as statistically independent contributions.

\textit{Eigenmode decomposition. }
To locate the residual structure, we decompose the total covariance as $C_{\log D_L} = V\Lambda V^{\rm T}$, where the columns $v_k$ of $V$ are its orthonormal eigenvectors, while $\Lambda={\rm diag}(\lambda_k)$ contains the corresponding eigenvalues, ordered by decreasing value. In this basis, the $\chi^2$ can be written as
\begin{equation}\label{eq:chi2_mode}
\chi^2 = \sum_k\chi^2_k\,, \qquad \chi^2_k = \frac{\left(v_k^{\rm T}r\right)^2}{\lambda_k}\,,
\end{equation}
where each term is the contribution of the residuals $r$ projected onto an independent covariance direction and, under the null hypothesis, follows a $\chi^2$ distribution with one degree of freedom. 
This decomposition provides a useful diagnostic of the origin of the low $\chi^2_{\rm red}$, since it distinguishes random noise, which spreads $\chi^2$ uniformly over many modes, from structured residuals, which concentrate it in a few. For the L20 $\alpha$-evolution case, the first two modes coincide with the calibration directions: the norm of their projection onto the calibration subspace, $\|V_{\rm cal}^{\rm T}\mathbf v_k\|$ -- where the columns of $V_{\rm cal}$ are the three eigenvectors of $C_{\rm cal}$ with non-vanishing eigenvalues\footnote{The low-dimensional structure is directly reflected in the eigenvalue spectrum of $C_{\rm cal}$, 
$\lambda_k = \left(0.3526,\,0.2611,\,0.0863,\,\mathcal{O}(10^{-16}),\ldots\right)$, with the first mode accounting for approximately 50\% of the calibration variance and the first three modes accounting for essentially all of it. This is precisely what is expected from a covariance generated by the posterior variation of the three parameters $(\gamma,\beta,\alpha)$.} -- is $0.995$ and $0.938$ (a value of 1 corresponds to a mode lying entirely within this subspace), and they give $\chi^2_1\simeq221$ and $\chi^2_2\simeq94$. All remaining (sub-dominant) modes contribute on average
\begin{equation}\label{eq:chi2_sub}
\langle\chi^2_k\rangle_{\rm sub}=\frac{1}{N-2}\sum_{k\geq3}\chi^2_k\simeq0.48\,,
\end{equation}
which, since each $\chi^2_k$ follows a $\chi^2$ distribution with one degree of freedom, acts as a reduced chi-square of the residuals outside the dominant modes and measures their per-object dispersion separately from the coherent component.
Therefore, from the observed values, we can conclude that the residual vector contains a large coherent component along the calibration directions which the full covariance down-weights relative to the conditional case, while outside these directions the residuals scatter less than the per-object uncertainties assigned to them.

We find that the dominant mode correlates with redshift and fluxes ($\rho\simeq0.5$ with $z$, $0.6$ with $\log F_{\rm UV}$ and $0.2$ with $\log F_{\rm X}$). This is expected by construction, since the calibration modes are linear combinations of the derivatives of $\log D_L$ in Eq. \eqref{eq:logdl} with respect to $(\gamma,\beta,\alpha)$, which depend on the fluxes and on the term $\log(1+z)$. A similar dominant mode is found for the standard L20 relation, with $\chi^2_k\simeq214$, so that the structure is not introduced by the evolution correction.
D24 shows a different pattern: all modes contribute with a small $\chi^2_k$ which in none of the cases is larger than $\chi^2_k\simeq20$, and thus $\chi^2$ is distributed nearly uniformly across the eigenbasis.
Strongly dominant modes therefore appear to be a feature of the L20 calibration covariance. Since these objects constitute a flux-limited compilation of heterogeneous subsamples, we test in the following whether the observed behaviour can also be traced to selection effects or to differences among its parent surveys (see also \citep{Khadka:2021xcc}).
As a final robustness check, we calibrate the expected distribution of the statistic through end-to-end simulations.

\subsubsection{Additional diagnostics}\label{sec:add_tests}
The following tests refer to the L20 $\alpha$-evolution case. For analyses of selection effects and survey dependence, we evaluate the statistic on subsets of the sample, using the corresponding block of $C_{\log D_L}$. Since the residual and covariance structure of the L20 sample is highly correlated, the value obtained for a given subset can depend appreciably on its size and redshift distribution. Therefore, it cannot be meaningfully compared directly with the full sample value. We therefore associate each selected subset with an empirical control sample, constructed from 200 random subsets of the full sample with the same number of objects and matched redshift distribution, drawn independently of flux, luminosity or survey: any difference relative to this random baseline therefore identifies effects beyond those induced by sample size and redshift distribution.

\textit{Selection effects. }
As mentioned in Sec. \ref{sec:delta_evo}, in a flux-limited sample, we observe only sources above a given flux $F_{\rm min}$, so that the minimum detectable luminosity increases with redshift according to $L_{\rm min}(z)=4\pi D_L^2(z)F_{\rm min}$. Such a truncation of the luminosity distribution can induce correlation between redshift, luminosity, and flux (see \citep{Dainotti:2022rfz} for a first treatment of this problem with the EP method), which, if not fully captured by the adopted model, may leave coherent structure in the Hubble diagram residuals and therefore contribute to the behaviour of the covariance discussed above. This is particularly relevant for the X-ray flux, which is the dependent variable of the RL relation: close to the X-ray limit, at fixed UV luminosity, only sources scattering upwards with respect to the relation are detected, so that their residuals are both biased high and less dispersed than those of the parent population. If a near-threshold truncation were the dominant origin of the low $\chi^2_{\rm red}$, we would expect the narrowing or compression of the distribution of the residuals to be strongest among the sources close to the limit and to be substantially reduced once these are excluded.
\begin{figure*}[t!]
    \centering
    \includegraphics[width=0.9\linewidth]{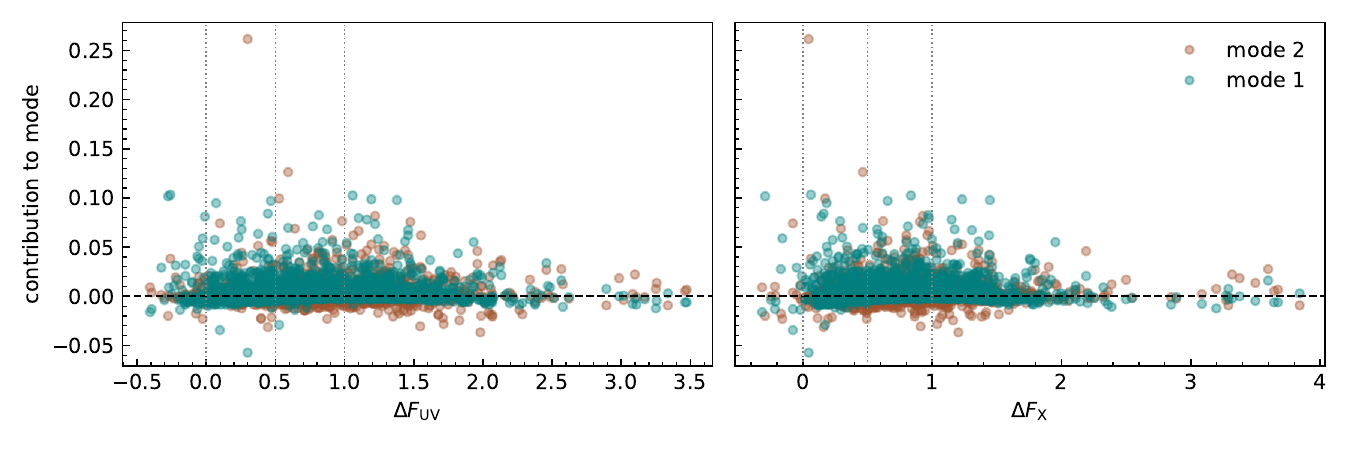}
    \caption{Contribution of each source to the projection of the residuals onto the two dominant eigenmodes of $C_{\log D_L}$ (L20 $\alpha$-evo case), as a function of the distance from the UV flux limit (left plot) and from the X-ray flux limit (right plot). Dotted vertical lines mark $\Delta F=0$, $0.5$ and $1$ as reference distances.}
\label{fig:deltaF_mode}
\end{figure*}
To test this, we first measure the distance of each source from the flux limits as $\Delta F = \log F - \log F_{\rm min}$ in both bands. Following the discussion above, we should expect the contribution of each source to the dominant modes to be concentrated at $\Delta F\approx0$, and to decrease for $\Delta F\gg0$. As reference thresholds, we apply the same as in \cite{Dainotti:2022rfz}, which read $F_{\rm UV,min}=4.5\times10^{-29}$ and $F_{\rm X,min}=6\times10^{-33}$\,erg\,s$^{-1}$\,cm$^{-2}$\,Hz$^{-1}$ which retain, respectively, 97.6\% and 98.3\% of the full sample\footnote{By means of the Kolmogorov–Smirnov test, the null hypothesis that the full L20 and the cut samples are drawn from the same distribution cannot be rejected ($p = 0.47$ for the UV and $p = 0.85$ for X-rays) \citep{Dainotti:2022rfz}.}.
Fig. \ref{fig:deltaF_mode} shows the contribution of each source to the projection of the residuals onto the two dominant modes (see Sec. \ref{sec:cov_tests}) as a function of $\Delta F_{\rm UV}$ and $\Delta F_{\rm X}$. For both modes, the contributions are not concentrated near the limits and remain of similar amplitude far from them, indicating that the coherent residual is not produced by sources close to the thresholds.

We then restrict the analysis to the sources lying more than 1 dex above both limits, which leaves 580 sources (with a median redshift of $z\simeq0.8$).
These sources yield $\chi^2_{\rm red}=1.09$, compared with $0.94\pm0.03$ for random subsets of the same size and redshift distribution. Using Eq. \eqref{eq:chi2_mode}, we split the chi-square into the contribution of the two dominant modes, which describes the coherent residuals, and the mean contribution of the sub-dominant modes, $\langle\chi^2_k\rangle_{\rm sub}$ (Eq. \eqref{eq:chi2_sub}), evaluated on the subset. The excess of $\chi^2_{\rm red}$ over the random baseline is driven by the sub-dominant modes, for which we find $\langle\chi^2_k\rangle_{\rm sub}=0.76$, against $0.58\pm0.05$ for random subsets: the residuals of these sources are less compressed than those of random subsets, although still below the nominal expectation of unity. The two dominant modes, instead, contribute $\chi^2_k\simeq135$ and $58$, comparable to what is found in random subsets, confirming that the coherent residual persists far from the flux limits.

Selecting on the UV flux provides a complementary test, since $F_{\rm UV}$ is the independent variable of the RL relation and therefore the selection does not condition on the scatter in the X-ray direction. For instance, if we take the brightest quartile ($\log F_{\rm UV}>-27.22$, 605 sources), we find $\chi^2_{\rm red}=1.07$, compared with $0.88\pm0.04$ for random subsets, with residuals that are less compressed than in random subsets ($\langle\chi^2_k\rangle_{\rm sub}=0.81$ against $0.64\pm0.06$). Conversely, removing only the faintest quartile ($\log F_{\rm UV}>-27.82$, 1815 sources) strengthens, rather than reduces, the compression, yielding $\chi^2_{\rm red}=0.61$ against $0.66\pm0.01$ for random subsets ($\langle\chi^2_k\rangle_{\rm sub}=0.42$ against $0.50\pm0.02$).
We stress that the values of $\chi^2_{\rm red}$ close to unity obtained for the most stringent selections, i.e. the high-flux subset and the brightest UV quartile, should not be interpreted as a recovery of the nominal expectation: random subsets of the same size and redshift distribution already yield $\chi^2_{\rm red}\simeq0.9$, since smaller subsets capture a smaller fraction of the coherent calibration modes, so that only an excess of $\simeq0.15$--$0.2$ can be attributed to the selection itself.

Taken together, these results do not support a near-threshold flux truncation as the dominant origin of the low $\chi^2_{\rm red}$: the coherent residual is not localized close to the limits, the compression of the residuals is not removed by excluding the faintest sources, and only the brightest sources are moderately closer to the nominal expectation. A more stringent test would require a sample complete in luminosity over a given redshift range (see, e.g., \cite{Lenart:2022nip, Dainotti:2022rfz}), but in our case such a selection retains fewer than 100 objects, too few for a meaningful test. We also note that these tests do not model the selection function explicitly; a full treatment, e.g. through a likelihood accounting for the X-ray truncation of each source, is beyond the scope of this work.

\textit{Survey-dependence. }
L20 is a compilation of subsamples obtained with different X-ray instruments, depths and selection criteria \citep{Lusso:2020pdb}. We therefore want to investigate whether the dominant eigenmodes are generated by a single subsample. To this end, we assign each QSO to its subsample (see Sec. \ref{sec:data}) and compute, for each of them, the mean amplitude of the two dominant modes. All the major subsamples are centered close to zero, with mean amplitudes $\lesssim0.01$ for SDSS-4XMM ($N=1644$), SDSS-Chandra ($N=608$) and XXL ($N=106$), showing that the dominant modes represent a structure spanning the whole sample.
A subsample could nevertheless be responsible for the per-object compression of the residuals. The natural candidate is SDSS-4XMM, which contains about two thirds of the L20 sources and, if used alone for the calibration analysis, shows the lowest $\chi^2_{\rm red}$ among the main subsamples ($\simeq0.63$, against $\simeq0.93$ for SDSS-Chandra and $\simeq1.08$ for XXL)\footnote{In \cite{Khadka:2021xcc}, authors found that the RL relation of SDSS-4XMM depends on both the assumed cosmological model and redshift, identifying this subsample as the main origin of the non-standardizability of the full compilation. See, however, \citep{Lusso:2025bhy} for a critical renanalysis of these results.}. To test this hypothesis, we repeat the calibration with the evolution correction after excluding all the SDSS-4XMM sources. The resulting Hubble diagram still yields $\chi^2_{\rm red}\simeq0.6$, indicating that the compression of the residuals is redistributed among the remaining subsamples when the calibration set is changed. SDSS-4XMM is therefore not the origin of the effect; rather, being the most populated subsample, it is where the effect is most visible. Since this effect reappears after each recalibration, removing a subsample cannot remove it, and the low $\chi^2_{\rm red}$ should instead be regarded as a feature of the posterior-based covariance, as we verify below with end-to-end simulations.

\textit{End-to-end simulations. }
To determine the expected distribution of $\chi^2_{\rm red}$, we generate $N=1000$ mock realizations of the X-ray fluxes from the best-fit relation (i.e. starting from the parameters inferred in the baseline evolution calibration, cf. Table \ref{tab:calib_2}), including measurement noise and intrinsic scatter. Each mock is then processed through the full pipeline: calibration, distance reconstruction, covariance estimation and $\chi^2$ evaluation. These simulations are not intended as realizations of a specific cosmological model, but rather as an internal closure test of the inference procedure. We find that the resulting mock distribution has a mean of $\chi^2_{\rm red,mock}=0.649$, with a standard deviation of 0.015, indicating that values well below unity are expected from the complete reconstruction and covariance-estimation pipeline. The observed value, $\chi^2_{\rm red}=0.62$, lies in the lower tail of this distribution, with $P(\chi^2_{\rm red,mock}<\chi^2_{\rm red,obs})=0.026$. Therefore, the pipeline accounts for most of the deficit relative to unity, with the observed value only mildly lower than expected.

\subsubsection{Cosmological fits using high-$z$ distances}\label{sec:results_cosmofits}
\begin{figure*}
    \centering
    \includegraphics[width=0.5\linewidth]{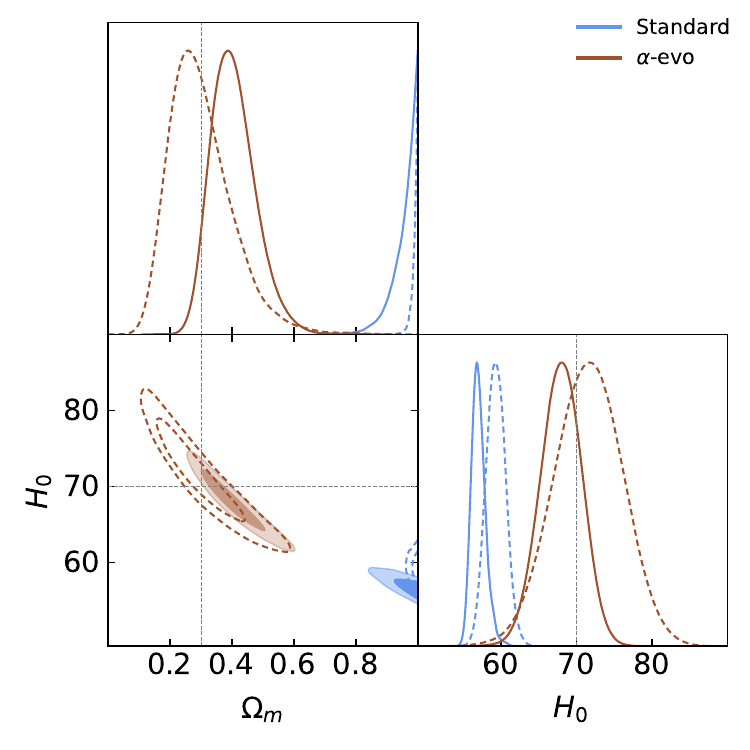}\includegraphics[width=0.5\linewidth]{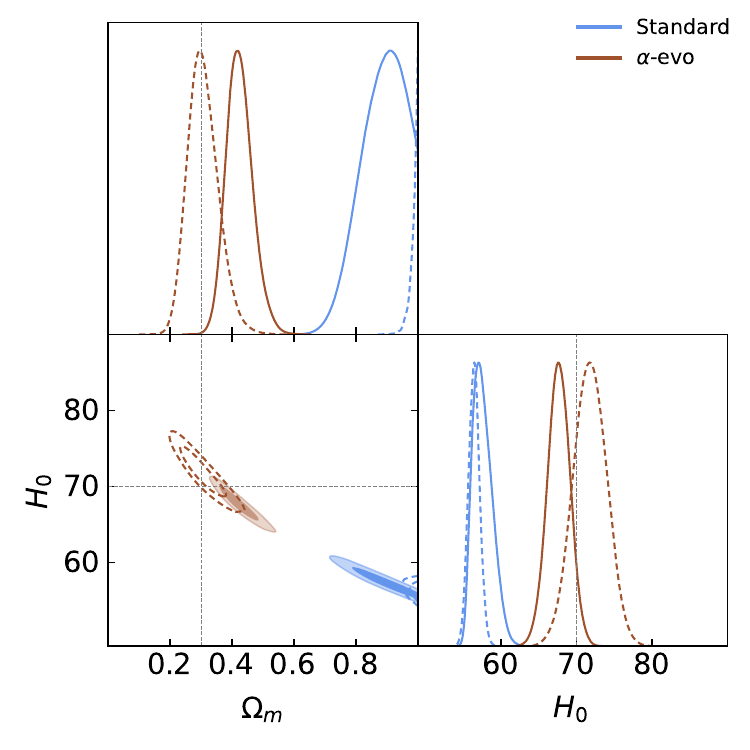}
    \caption{Flat $\Lambda$CDM constraints on $H_0$ and $\Omega_m$ from the QSO Hubble diagram built from L20 (left panel) and D24 (right panel). Dashed posteriors represent the results obtained considering the full covariance matrix of the luminosity distances. The grey-dotted lines shows the reference values of $\Omega_m =0.3$ and $H_0=70\,\kms$.}
    \label{fig:mc_LCDM}
\end{figure*}

\begin{figure*}
    \centering
    \includegraphics[width=0.5\linewidth]{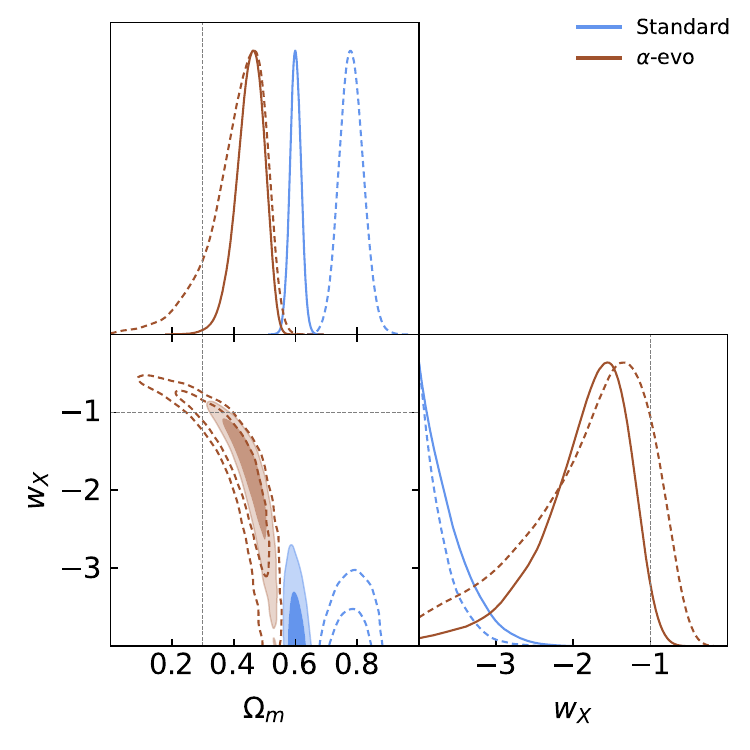}\includegraphics[width=0.5\linewidth]{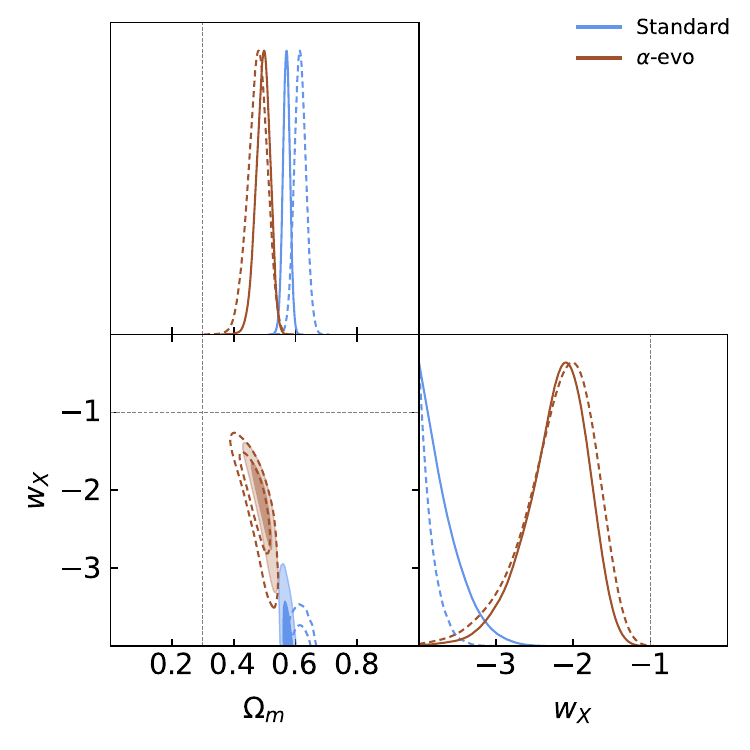}
    \caption{Flat XCDM constraints on $w_X$ and $\Omega_m$ from the QSO Hubble diagram built from L20 (left panel) and D24 (right panel). Dashed posteriors represent the results obtained considering the full covariance matrix of the luminosity distances. The grey-dotted lines show the reference values of $\Omega_m =0.3$ and $w_X = -1$.}
    \label{fig:mc_XCDM}
\end{figure*}

Finally, we perform cosmological parameter inference within the flat $\Lambda$CDM and XCDM models (see Sec. \ref{sec:cosmo}) using the full QSO Hubble diagrams reconstructed from the L20 and D24 samples. We assess both the impact of adopting the standard or the $\alpha$-evo correction of the RL relation and the role of the correlations among the reconstructed $\log D_L(z)$. The resulting one- and two-dimensional marginalized posterior distributions are shown in Figs. \ref{fig:mc_LCDM} and \ref{fig:mc_XCDM}, while the corresponding parameter constraints are summarized in Table \ref{tab:cosmoLX}.

Overall, accounting for the full covariance matrix generally broadens the uncertainty on the parameters relative to the analysis based on diagonal errors.
Within the standard relation, the $\Lambda$CDM constraints obtained with L20 show a matter-density posterior pushed against the upper prior boundary, $\Omega_m>0.959$ at $95\%$ confidence level (C.L.) yielding values of $H_0\simeq56-59\,\kms$, well below both CMB-based and local distance ladder determinations, and substantially lower even than those obtained from CCH alone \cite{Gomez-Valent:2018hwc,Gomez-Valent:2021hda} (see also \cite{Favale:2023lnp,Favale:2025mgk} for $H_0$ estimates obtained by combining CCH, SNIa and BAO, and \cite{dialektopoulos2026magnetardrivendainottirelation} for an $H_0$ determination obtained with CCH, the SNIa compilation of the master sample \cite{Dainotti2025JHEAp..4800405D} and GRBs driven by magnetars). This is particularly noteworthy because CCH are precisely the data used to calibrate the QSO distance ladder, and one would therefore expect the resulting Hubble parameter to be primarily driven by these measurements.

The D24 sample yields smaller uncertainties on $H_0$, with the tightest constraint $H_0=56.45\pm0.74\,\kms$, but shows the same boundary-driven behaviour of $\Omega_m$.


The situation changes substantially when the $\alpha$-evolution correction is included. In this case, the posterior distributions move away from the prior boundaries, yielding considerably more plausible parameter values. For the correlated L20 Hubble diagram, we obtain $H_0 = 71.5\pm4.5\,\kms$ and $\Omega_m = 0.300^{+0.067}_{-0.120}$, while D24 provides tighter constraints, $H_0 =71.8\pm2.2\,\kms$ and $\Omega_m = 0.307_{-0.055}^{+0.041}$. The values of $H_0$ are in this case fully compatible with the CCH-driven estimates of Refs. \cite{Gomez-Valent:2018hwc,Gomez-Valent:2021hda,Favale:2023lnp,Favale:2025mgk} and the recent estimates of GRBs combined with CCH \cite{dialektopoulos2026magnetardrivendainottirelation}.
The improvement obtained with D24 is consistent with the substantially smaller intrinsic dispersion of its calibrated RL relation ($0.088$ vs. $0.232$, see Table \ref{tab:calib_2}). Compared with the most recent CMB results from Planck+ACT+SPT, $H_0 = 67.19\pm0.38\,\kms$ and $\Omega_m = 0.3175\pm0.0055$ \citep{SPT-3G:2025bzu}, our $H_0$ constraints are compatible at the $1\sigma$ and $2.1\sigma$ levels for L20 and D24, respectively, while the CMB value of $\Omega_m$ lies within the 68\% C.L. for both samples.
We note, however, that since the RL relation is calibrated on CCH-reconstructed distances, the absolute distance scale, and therefore the $H_0$ constraints, are partly inherited from the CCH data, so that these values cannot be regarded as fully independent determinations of the Hubble parameter.
\begin{table*}[h]
    \centering
     \caption{Mean and 68\% C.L. on the parameters of the flat $\Lambda$CDM and XCDM models tested with QSOs alone, for the standard and $\alpha$-evolution relations. $H_0$ is in units of km\,s$^{-1}$\,Mpc$^{-1}$. Lower bounds on $\Omega_m$ and upper bounds on $w_X$ are given at 95\% C.L. and correspond to posteriors limited by prior boundaries (see Figs. \ref{fig:mc_LCDM} and \ref{fig:mc_XCDM}).}
    \label{tab:cosmoLX}
    \begin{tabular}{lcccc}
    \toprule
    &  \multicolumn{2}{c}{$\Lambda$CDM} &  \multicolumn{2}{c}{XCDM} \\ \cmidrule(lr){2-5}
         & $\Omega_m$ & $H_0$ & $\Omega_m$ & $w_X$ \\ \midrule
         Standard & & & \\ \midrule

         L20 uncorr.& $ >0.876$ & $57.04^{+0.74}_{-1.00}$ & $0.600\pm 0.018$ & $< -2.99$\\
         L20 corr. & $> 0.970$ & $59.3\pm 1.3 $ & $0.781\pm 0.039$ & $< -3.23$ \\
         D24 uncorr. & $>0.762$ & $57.59^{+0.97}_{-1.60}$ & $0.570\pm 0.011$ & $< -3.16$ \\
         D24 corr. & $> 0.959$ &  $56.45\pm 0.74$ & $0.615\pm 0.019$ & $< -3.58$  \\ \midrule
         $\alpha$-evo & & & \\   \midrule 

         L20 uncorr.& $ 0.405^{+0.056}_{-0.083}$ & $67.9\pm 2.7$ & $0.452^{+0.051}_{-0.036}$ & $-1.87^{+0.70}_{-0.32}$\\
         L20 corr. & $0.300^{+0.067}_{-0.120}$ & $71.5\pm 4.5$ & $0.410^{+0.110}_{-0.046}$ & $-1.82^{+1.00}_{-0.45}$ \\
         D24 uncorr. & $0.424^{+0.037}_{-0.046}$ & $67.7\pm 1.5$ & $0.494^{+0.025}_{-0.020}$ & $-2.21^{+0.46}_{-0.29}$ \\
         D24 corr. & $0.307^{+0.041}_{-0.055}$ & $71.8\pm 2.2$  & $0.476^{+0.034}_{-0.028}$ & $-2.18^{+0.54}_{-0.32}$\\ \bottomrule   
    \end{tabular}
\end{table*}
Our results for L20 using uncorrelated errors are fully consistent with those of \cite{Wu:2025pmx}, whose authors calibrated the standard and an evolution-corrected form of the RL relation with a similar approach based on GP and CCH data. They found $H_0 = 55.8_{-1.6}^{+1.1}\,\kms$ and $\Omega_m>0.914$ for the standard relation, and $H_0 = 70.2\pm3.3\,\kms$ and $\Omega_m = 0.380_{-0.095}^{+0.068}$ considering the evolution correction, to be compared with our uncorrelated results, $H_0=57.04^{+0.74}_{-1.00}\,\kms$ with $\Omega_m>0.876$, and $H_0=67.9\pm2.7\,\kms$ with $\Omega_m=0.405^{+0.056}_{-0.083}$, respectively. Calibrating the L20 sample with SNIa, \cite{Zhang:2024ndc} found $\Omega_m>0.903$ and $\Omega_m = 0.440_{-0.110}^{+0.073}$ for the standard and the $\alpha$-evo relation, respectively.
Fitting a flat $\Lambda$CDM with $H_0=70\,\mathrm{km\,s^{-1}\,Mpc^{-1}}$ and an EP evolution correction of the RL relation given by Eq. \eqref{eq:gz0}, \cite{Dainotti:2024aha} obtained $\Omega_m=0.240\pm0.064$ for the D24 sample, consistent within $\sim1\sigma$ with our $\alpha$-evo result.

In general, our results show that neglecting the off-diagonal terms of the reconstructed-distance covariance produces a systematic shift of the preferred cosmological parameters. For both L20 and D24, the $\alpha$-evo uncorrelated analysis of $\Lambda$CDM favours larger values of $\Omega_m$ ($\sim0.4$), together with lower values of $H_0$ ($\sim68\,\kms$). This illustrates that the correlations induced by the calibration procedure affect not only the width but also the location of the marginalized posterior distributions.

\begin{figure*}
    \centering
    \includegraphics[width=0.8\linewidth]{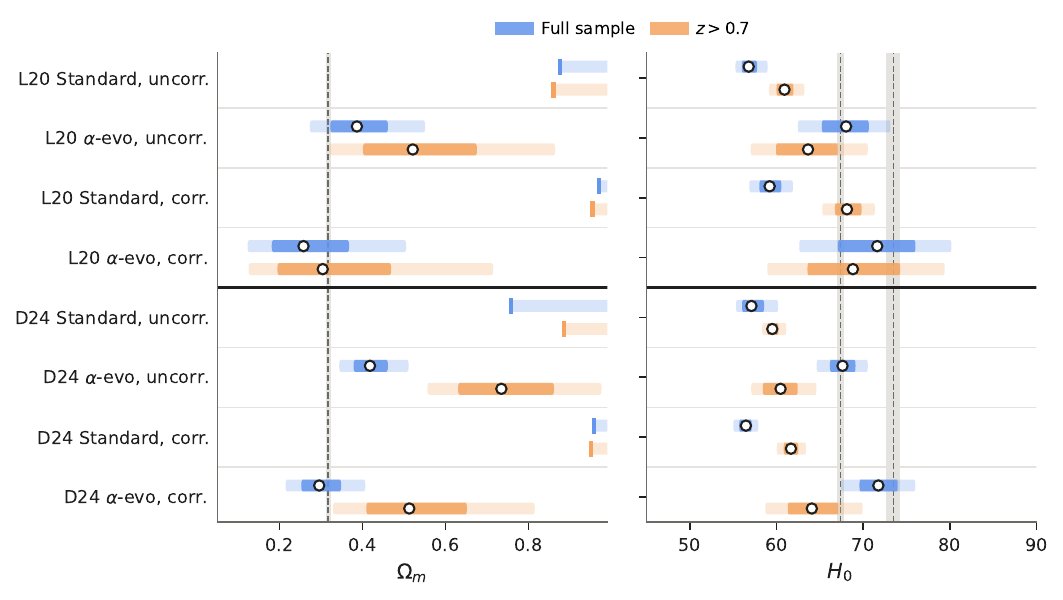}
    \caption{Flat $\Lambda$CDM fitting results with QSOs for all the cases listed on the $y$-axis, both for the full samples and considering the cut at $z>0.7$. Markers indicate the peak of the marginalized posterior, while the shaded bands show the 68\% and 95\% C.L. Vertical lines denote the CMB results from Planck+ACT+SPT, $H_0 = 67.19\pm0.38\,\kms$ and $\Omega_m = 0.3175\pm0.0055$ \citep{SPT-3G:2025bzu}, and the local determination of $H_0$, $H_0=73.5\pm0.81\,\kms$ \citep{H0DN:2025lyy}.}
    \label{fig:whisker_lcdm}
\end{figure*}

To assess the role of low-redshift sources, as consistently done in several tests throughout this work, we repeat the analysis by restricting the samples to $z>0.7$, leaving 2023 and 1041 objects in L20 and D24, respectively. We show the corresponding constraints in a whisker plot in Fig. \ref{fig:whisker_lcdm}, together with the baseline (full samples) analysis results described above.
For the standard relation, the boundary-driven behaviour is unchanged, with $\Omega_m>0.86$-$0.95$ at 95\% C.L. in all cases, and $H_0$ values increased to $\simeq60$-$68\,\kms$, as a consequence of the $\Omega_m$--$H_0$ degeneracy.
For the $\alpha$-evo relation, removing the $z<0.7$ sources shifts the posteriors toward larger $\Omega_m$ and lower $H_0$ along their degeneracy direction. For L20, the correlated analysis gives $\Omega_m=0.382^{+0.087}_{-0.190}$ and $H_0=69.0\pm5.3\,\kms$, which is still consistent with both the full-sample and the CMB values. It is more pronounced for D24, for which we obtain $\Omega_m=0.556^{+0.096}_{-0.150}$ and $H_0=64.2\pm2.9\,\kms$ in the correlated case, with the CMB value of $\Omega_m$ lying just below the lower bound of the 95\% confidence interval, which in this case reads $\Omega_m>0.33$.
This behaviour is actually expected as the D24 sample has a smaller scatter than the L20.

The XCDM baseline constraints, obtained by fixing $H_0=70\,\mathrm{km\,s^{-1}\,Mpc^{-1}}$, show a qualitatively similar dependence on both the adopted RL parametrization and the treatment of the covariance. Fits based on the standard relation again favour extreme regions of parameter space, with $w_X$ driven toward the lower edge of the prior ($w_X\lesssim-3$ at 95\% C.L. in all cases; see also \cite{Zhang:2024ndc}), so that the corresponding constraints, including the apparently precise values of $\Omega_m$, are bounded by the prior rather than by the data. After including the evolution correction, the posteriors are well contained within the explored parameter range, although the equation-of-state parameter remains only weakly constrained, and the strong $\Omega_m$--$w_X$ degeneracy shifts the matter density toward larger values than in $\Lambda$CDM. For L20, $w_X$ is consistent with a cosmological constant, with $w_X=-1$ lying within the 95\% confidence interval for both error treatments.
D24 prefers instead more negative values, $w_X=-2.21^{+0.46}_{-0.29}$ and $-2.18^{+0.54}_{-0.32}$ for the uncorrelated and correlated cases, respectively, with $w_X=-1$ lying outside the 95\% confidence intervals ($-3.03<w_X<-1.49$ and $-3.15<w_X<-1.36$).
This preference could reflect the residual departures from $\Lambda$CDM found for the D24 Hubble diagram, which, even after the evolution correction, falls below the $\Lambda$CDM prediction at $z\simeq2$-$2.5$ (see Fig. \ref{fig:HD} and Sec. \ref{sec:HD_comp}): distances systematically shorter than predicted at high redshift naturally push a constant $w_X$ fit toward phantom-like values and larger matter densities. Due to its smaller dispersion, D24 is more sensitive than L20 to such residual features, which explains why a similar but non-significant trend is found for L20. Moreover, the apparent discrepancy in the matter density is largely a consequence of the $\Omega_m$-$w_X$ degeneracy: when $w_X=-1$ is imposed, the same D24 data yield $\Omega_m=0.307^{+0.041}_{-0.055}$, in agreement with CMB-based determinations. A preference for phantom-like equations of state combined with large matter densities is a recurrent feature of QSO-based cosmological fits (see, e.g., \cite{Risaliti:2018reu, Bargiacchi:2021hdp,Lenart:2022nip, Khadka:2022aeg,Dainotti:2023bwq, Montiel:2025ctm}).

\begin{figure*}
    \centering
    \includegraphics[width=0.8\linewidth]{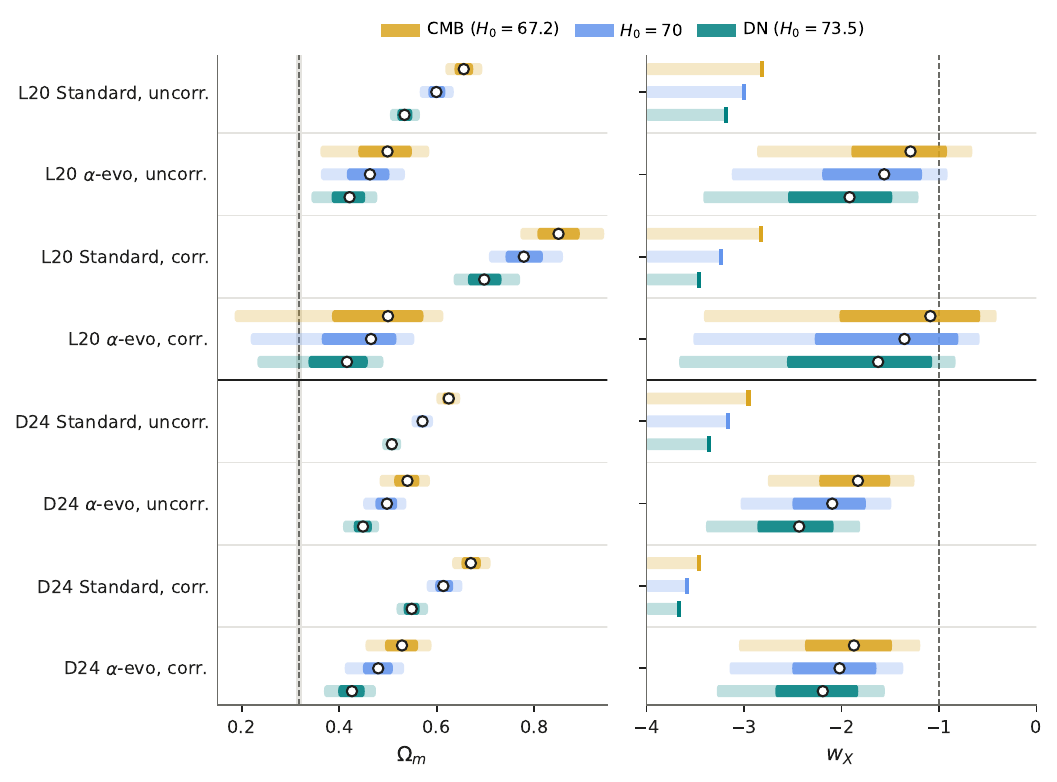}
    \caption{Flat XCDM fitting results with QSOs for all the cases listed on the $y$-axis, and for different fixed values of $H_0$ (with \textit{DN} identifying the result from the Local Distance Network \citep{H0DN:2025lyy}). Markers indicate the peak of the marginalized posterior, while the shaded bands show the 68\% and 95\% C.L. Vertical lines denote the CMB results from Planck+ACT+SPT, $\Omega_m = 0.3175\pm0.0055$ \citep{SPT-3G:2025bzu} and $w_X = -1$.}
    \label{fig:whisker_xcdm}
\end{figure*}

Since $H_0$ is fixed in the XCDM fits, we also test the dependence of these results on the adopted value by repeating the analysis with $H_0=67.4$ and $73.5\,\mathrm{km\,s^{-1}\,Mpc^{-1}}$, representative of CMB-based \citep{SPT-3G:2025bzu} and local distance-ladder \citep{H0DN:2025lyy} determinations, respectively. For ease of comparison, we present the results for all the assumed $H_0$ values in the whisker plot in Fig. \ref{fig:whisker_xcdm}. As expected, lowering $H_0$ shifts the posteriors toward larger $\Omega_m$ and less negative $w_X$: since the predicted luminosity distances scale as $H_0^{-1}$, a lower $H_0$ must be compensated by a stronger deceleration or a weaker acceleration, both of which shorten the distances. On the other hand, a larger $H_0$ produces the opposite effect on our parameters. For the $\alpha$-evo relation, adopting the CMB value brings $w_X$ closer to a cosmological constant, e.g. $w_X=-1.95^{+0.46}_{-0.27}$ and $-2.05^{+0.57}_{-0.33}$ for D24 in the uncorrelated and correlated cases, although $w_X=-1$ still lies above the upper edge of the 95\% confidence interval ($w_X<-1.25$ and $<-1.19$, respectively), while L20 remains fully consistent with it. Conversely, the local distance ladder value strengthens the phantom-like preference, with $w_X=-2.55^{+0.47}_{-0.31}$ and $-2.35^{+0.53}_{-0.32}$ for D24, and excludes $w_X=-1$ at 95\% C.L. also for L20 with uncorrelated errors ($w_X<-1.21$). For the standard relation, the same trend is observed in $\Omega_m$, while $w_X$ remains bounded by the lower edge of the prior in all cases.
These results show that the constraints on $w_X$ derived from high-redshift probes alone depend on the assumed expansion rate today, and that part of the phantom-like preference can be traded for a lower value of $H_0$. When $H_0$ is left free in $\Lambda$CDM, the same data prefer $H_0\simeq68$--$72\,\mathrm{km\,s^{-1}\,Mpc^{-1}}$ (see Table \ref{tab:cosmoLX}).

For completeness, we refit the XCDM model considering sources at $z>0.7$ and using $H_0=70\,\kms$. However, while the matter density parameter is only mildly affected by this cut, most of the information on $w_X$ is lost, as expected given that dark energy is subdominant at these redshifts. For the $\alpha$-evo relation, the remaining information still points toward phantom-like values (e.g. $w_X<-1.93$ and $<-1.55$ at 95\% C.L. for the D24 uncorrelated and correlated cases, respectively), while for the standard relation the posteriors remain prior-dominated, and in the correlated L20 case $\Omega_m$ is pushed toward unity, where the dark energy contribution vanishes and $w_X$ becomes unconstrained. In all the cases, the $w_X$ posteriors are one-sided and extend to the lower boundary of the prior, while those of $\Omega_m$ remain comparatively narrow. Such behaviour may arise either from a likelihood that is flat along $w_X$ or from projection (volume) effects arising from marginalization over the other parameters, which can shift and distort one-dimensional posteriors \citep{Gomez-Valent:2022hkb}. To distinguish between the two, we compare the marginalized posteriors with the corresponding profile distributions. We find that the posterior of $w_X$ closely follows the profile distribution, so that its shape is driven by the likelihood itself, which is nearly flat for strongly phantom values and disfavours $w_X=-1$ with, e.g., $\Delta\chi^2\sim7$ for the D24 $\alpha$-evo correlated case. We refer the reader to Appendix \ref{app:profile} for details on this test.

It is worth emphasizing that, given the present uncertainties, the results shown so far about the phantom-like preference should not be interpreted as compelling evidence for a departure from $\Lambda$CDM: high-redshift standardizable probes alone do not yet provide sufficient constraining power to robustly discriminate among late-time expansion models. Nevertheless, their broad redshift coverage makes them particularly valuable when combined with other independent probes such as GRBs \citep{Lusso:2019akb, Bargiacchi:2023jse, Dainotti:2023bwq}.
To further leverage the model-independent calibration of high-redshift standardizable probes, we therefore repeat the cosmological analysis by combining QSO and GRB luminosity distances. The latter comprises 50 objects extending up to $z=5$ \citep{Dainotti:2020azn} (see Sec. \ref{sec:data}) and are obtained in our previous work by calibrating the Dainotti relations using CCH \cite{Favale:2024lgp}: remarkably, also for GRBs we found that accounting for redshift evolution is able to cure the bias towards smaller luminosity distances detected at $z\gtrsim2$ (see also \cite{Postnikov2014ApJ...783..126P}). Given the intrinsic scatter ($\sigma_{\rm int}=0.20$, decreasing to $0.18$ when an evolution correction of the form given in Eq. \eqref{eq:gz0} is included \citep{Favale:2024lgp}) and the relatively small size of the GRB sample compared with the QSO samples considered here, its statistical weight in the combined likelihood is however expected to be limited. 
The largest effect is found for L20 with the $\alpha$-evo relation and uncorrelated errors, for which GRBs slightly shift the constraints toward the $\Lambda$CDM expectation, from $\Omega_m=0.405^{+0.056}_{-0.083}$ to $0.382^{+0.054}_{-0.077}$ in $\Lambda$CDM, and from $w_X=-1.87^{+0.70}_{-0.32}$ to $-1.61^{+0.58}_{-0.27}$ in XCDM, with a reduction of the uncertainties of a few percent on $\Omega_m$ and $\sim15\%$ on $w_X$. This impact is consistent with the larger dispersion of the UV/X-ray relation calibrated with L20, which reduces the relative statistical weight of the QSOs compared with GRBs. For D24, whose smaller dispersion makes the QSO Hubble diagram more dominant, the phantom-like preference of the $\alpha$-evo XCDM fits is unaffected, with $w_X=-2.10^{+0.43}_{-0.26}$ and $-2.18^{+0.54}_{-0.33}$ for the uncorrelated and correlated cases. 
All the conclusions drawn from QSOs alone therefore hold for the combined sample. For completeness, we report the joint constraints in Table \ref{tab:cosmoLX_grb} of Appendix \ref{app:grb}.

Future missions such as High-$z$ GUNDAM \citep{GUNDAM} and Cosmic Explorer \cite{Reitze:2019iox} will detect larger numbers of GRBs at high redshift, allowing a better understanding of the impact of redshift evolution. Indeed, there have been works in the recent literature to increase the sample size of GRBs by estimating their redshifts with machine learning models. In relation to the use of GRBs to test the XCDM model, \citep{Dainotti2027JHEAp..5500728D} has shown that with the use of redshift estimators \citep{Dainotti2024ApJ...967L..30D,Narendra_2025} and lightcurve reconstruction \cite{Dainotti:2023kwj, Manchanda2025LCR,Kaushal:2025acg,Gupta2026,Garg2026} GRBs alone could already reach the same precision on $w_X$ comparable to that of Planck, and in less than 10 years that of DESI, extending earlier GRB forecasts within the $\Lambda$CDM on $\Omega_m$, see \cite{Dainotti2022MNRAS.514.1828D}. This will be made possible by enlarging the optical sample leveraging a recent GRB optical catalog \citep{Dainotti2024MNRAS.533.4023D}, and by additional follow-up observations guided by X-ray GRB classifiers \citep{dainotti2025grbredshiftclassifierfollowup}.

\section{Discussion}\label{sec:discussion}
In this Section, we summarize the main findings of our analysis and discuss their implications.

\textit{Calibration and redshift evolution. } Calibrating the standard RL relation with CCH and GPs yields parameters consistent with previous determinations, with a slope $\gamma\simeq0.6$ and an intrinsic dispersion of $\delta_{\rm int}\simeq0.24$ for L20. On the other hand, the selected subsample D24 confirms its substantially smaller dispersion, $\delta_{\rm int}\simeq0.09$, with RL parameters compatible with those of L20.

Our low-redshift calibration strongly favours an effective redshift evolution of the relation, with $\alpha$ differing from zero at $6$--$7\sigma$ for both samples and $\Delta$BIC$\,\approx31$ and $39$ for L20 and D24, respectively \citep{Jeffreys:1939xee}. This preference is not driven by low-redshift sources, as it persists at more than $5\sigma$ when only objects at $z>0.7$ are considered, consistently with \cite{Li:2024hed}. 
The correction for the redshift evolution, which was previously analyzed in \citep{Dainotti:2022rfz,Dainotti2023ApJ...950...45D,Lenart:2022nip,Dainotti:2024aha,Dainotti:2024bth} finds similar slope evolution (for details about the method see Appendix \ref{app:EP}). Indeed, the evolution-corrected relation yields a slightly lower slope and a correspondingly larger normalization, while the intrinsic dispersion is only marginally reduced, to $0.233$ for L20 and $0.088$ for D24. The value of $\alpha$ inferred from the calibration agrees with that implied by the EP method applied over the same redshift range, for both samples, while being independent of both a fiducial cosmology and the adopted flux limits.

We tested alternative evolutionary prescriptions, such as redshift-dependent slopes and variations in $\delta_{\rm int}$ with redshift and flux. We found the binned slope to be stable and consistent with the baseline calibration, while both the linear trend in $\gamma(z)$ and the evolution of $\delta_{\rm int}$ found for D24 are driven by the sources at $z<0.7$ (see also \citep{Lusso:2025bhy}), where less restrictive flux limits allow a more heterogeneous population, possibly affected by host-galaxy contamination in the UV emission, to enter the samples. Moreover, the calibrated values of $\gamma$ and $\beta$ are insensitive to the assumed parametrization of the scatter, agreeing within $0.3\sigma$ with the constant $\delta_{\rm int}$ case. Although none of these prescriptions provides a better description of the data, these tests complement previous studies by assessing all these evolutionary models within a common calibration framework, and support the effective $\alpha$ parametrization as an adequate description of the redshift evolution within the calibration range.

\textit{Likelihood assumptions. }Following previous approaches used for SNIa \citep{Dainotti:2024gca}, and QSOs \citep{Dainotti:2023bwq,Bargiacchi:2023jse}, we assessed the statistical distribution of the residuals entering the calibration likelihood with both the uncorrelated and correlated errors. We found a preference for a logistic distribution for L20 and for a Student's $t$ distribution for D24. These alternative likelihoods yield parameters consistent within $\lesssim1\sigma$ with those obtained using a Gaussian likelihood, for both the standard and the $\alpha$-evo relations. Therefore, despite non-Gaussian features in the residuals, our low-$z$ calibration is sufficiently reliable to the likelihood choice that we can regard the Gaussian likelihood as an adequate baseline, while stressing that the distribution of the residuals should always be tested, since an inappropriate likelihood assumption could bias the cosmology inferred from standardizable candles (see, e.g., \citep{Bargiacchi:2023jse, Dainotti:2024gca}).

\textit{Departures from $\Lambda$CDM with extended QSO Hubble diagrams. }
We built the QSO Hubble diagram up to $z\simeq7.5$, by propagating, for the first time, measurement uncertainties, the correlations induced by the shared calibration parameters, and the contribution from intrinsic dispersion into a full covariance matrix. This allowed us to isolate the impact of calibration-induced correlations on the distance estimates and their cosmological interpretation. We indeed found a coherent suppression of the residuals, especially for the evolution-corrected L20 Hubble diagram result, which yields a reduced $\chi^2$ of $\sim\,$0.6 with the reference $\Lambda$CDM cosmology.
Through an eigenmode decomposition of the covariance, end-to-end simulations, and tests on flux-limit selection effects and survey heterogeneity, we showed that this value is not driven by sources close to the flux limits or by any individual subsample, but arises from the correlated calibration uncertainty, whose coherent modes are down-weighted by the full covariance. In this context, the reduced chi-square is therefore not a reliable goodness-of-fit estimator. We note, however, that the situation does not improve if the off-diagonal correlations are neglected, since we obtain $\chi^2_{\rm red}$ values indicative of a poor fit (between 1.4 and 1.8) in all cases considered.

We further investigated deviations from the flat $\Lambda$CDM model in redshift bins. With the standard relation, the reconstructed Hubble diagrams fall systematically below the $\Lambda$CDM prediction at $1.6\lesssim z\lesssim3$, with deviations exceeding $3\sigma$ for both samples and reaching $\sim7.3\sigma$ for D24 at $\bar z_b\simeq1.9$ and $2.5$. Including the evolution correction substantially reduces these departures for L20, leaving a single bin at $\bar{z}_b\simeq2.1$ with a $2.7\sigma$ deviation, while for D24 significant tensions persist, up to $\sim4.7\sigma$ at $\bar{z}_b\simeq1.9$ and $2.5$, with additional 3--3.5$\sigma$ deviations between $\bar z_b\simeq1.0$ and $2.7$. The different behaviour of the two samples largely reflects the $\sim40\%$ higher precision of the D24 binned residuals. 
We note, however, that previous claims of $\gtrsim4\sigma$ deviations \citep{Risaliti:2018reu,Lusso:2019akb,Lusso:2020pdb,Bargiacchi:2021fow,Sacchi:2022ofz,Bargiacchi:2023rfd} mostly relied on anchoring the QSO distances to SNIa and on cosmographic expansions. Our CCH-based calibration and the direct comparison with specific models show that the residual deviations are strongly reduced, but not entirely removed, by the evolution correction.

\textit{Cosmological constraints. }
The inferred cosmology constraints highlight the importance of considering evolution correction and propagating calibration uncertainties consistently into the cosmological analysis. Within both the flat $\Lambda$CDM and XCDM models, and for both samples and error treatments, cosmological fits of the QSO Hubble diagram based on the standard relation are unable to constrain the model parameters, which are bounded by the prior, driving $\Omega_m$ toward unity and consequently $H_0$ to low values, typically $\simeq56$--$59\,\kms$. A similar trend of larger values of $\Omega_m$ accompanied by smaller values of $H_0$ is consistent with findings in previous works  \citep{Colgain:2022nlb,Lenart:2022nip, Khadka:2022aeg, colgain2024puttingflatlambdacdmredshift, Zhang:2024ndc, Wu:2025pmx}.
Once evolution is included, both samples are consistent with flat $\Lambda$CDM, broadly in agreement with previous evolution-corrected analyses \citep{Zhang:2024ndc, Dainotti:2024aha, Wu:2025pmx}, with the constraints on $H_0$ being partly inherited from the CCH calibration. In the correlated case, $\Omega_m=0.300^{+0.067}_{-0.120}$ and $H_0=71.5\pm4.5\,\kms$ for L20, and $\Omega_m=0.307^{+0.041}_{-0.055}$ and $H_0=71.8\pm2.2\,\kms$ for D24, with the CMB-preferred value of $\Omega_m$ lying within the $68\%$ confidence interval. It is worth noticing that neglecting the off-diagonal terms of the covariance shifts the posteriors toward larger $\Omega_m$ and lower $H_0$, showing that the correlations affect not only the uncertainties but also the location of the constraints.
In the XCDM model, with $H_0$ fixed, L20 is consistent with a cosmological constant, whereas D24 prefers phantom-like values, $w_X\simeq-2.2$, with $w_X=-1$ lying just outside the $95\%$ interval. This preference may trace back to residual departures of the D24 Hubble diagram at $z\sim$1.9--2.5, which D24 picks up more strongly than L20 because of its smaller dispersion, and is accompanied by large values of $\Omega_m$ through the $\Omega_m$--$w_X$ degeneracy. A similar combination of phantom-like $w_X$ and large $\Omega_m$ is recurrently found in QSO-based analyses (see, e.g., \citep{Risaliti:2018reu, Bargiacchi:2021hdp, Zhang:2024ndc}), which, unlike ours, rely on SNIa through either the calibration or a joint fit. Imposing $w_X=-1$, the same data yield $\Omega_m\simeq0.31$. Restricting the fits to $z>0.7$, the likelihood becomes flat for strongly phantom values so that the marginalized limits on $w_X$ depend on the prior range, although $w_X=-1$ remains disfavoured. A comparison with the profile distributions reveals no projection (volume) effects on $w_X$.
Finally, combining QSOs with the GRB distances of \cite{Favale:2024lgp} leaves all these conclusions unchanged, as the statistical weight of current GRBs in the joint likelihood is limited, but future analysis of GRBs thanks to machine learning redshift inference will allow more stringent constraints \cite{Dainotti2027JHEAp..5500728D}.

\section{Summary \& Conclusions}\label{sec:conclusions}
Quasars offer a promising means of extending the cosmic distance scale beyond the redshift range densely sampled by SNIa and BAO. Together with complementary probes, such as GRBs and future gravitational-wave standard sirens, they can help test the expansion history across a still largely unexplored interval between late-time distance measurements and the CMB, as well as fundamental assumptions such as the cosmic distance-duality relation \citep{Zheng:2020fth, Pedrotti:2026qsk}. Their use as cosmological tools, however, still requires a deeper understanding of both the physical processes underlying the UV/X-ray emission and the empirical relation through which they are standardized. This is particularly relevant in light of current cosmological tensions and of the growing number of analyses combining QSOs with other probes, each with its own systematic uncertainties, calibration requirements, and underlying assumptions. Several of these analyses have indeed reported tension with $\Lambda$CDM at $\gtrsim4\sigma$ (see, e.g., \citep{Risaliti:2018reu,Lusso:2019akb,Lusso:2020pdb,Bargiacchi:2021fow, Sacchi:2022ofz, Bargiacchi:2023rfd}).

In this paper, we have contributed to this ongoing work by investigating several aspects of quasar standardization and their impact on the inferred distance scale and cosmology. Building on the framework we developed for GRBs in \cite{Favale:2024lgp}, we calibrated the RL relation of the L20 compilation \citep{Lusso:2020pdb} and of the reduced-dispersion D24 subsample \citep{Dainotti:2024aha} on luminosity distances reconstructed from CCH data at $z\lesssim2$ through Gaussian Processes, without assuming any cosmological model and without relying on SNIa or cosmographic expansions. We have presented a thorough analysis that extends and improves upon previous works by examining, under the umbrella of a common calibration framework, several aspects, from the role of different redshift evolution prescriptions, calibration likelihoods, and sample selection, to the propagation of correlated uncertainties into the reconstructed Hubble diagram. Our main results are the following.
\begin{itemize}
    \item The standard relation yields $\gamma\simeq0.6$, with an intrinsic dispersion of $0.235$ for L20 and $0.090$ for D24, consistent with previous determinations.
    \item An effective redshift evolution, parametrized as $\alpha\log(1+z)$, is strongly preferred over the standard relation ($6$--$7\sigma$), even when restricting to $z>0.7$ ($\approx5\sigma$). Evolving slopes or intrinsic scatter, instead, are not supported once the sources at $z<0.7$ are excluded.

    \item The standard relation yields prior-dominated cosmological constraints. With the evolution correction, departures from $\Lambda$CDM are substantially reduced for L20, and flat $\Lambda$CDM fits yield $\Omega_m=0.300^{+0.067}_{-0.120}$ and $H_0=71.5\pm4.5\,\kms$ for L20, and $\Omega_m=0.307^{+0.041}_{-0.055}$ and $H_0=71.8\pm2.2\,\kms$ for D24.
    \item D24, however, retains deviations of up to $\sim4.7\sigma$ at $z\simeq1.9$--$2.5$, which may underlie its preference for phantom-like values in XCDM: with $H_0$ fixed, $w_X\simeq-2.2$, and $w_X=-1$ lies outside the 95\% confidence interval. This preference is degenerate with $\Omega_m$. It is not produced by projection effects and is unchanged by the inclusion of GRBs. L20 is instead consistent with $w_X=-1$. 
    This difference is likely driven by the fact that the D24 sample has a 61\% smaller intrinsic scatter compared to L20 and is therefore able to determine departures from $\Lambda$CDM more precisely.
\end{itemize}
Taken together, our results show that accounting for evolution reduces the deviations from the $\Lambda$CDM prediction for L20, while non-negligible residual discrepancies persist in the lower-dispersion D24 sample. The latter provides greater sensitivity to coherent structure in the Hubble diagram. 

Fully interpreting that structure requires distinguishing cosmological information from effects associated with selection, calibration, and the adopted evolution prescription. The construction of homogeneous samples (see, e.g., \citep{Risaliti:2026uum}) is therefore essential to keep all these aspects under control and to advance the use of QSOs as cosmological tools.
On the other hand, in order to increase sample sizes we need to combine samples from different surveys, thus homogeneity is very challenging to achieve.
Our analysis also shows the importance of retaining the correlations generated by the shared calibration parameters. Their impact cannot be assessed from the individual distance uncertainties alone, since even modest off-diagonal terms can alter the weight assigned to coherent residual patterns, and consequently affect both goodness-of-fit statistics and cosmological constraints. A reliable use of quasars as standardizable candles therefore requires both a well-characterized relation and a consistent treatment of the covariance of the reconstructed distances.

This work provides a comprehensive assessment of several methodological choices entering quasar standardization. It is not intended to establish a definitive physical model of the UV/X-ray relation nor to resolve the origin of the reported cosmological discrepancies. Rather, it identifies which aspects of the calibration and standardization require further validation and provides a framework for testing their impact on the quasar distance scale. Forthcoming data, combining the X-ray coverage of eROSITA \citep{eROSITA:2024oyj} with large optical and UV samples such as those expected from Euclid \citep{EUCLID:2011zbd} and other spectroscopic surveys, together with new CCH measurements extending the calibration range to higher redshift, will make it possible to test the evolution of the RL relation over a wider redshift interval and to fully exploit QSOs as cosmological probes, alone or in combination with GRBs, which are independent observables at high-$z$.


\appendix
\section{Efron and Petrosian method}\label{app:EP}
In this Appendix, we report the results of the application of the EP method \citep{efron1992simple} used to determine the coefficients $k_{\rm X}$ and $k_{\rm UV}$ entering Eq. \eqref{eq:RL_kL}, which represents the evolution-corrected RL relation obtained by modelling the redshift evolution of the luminosities through Eq. \eqref{eq:gz0}.

\begin{figure}
    \centering
    \includegraphics[width=\linewidth]{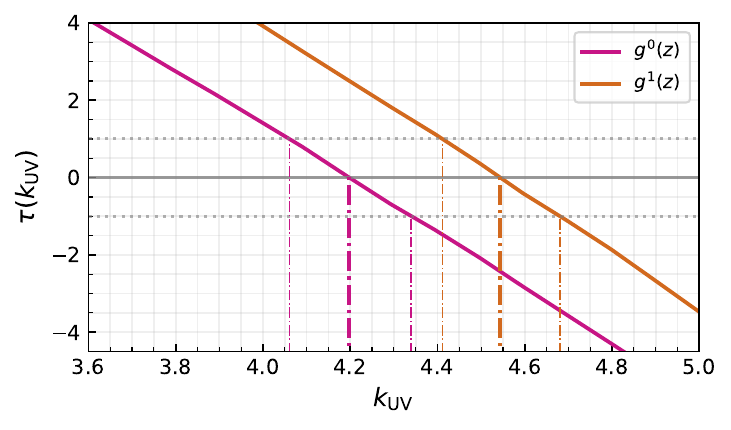}
    \includegraphics[width=\linewidth]{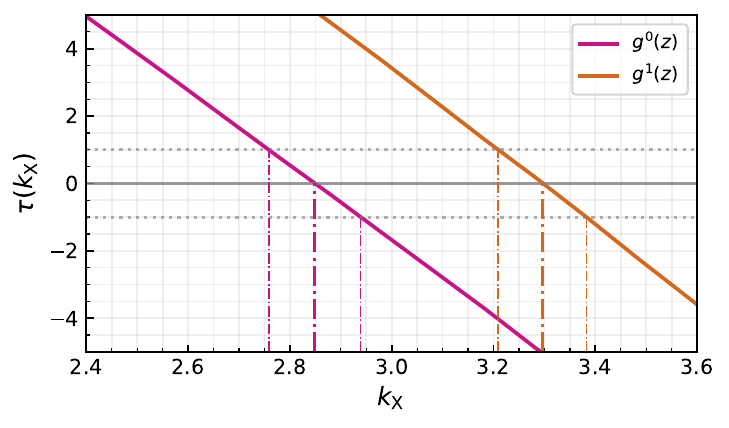}
    \caption{$\tau(k)$ curves for D24 obtained from the EP method at $z\leq z_{\rm cal}$ for both UV (top panel) and X-ray (bottom panel) bands. Dot-dashed lines represent the intersection of $\tau(k)$ with $\tau=0$ and $|\tau|\leq1$, which gives the values reported in Table \ref{tab:EP}.}
    \label{fig:EP}
\end{figure}

In Sec. \ref{sec:EP}, we briefly introduce the EP method as a non-parametric technique designed to recover the intrinsic redshift evolution of a luminosity from a flux-limited sample, accounting for the truncation induced by the flux limit. For each source $i$, one defines the associated set of objects that could have been observed at its redshift, i.e., those with $z_j\leq z_i$ and luminosity above the minimum luminosity $L_{{\rm min},i}$ detectable at $z_i$. Within each associated set, the rank $\mathcal{R}_i$ of source $i$ is computed, and the degree of correlation between luminosity and redshift is quantified through the modified Kendall statistic
\begin{equation}\label{eq:tau}
\tau = \frac{\sum_i\left(\mathcal{R}_i-\mathcal{E}_i\right)}{\sqrt{\sum_i\mathcal{V}_i}}\,,
\end{equation}
where $\mathcal{E}_i=(1+N_i)/2$ and $\mathcal{V}_i=(N_i^2-1)/12$ are the expected mean and variance of the rank, and $N_i$ is the number of objects in the associated set of source $i$. The luminosities are then de-evolved as Eq. \eqref{eq:Lprime}, and the coefficient $k$ is determined by requiring $\tau(k)=0$, corresponding to the absence of any residual correlation between $L^\prime$ and redshift.
$|\tau|>n$ rejects the hypothesis of independence at approximately the $n\sigma$ level, so that the interval satisfying $|\tau|\leq1$ can be used to define the $1\sigma$ uncertainty on $k$ \citep{Dainotti:2022rfz, Lenart:2022nip}.
We apply the method separately to the UV and X-ray luminosities of both the L20 and D24 samples, adopting the limiting fluxes $F_{\rm UV,lim}=4.5\times10^{-29}\,\mathrm{erg\,s^{-1}\,cm^{-2}\,Hz^{-1}}$ and $F_{\rm X,lim}=6\times10^{-33}\,\mathrm{erg\,s^{-1}\,cm^{-2}\,Hz^{-1}}$\footnote{We verified that adopting $F_{\rm lim}$ which include all the sources changes the coefficients $k$ by only 0.3$\sigma$ from the present results.} \citep{Dainotti:2022rfz} (see Sec. \ref{sec:add_tests}). In addition to the power law function, we also consider the $z_{\rm cr}$ parametrization in Eq. \eqref{eq:gz0_turnover} and described in Sec. \ref{sec:EP}.
The resulting coefficients are reported in Table \ref{tab:EP} and, as a representative case, the D24 $\tau(k)$ curves obtained at $z\leq z_{\rm cal}$ are shown in Fig. \ref{fig:EP}.

\begin{table}[h]
\centering
\caption{Evolutionary coefficients obtained with the EP method for the UV and X-ray luminosities of the L20 and D24 samples, adopting the evolutionary functions $g^0(z)=Z^k$ of Eq. \eqref{eq:gz0} and $g^1(z)=(Z^k z_{\rm cr}^k)/(Z^k + z_{\rm cr}^k)$ of Eq. \eqref{eq:gz0_turnover}, with $Z=1+z$ and $z_{\rm cr}=3.7$. First half results refer to the full samples, while the second half is the analysis restricted to $z_{\rm cal}$. Uncertainties correspond to $|\tau|\leq1$.}\label{tab:EP}
\begin{tabular}{lcccc}
\toprule
& \multicolumn{2}{c}{L20} & \multicolumn{2}{c}{D24}\\
\cmidrule(lr){2-3}\cmidrule(lr){4-5}
$g(z)$ & $k_{\rm UV}$ & $k_{\rm X}$ & $k_{\rm UV}$ & $k_{\rm X}$ \\
\midrule
$g^0$ & $3.67\pm0.08$ & $2.69\pm0.06$ & $3.71\pm0.10$ & $2.71\pm0.06$ \\
$g^1$ & $4.36\pm0.08$ & $3.36\pm0.06$ & $4.41\pm0.10$ & $3.42\pm0.06$ \\ \midrule
$g^0$ & $4.00\pm0.11$& $2.81\pm0.09$ & $4.20\pm0.14$ & $2.85\pm0.09$ \\
$g^1$ & $4.36\pm0.10$ & $3.26\pm0.08$ & $4.54\pm0.13$ & $3.30\pm0.09$ \\
\bottomrule
\end{tabular}
\end{table}

For a given evolutionary function, the coefficients obtained for L20 and D24 full samples are compatible within $\lesssim1\sigma$. The function $g^1$ systematically produces coefficients greater than $g^0$, by $\simeq0.7$ for both bands and both samples. This difference does not indicate an inconsistency between the two results, since $k$ has a different meaning in the two parametrizations: in order to reproduce the same overall evolution across the redshift range of the sample, $g^1$ requires a steeper evolution at low redshift to compensate for its flattening at $z\simeq z_{\rm cr}$.
Results for L20 are fully compatible with those obtained for the same sample in \cite{Dainotti:2022rfz,Lenart:2022nip,Wu:2025pmx}.
Restricting the application of the EP method to $z\leq z_{\rm cal}$, we find $1-1.5\sigma$ compatibility between L20 and D24 coefficients for a given $g(z)$.
In this case, the EP coefficients can be directly compared with the effective evolution parameter adopted in our baseline analysis through Eq. \eqref{eq:alpha}. Using the $g^0$ coefficients together with the values of $\gamma$ obtained from the uncorrelated and correlated calibrations, the $z\leq z_{\rm cal}$ EP results imply $\alpha=k_{\rm X}-\gamma k_{\rm UV}\simeq0.44$ and $0.47$ for L20, and $\simeq0.32$ and $0.33$ for D24, in excellent agreement with the calibrated values for both samples (see Table \ref{tab:calib_2}). The parameter $\alpha$ inferred from our calibration therefore describes the net redshift evolution of the RL relation within $z\lesssim z_{\rm cal}$, consistently with the EP method applied over the same range, despite the different assumptions underlying the two approaches (the EP method relying on a fiducial cosmology and on the adopted flux limits, and our calibration inferring $\alpha$ directly from the CCH-reconstructed distances).
In principle, following a similar principle discussed in \citep{Lenart:2022nip}, one can obtain several treatments of the EP method for different cosmological analyses, but this analysis is beyond the scope of the current paper.

\section{Profile likelihood test}\label{app:profile}
In this Appendix, we present a profile likelihood analysis to assess whether projection (volume) effects influence XCDM parameter constraints obtained for the $z>0.7$ subsamples (see Sec. \ref{sec:results_cosmofits}), thus biasing our conclusions.
\begin{figure*}
\centering
\includegraphics[width=0.8\linewidth]{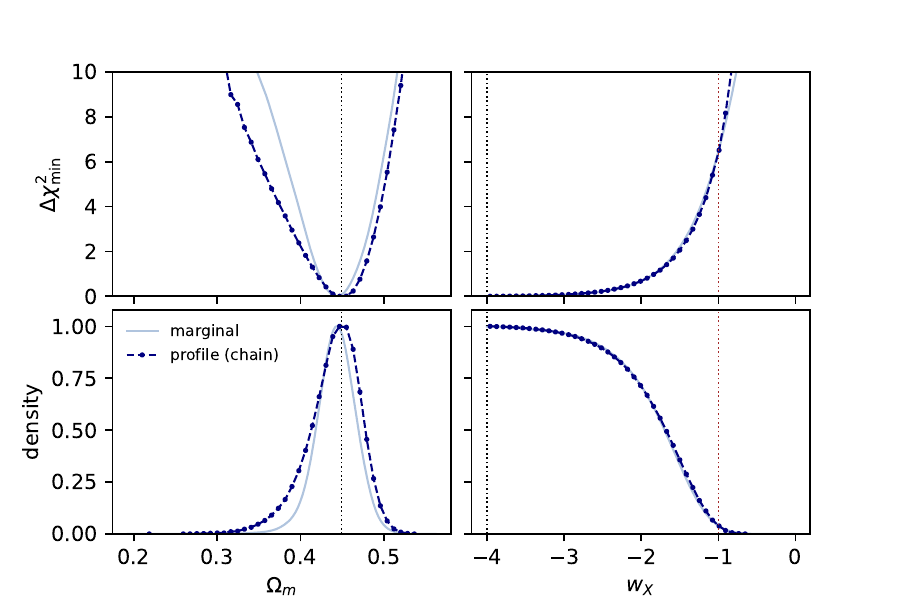}
\caption{Comparison between marginalized posteriors (light blue) and profile distributions (dark blue) obtained from the Markov chains as the minimum $\chi^2$ within 40 bins of each parameter, for the flat XCDM fit of D24 with the $\alpha$-evo relation, correlated errors, and $z>0.7$. Upper panels: $-2\ln(\mathcal{P}/\mathcal{P}_{\rm max})$ for the marginalized posteriors and $\Delta\chi^2_{\rm min}$ for the profile distributions. Lower panels: normalized distributions. The black dotted lines mark the best fit, which lies at the lower boundary of the prior for $w_X$, and the brown dotted line marks $w_X=-1$, corresponding to $\Delta\chi^2_{\rm min}\simeq7$.}
\label{fig:volume}
\end{figure*}
One-dimensional marginalized posteriors are obtained by integrating the full posterior, $\mathcal{P}(\theta_1,\theta_2)$, over the remaining parameters, \begin{equation}\label{eq:marg}
\mathcal{P}(\theta_1) = \int \mathcal{P}(\theta_1,\theta_2)\,{\rm d}\theta_2\,,
\end{equation}
so that they depend on the volume of parameter space compatible with the data at each value of $\theta_1$. However, when the likelihood is non-Gaussian, e.g. in the presence of curved degeneracies or of directions along which it is nearly flat, this volume can shift or distort the marginalized posteriors with respect to the regions actually preferred by the data. Such projection effects can be identified by comparing $\mathcal{P}(\theta_1)$ with the profile distribution \citep{Gomez-Valent:2022hkb}
\begin{equation}\label{eq:profile}
\tilde{\mathcal{P}}(\theta_1) = \max_{\theta_2}\mathcal{P}(\theta_1,\theta_2)\propto\exp\left[-\frac{1}{2}\Delta\chi^2_{\rm min}(\theta_1)\right]\,,
\end{equation}
which does not involve any integration over the remaining parameters $\theta_2$. The last relation holds for flat priors, as in our case, with $\Delta\chi^2_{\rm min}(\theta_1)=\chi^2_{\rm min}(\theta_1)-\chi^2_{\rm min}$, where, for a non-Gaussian likelihood, $\chi^2\equiv-2\ln\mathcal{L}$ up to a constant. Following \cite{Gomez-Valent:2022hkb}, we estimate $\tilde{\mathcal{P}}(\theta_1)$ directly from the Markov chains, by dividing the range of $\theta_1$ into bins and taking the minimum $\chi^2$ within each of them. Agreement between the two distributions indicates that volume effects do not appreciably alter the inferred distribution within the explored parameter range and numerical accuracy.

As a representative case of the XCDM fits restricted to $z>0.7$, we apply this test to the D24 sample with the $\alpha$-corrected luminosity distances and correlated errors. As mentioned in Sec. \ref{sec:results_cosmofits}, the $w_X$ posteriors from these fits are strongly one-sided and nearly flat toward the prior boundary, a situation in which projection effects could be expected. We show the results in Fig. \ref{fig:volume}, where we compare $-2\ln(\mathcal{P}/\mathcal{P}_{\rm max})$ and $\Delta\chi^2_{\rm min}$ (upper panels) and the corresponding normalized distributions (lower panels).
For $w_X$, the marginalized posterior and the profile distribution coincide over the whole prior range. The shape of the posterior is therefore not heavily distorted by marginalization effects, but reflects the likelihood itself, which is nearly flat for $w_X\lesssim-2.5$ ($\Delta\chi^2_{\rm min}\lesssim0.2$), with the best fit lying at the lower boundary of the prior, and increases steeply toward $w_X=-1$, where $\Delta\chi^2_{\rm min}\simeq7$. This behaviour reflects the insensitivity of high-redshift distances to $w_X$ for strongly phantom values, for which the dark energy density becomes negligible at $z\gtrsim0.7$.
A mild projection effect is instead found for $\Omega_m$: the marginalized posterior peaks close to the best fit ($\Omega_m=0.443$ and $0.449$, respectively), but it is narrower than the profile distribution. As can be seen from the figure, the marginalized posterior underestimates the 68\% uncertainty on $\Omega_m$, by roughly 18\%. The difference increases in the low-$\Omega_m$ tail: lower values of the matter density are compatible with the data only within a narrow range of $w_X$ close to $-1$, and are therefore suppressed by the marginalization over the plateau of $w_X$, where a larger parameter volume is available at larger $\Omega_m$.
To assess whether this reduced uncertainty can be inherent to the adopted likelihood, we repeat the XCDM fit with the Student's $t$ distribution, whose PDF is defined in Eq. \eqref{eq:studentst}, and whose parameters are obtained by following the procedure described in Sec. \ref{sec:like_test}, applied here to the normalized residuals of the same Hubble diagram, yielding $\nu=11.39$ and $s=0.91$ (see also Sec. \ref{sec:results_evo} for the corresponding results of the D24 calibration). We find that the best-fit values of $\Omega_m$ and $w_X$ are unchanged, while the uncertainty on $\Omega_m$ decreases by $\simeq11\%$. This behaviour is expected: for a large number of correlated data points, $N\gg\nu$, the multivariate Student's $t$ distribution is equivalent, around its maximum, to a Gaussian likelihood whose covariance is rescaled by a single factor fixed by the data, namely the reduced chi-square of the Gaussian fit. Since $\chi^2_{\rm red}\simeq0.79<1$, all uncertainties are reduced by a factor $\sqrt{\chi^2_{\rm red}}\simeq0.89$, in agreement with the $11\%$ decrease found for $\Omega_m$. However, as discussed in Sec. \ref{sec:results_cosmo}, the low $\chi^2_{\rm red}$ does not reflect an overestimation of the individual distance uncertainties, but the down-weighting of the coherent residual modes induced by the shared calibration parameters. In the uncorrelated case, where the residuals are not compressed, the two likelihoods yield the same uncertainty on $\Omega_m$, as we explicitly verified. Moreover, the comparison with the profile distribution yields the same picture as in the Gaussian case, with the marginalized posterior underestimating the $68\%$ uncertainty on $\Omega_m$ by $\simeq15\%$, against $\simeq18\%$ for the Gaussian likelihood. This mild projection effect is therefore independent of the adopted likelihood, and does not significantly affect our conclusions.

\section{QSO+GRB cosmological constraints}\label{app:grb}
In Sec. \ref{sec:results_cosmofits}, we showed that including GRB distances in addition to the QSO ones leaves the cosmological constraints on the flat $\Lambda$CDM and XCDM models essentially unchanged, with shifts well below $1\sigma$. For completeness, in this Appendix we report the QSO+GRB results for all the cases under study in Table \ref{tab:cosmoLX_grb}, to be compared with the QSO-only results in Table \ref{tab:cosmoLX}. We refer the reader to Sec. \ref{sec:results_cosmofits} for analysis details and discussion.
\begin{table*}[t!]
    \centering
     \caption{Mean and 68\% C.L. on the parameters of the flat $\Lambda$CDM and XCDM models tested with QSO+GRB, for the standard and $\alpha$-evolution relations. $H_0$ is in units of km\,s$^{-1}$\,Mpc$^{-1}$. Lower bounds on $\Omega_m$ and upper bounds on $w_X$ are given at 95\% C.L. and correspond to posteriors limited by prior boundaries. See Sec. \ref{sec:results_cosmofits} for further details.}
    \label{tab:cosmoLX_grb}
    \begin{tabular}{lcccc}
    \toprule
    &  \multicolumn{2}{c}{$\Lambda$CDM} &  \multicolumn{2}{c}{XCDM} \\ \cmidrule(lr){2-5}
         & $\Omega_m$ & $H_0$ & $\Omega_m$ & $w_X$ \\ \midrule
         Standard & & & \\ \midrule

         L20 uncorr.& $ >0.879$ & $57.19^{+0.72}_{-1.00}$ & $0.603\pm 0.017$ & $< -3.02$\\
         L20 corr. & $> 0.970$ & $59.4\pm 1.3 $ & $0.783\pm 0.039$ & $< -3.18$ \\
         D24 uncorr. & $>0.769$ & $57.62^{+0.92}_{-1.50}$ & $0.572\pm 0.011$ & $< -3.18$ \\
         D24 corr. & $> 0.958$ &  $56.51\pm 0.74$ & $0.616\pm 0.018$ & $< -3.57$  \\ \midrule
         $\alpha$-evo & & & \\   \midrule 

         L20 uncorr.& $ 0.382^{+0.054}_{-0.077}$ & $68.6\pm 2.7$ & $0.425^{+0.058}_{-0.040}$ & $-1.61^{+0.58}_{-0.27}$\\
         L20 corr. & $0.304^{+0.066}_{-0.120}$ & $71.5\pm 4.5$ & $0.408^{+0.110}_{-0.046}$ & $-1.80^{+1.00}_{-0.46}$ \\
         D24 uncorr. & $0.415^{+0.037}_{-0.046}$ & $67.9\pm 1.5$ & $0.487^{+0.024}_{-0.021}$ & $-2.10^{+0.43}_{-0.26}$ \\
         D24 corr. & $0.309^{+0.043}_{-0.054}$ & $71.7\pm 2.2$  & $0.477^{+0.034}_{-0.028}$ & $-2.18^{+0.54}_{-0.33}$\\ \bottomrule   
    \end{tabular}
\end{table*}
%


\section*{Acknowledgments}
AF and MM acknowledge support from the INFN project “InDark”. We are supported by the ASI/LiteBIRD grant n. 2020-9-HH.0 and by the Italian Research Center on High Performance Computing Big Data and Quantum Computing (ICSC), project funded by European Union - NextGenerationEU - and National Recovery and Resilience Plan (NRRP) - Mission 4 Component 2 within the activities of Spoke 3 (Astrophysics and Cosmos Observations). AF, MGD and AGV acknowledge the participation in the COST Action CA21136 “Addressing observational tensions in cosmology with systematics and fundamental physics” (CosmoVerse).
MGD acknowledges the support of the JSPS Grant-in-Aid for Scientific Research (KAKENHI) (A), Grant Number JP25H00675. AGV is funded by a Ramón y Cajal contract from the Spanish Ministry of Science, Innovation and Universities (MICIU) with Ref. RYC2024-049138-I, and is also supported by projects PID2025-169343NB-C22 (MICIU), 2021-SGR-00249 (Generalitat de Catalunya) and CEX2024\discretionary{}{}{}-001451-M (ICCUB). He also acknowledges the funding from “la Caixa” Foundation (ID 100010434) and the European Union’s Horizon 2020 research and innovation programme under the Marie Skłodowska-Curie grant agreement No. 847648, with fellowship code LCF/BQ/\discretionary{}{}{}PI23/11970027. We are grateful to Aleksander Lenart who has worked on the code for the binning method and the sigma-clipping method.

\bibliographystyle{unsrtnat}

\bibliography{cas-refs}



\end{document}